\documentclass[preprintnumbers,prd,floatfix,nofootinbib,superscriptaddress]{revtex4-2}

\usepackage{amsmath,amssymb,bm,graphicx,subfigure,makecell}
\usepackage{lineno,booktabs,url,multirow}
\usepackage{xcolor}
\usepackage{hyperref}
\usepackage[normalem]{ulem}
\usepackage{comment}

\newcommand{\OrdH}[2]{\left\langle \mathcal{O}^{#1}\big[#2\big] \right\rangle}
\newcommand{\qT}{q_{\rm T}}
\newcommand{\bT}{b_{\rm T}}
\newcommand{\Q}{\mathcal{Q}}

\definecolor{blue_refs}{rgb}{0., 0., 0.85}
\hypersetup{ 
colorlinks = true,
linkcolor = blue_refs,
citecolor = blue_refs,		
filecolor = blue_refs,		
urlcolor = blue_refs
}

\usepackage{color}
\usepackage{cancel}
\newcommand{\lslash}{{\fontencoding{T1}\selectfont\symbol{170}}}

\begin{document}
\title{Extraction of the unpolarized gluon TMD and shape functions from inclusive quarkonium production in hadronic collisions\\ \vspace{0.2cm}
\normalsize{\textmd{The \textbf{MAP} (Multi-dimensional Analyses of Partonic distributions) Collaboration}}}

\author{Alessandro Bacchetta}
\thanks{E-mail: alessandro.bacchetta@unipv.it -- \href{https://orcid.org/0000-0002-8824-8355}{ORCID: 0000-0002-8824-8355}}
\affiliation{Dipartimento di Fisica, Universit\`a di Pavia, via Bassi 6, I-27100 Pavia, Italy}
\affiliation{INFN - Sezione di Pavia, via Bassi 6, I-27100 Pavia, Italy}

\author{Carlo Flore}
\thanks{E-mail: carlo.flore@unica.it -- \href{https://orcid.org/0000-0002-1071-204X}{ORCID: 0000-0002-1071-204X}}
\affiliation{Dipartimento di Fisica, Università di Cagliari, Cittadella Universitaria, I-09042 Monserrato (CA), Italy}
\affiliation{INFN, Sezione di Cagliari, Cittadella Universitaria, I-09042 Monserrato (CA), Italy}

\author{Cristian Pisano}
\thanks{E-mail: cristian.pisano@unica.it -- \href{https://orcid.org/0000-0002-7717-1583}{ORCID: 0000-0002-7717-1583}}
\affiliation{Dipartimento di Fisica, Università di Cagliari, Cittadella Universitaria, I-09042 Monserrato (CA), Italy}
\affiliation{INFN, Sezione di Cagliari, Cittadella Universitaria, I-09042 Monserrato (CA), Italy}

\author{Marco Radici}
\thanks{E-mail: marco.radici@pv.infn.it -- \href{https://orcid.org/0000-0002-4542-9797}{ORCID: 0000-0002-4542-9797}}
\affiliation{INFN - Sezione di Pavia, via Bassi 6, I-27100 Pavia, Italy}

\author{Lorenzo Rossi}
\thanks{E-mail: lorenzo.rossi@mnf.uni-tuebingen.de -- \href{https://orcid.org/0000-0002-8326-3118}{ORCID: 0000-0002-8326-3118}}
\affiliation{Institute for Theoretical Physics, Universität Tübingen,
Auf der Morgenstelle 14, D-72076 Tübingen, Germany}

\begin{abstract}
We present the first simultaneous extraction of the unpolarized gluon transverse-momentum-dependent parton distribution (TMD) and of the color-octet TMD shape functions for the inclusive production of $J/\psi$ and $\Upsilon(1S)$ mesons in hadron-hadron collisions. The analysis includes 115 data points at small transverse momentum from fixed-target and collider experiments, at center-of-mass energies ranging from 38.8~GeV to 13~TeV. The study is performed at the primed next-to-leading logarithmic accuracy (NLL$'$) assuming TMD factorization, and describing the quarkonium formation within the approach of the nonrelativistic QCD. We obtain a good description of the data, with $\chi^2/N_{\rm dat} = 0.92$. Our extracted gluon TMD are compared with those extracted from other processes for which TMD factorization is expected to hold, in order to quantify possible factorization breaking effects. We also discuss the dependence of our results on different choices of the nonperturbative model.
\end{abstract}

\date{\today}

\maketitle
\newpage
\tableofcontents

\section{Introduction}
\label{sec:introduction}
Transverse-momentum-dependent parton distribution functions (TMD PDFs, shortly TMDs) describe the distribution of partons inside a hadron as a function of their longitudinal momentum fraction $x$ and of their transverse momentum $k_\perp$. Unpolarized quark TMDs have been extracted with increasing precision from global analyses of semi-inclusive deep-inelastic scattering (SIDIS), Drell--Yan, and vector-boson production processes~\cite{Bacchetta:2017gcc,Scimemi:2019cmh,Bacchetta:2019sam,Bacchetta:2022awv,Bury:2022czx,Bacchetta:2024qre,Bacchetta:2025ara,Moos:2023yfa,Moos:2025sal,Aslan:2024nqg,Barry:2025glq,Camarda:2025lbt}, for which TMD factorization has been proven~\cite{Collins:2011zzd}. A peculiar feature is the presence of either final-state (FSIs) or initial-state interactions (ISIs) between the active quark and the hadronic target remnants. Such interactions are formally encoded into gauge links (Wilson lines) that enter the definition of TMDs, making them gauge invariant. Unpolarized TMDs are even under time reversal: those extracted in SIDIS, with a future-pointing gauge link ($[+]$), are the same as those extracted in Drell--Yan processes, with a past-pointing gauge link ($[-]$).

The situation is more intricate for gluon TMDs~\cite{Mulders:2000sh}, because their operator definition involves two gauge links. Since electroweak bosons do not couple directly to gluons, gluon TMDs cannot be accessed in the above mentioned processes. On the other hand, heavy quarkonia (bound states of heavy quark-antiquark pairs) are produced at hadron colliders mainly through gluon-gluon fusion~\cite{Baier:1983va}, and large cross sections have been measured over a wide range of center-of-mass energies and rapidities~\cite{ALICE:2019pid,ALICE:2014uja,ALICE:2015pgg,ALICE:2021dtt,ATLAS:2012lmu,CDF:2001fdy,CMS:2010nis,CMS:2010wld,NuSea:2007ult,LHCb:2021pyk,LHCb:2011zfl,LHCb:2012aa,LHCb:2013itw,LHCb:2015foc,LHCb:2018yzj,PHENIX:2006aub,PHENIX:2011gyb,STAR:2018smh,STAR:2025ywy,SeaQuest:2024qdw}.\footnote{See Ref.~\cite{Lansberg:2019adr} for a theoretical review.} Therefore, quarkonium production is a natural process to access gluon TMDs, also down to very small values of $x$. 

In particular, gluon TMDs with exclusively past-pointing gauge links  $[-,-]$ can be probed in hadron-hadron collisions\footnote{See Ref.~\cite{Chapon:2020heu} for a review on the High-Luminosity phase of the LHC.} by looking at C-even quarkonia at small $q_T$~\cite{Boer:2012bt,Kato:2024vzt}, or $J/\psi$-photon~\cite{denDunnen:2014kjo} and $J/\psi$ pairs~\cite{Lansberg:2017dzg,Scarpa:2019fol} produced almost back-to-back in the transverse plane. Other suggested reactions with the same color-flow structure include Higgs~\cite{Sun:2011iw,Boer:2011kf,Echevarria:2015uaa,Gutierrez-Reyes:2019rug} and photon-pair production~\cite{Qiu:2011ai}. A global analysis of the above processes would allow mapping out the scale dependence of gluon TMDs, as well as testing their universality properties. In fact, time-reversal relates gluon TMDs with past-pointing gauge link $[-,-]$ to gluon TMDs with future-pointing gauge links $[+,+]$, that contribute to dijet, open heavy-quark pair~\cite{Boer:2016fqd}, inclusive $J/\psi$~\cite{Mukherjee:2016qxa, Bacchetta:2018ivt,Boer:2020bbd,Bor:2022fga,Boer:2023zit,Maxia:2025zee}, $J/\psi$-jet~\cite{DAlesio:2019qpk,Kishore:2019fzb} and $J/\psi$-photon~\cite{Chakrabarti:2022rjr} production in electron-proton collisions, in principle accessible at the future Electron-Ion Collider (EIC)~\cite{Boer:2024ylx}.

Despite all the above proposed measurements, for many years the only information on gluon TMDs came from model calculations~\cite{McLerran:1993ni,DAlesio:2015fwo,Lansberg:2017dzg,DAlesio:2017rzj,Rajesh:2018qks,DAlesio:2018rnv,Scarpa:2019fol,Gutierrez-Reyes:2019rug,Bacchetta:2020vty,Bacchetta:2021lvw,Bacchetta:2021twk,Bacchetta:2024fci}. The first extractions from data have been obtained only in the last few years from Higgs-boson production at the LHC~\cite{Anedda:2026cox} and from the production of $J/\psi$ pairs at LHCb~\cite{Boer:2026icq}, for which TMD factorization is expected to hold.

In this paper, following Ref.~\cite{Sun:2012vc}, we focus on the study of inclusive $J/\psi$ and $\Upsilon(1S)$ production at small $q_T$ in hadron-hadron collisions, because in this regime a good set of data is available from both fixed-target and collider experiments. It is known that ISIs and FSIs can break TMD factorization for this process already at leading order. Assuming TMD factorization for inclusive $J/\psi$ and $\Upsilon (1S)$ production in proton-proton collisions, we can extract the corresponding unpolarized gluon TMD and compare it with the one that is extracted in processes for which TMD factorization is expected to hold, like the above mentioned Higgs~\cite{Anedda:2026cox} and double-$J/\psi$~\cite{Boer:2026icq} production. This would make it possible to test the universality property of the unpolarized gluon TMD, and possibly quantify factorization breaking effects.

Quarkonium formation can be described within the framework of an effective field theory: nonrelativistic QCD (NRQCD)~\cite{Lepage:1992tx,Bodwin:1994jh}. In this approach, the heavy quark-antiquark pair ($Q\bar Q$) is produced at short distances in a given Fock state denoted as $n = \, ^{2S+1}L_J^{[c]}$,  with spin $S$, orbital angular-momentum $L$, total angular momentum $J$ and color $c$. Its nonperturbative evolution into the observed quarkonium is encoded in long-distance matrix elements (LDMEs). The LDMEs are fitted to the yields measured at large transverse momentum~\cite{Butenschoen:2010rq,Butenschoen:2011yh,Butenschoen:2012px,Chao:2012iv,Sharma:2012dy,Bodwin:2014gia,Brambilla:2022ayc,Brambilla:2022rjd,Bertone:2025jex,Bertone:2026lhv}. Their values depend on the fitted data, on the adopted kinematic cuts, and on the theoretical ingredients of the analysis, such that a simultaneous description of yields and polarizations is still challenging~\cite{Butenschoen:2012px,Chao:2012iv}. At small transverse momentum $q_T$, the production of $J/\psi$ and $\Upsilon(1S)$ mesons in gluon-gluon fusion is mainly a $2 \to 1$ process, in which the color-singlet (CS) ${}^3S_1^{[1]}$ state cannot be produced: apart from the feed-down from the P-wave states ($\chi_c$, $\chi_b$), the production proceeds through color-octet (CO) intermediate states~\cite{Sun:2012vc}. 

Fixed-order perturbative calculations within the NRQCD approach are not able to reproduce data for inclusive $J/\psi$ and $\Upsilon(1S)$ production at small $q_T$ in hadron-hadron collisions. The main reason is the presence of large logarithms, which need to be resummed when $q_T\ll M_{\Q}$, with $M_{\Q}$ the quarkonium mass. In the pioneering analysis of Ref.~\cite{Sun:2012vc}, the resummation of such logarithms has been performed using the so-called Collins-Soper-Sterman (CSS) formalism~\cite{Collins:1984kg}, valid for $\Lambda_\text{QCD} \ll q_T \ll M_{\Q}$. 

However, in that analysis the low-$\qT$ spectra of $J/\psi$ and $\Upsilon$ have been described  with a single nonperturbative factor  ($W^{\rm NP}$ in their Eq.~(26)), which does not separate the intrinsic transverse momentum of the gluons from the one generated in the quarkonium formation. Furthermore, during quarkonium formation smearing effects can modify the transverse-momentum distribution of the final quarkonium state, which is not necessarily the same of the intermediate heavy quark-antiquark pair. These effects can be encoded in the so-called shape functions (TMD-ShFs, briefly ShFs)~\cite{Echevarria:2019ynx,Fleming:2019pzj}, which replace the usual LDMEs. The ShFs have been studied in detail for $J/\psi$ production in lepton-proton collisions~\cite{Boer:2020bbd,Boer:2023zit,Echevarria:2024idp,Maxia:2025zee,Echevarria:2025oab}, but their nonperturbative part has never been extracted from data; phenomenological studies rely on models with heuristic parametrizations \cite{Echevarria:2025oab}. 

In this paper, expanding the work of Ref.~\cite{Sun:2012vc}, we present the first simultaneous extraction from experimental data of the $J/\psi$ and $\Upsilon(1S)$ color-octet TMD shape functions and the unpolarized gluon TMD. The extraction is performed within the NangaParbat framework~\cite{Bacchetta:2022awv,Bacchetta:2024qre} developed by the MAP Collaboration. The analysis is carried out at the primed next-to-leading-logarithmic accuracy (NLL$'$)~\cite{Bacchetta:2019sam} by including all the available fixed-target and collider data at the Tevatron, RHIC and the LHC. 
Following Ref.~\cite{Cerutti:2026apy}, we explore in detail different parametrizations and alternative prescriptions entering the TMD evolution formalism.

The paper is organized as follows. In Sec.~\ref{sec:formalism} we present the formalism %\old{, with the TMD factorization of the} \new{
for the factorized cross section and the description of all the perturbative ingredients. In Sec.~\ref{sec:framework} we describe the dataset and the fit procedure. In Sec.~\ref{sec:results} we discuss the results of the baseline fit and of the alternative scenarios, and we compare the extracted gluon TMD with other extractions. Our conclusions and an outlook for future work are presented in Sec.~\ref{sec:conclusions}.

\section{\label{sec:formalism} Formalism}

We investigate the inclusive production of a single heavy quarkonium $\Q$, either a $J/\psi$ or an $\Upsilon (1S)$, in inclusive hadron-hadron collisions:
\begin{equation}
 h_1 + h_2 \rightarrow \Q + X
\end{equation}

by assuming the TMD factorization framework to describe the low-transverse-momentum region. %\old{as done in Ref.~\cite{Sun:2012vc}}. \old{It has been shown in the literature that,} 
In high-energy
hadron-hadron collisions, the heavy quarkonium production receives contributions mostly from CO intermediate states, but also from a feed-down P-wave state $\chi_2$~\cite{Sun:2012vc}: 
\begin{align}
    \sigma(J/\psi\ \text{or}\ \Upsilon(1S)) &= \sigma\left(gg\rightarrow {}^1S_0^{[8]}\right)
    + \sigma\left(gg\rightarrow {}^3P_0^{[8]}\right) + \sigma\left(gg\rightarrow {}^3P_2^{[8]}\right) \notag \\
    & \quad + \sigma\left(gg\rightarrow \chi_2({}^3P_2^{[1]})\right) \cdot
    \text{Br}\left(\chi_2 \rightarrow J/\psi\ \text{or}\ \Upsilon(1S) + \gamma\right)\,. 
    \label{e:channels}
\end{align}

In the above approximated formula, valid at leading order (LO) in $\alpha_s$ and in the relative velocity $v$ of the $Q\bar{Q}$ pair in the rest frame of the quarkonium state, we neglected several contributions. First of all, the one from the $q\bar{q}$ initial state, $q\bar{q} \rightarrow {}^3S_1^{[8]}$, because at high energies the quark densities are small compared to the gluon density. Then, the ${}^3P_1$ states do not appear, since their production from two on-shell gluons vanishes at LO. Moreover, the color-singlet ${}^3S_1^{[1]}$ state cannot be produced in a $2 \to 1$ process and does not contribute at this order.\footnote{Soft-gluon emission can also turn a color-octet heavy-quark pair into a color-singlet one. This transition is described by the TMD soft transition function introduced in Ref.~\cite{Copeland:2025vop}, which has been computed so far only at lowest order and without TMD evolution. Its contribution is expected to be suppressed with respect to the one of the ${}^1S_0^{[8]}$ shape function~\cite{Echevarria:2025oab}, and we do not include it in the present analysis.} We also leave out the channel $gg \rightarrow \chi_0({}^3P_0^{[1]})$, because of the small branching ratio (Br) of $\chi_0$ into $J/\psi$ or $\Upsilon(1S)$~\cite{ParticleDataGroup:2024cfk}. 
The feed-down from other quarkonium states, such as $\psi(2S)$, $\chi_1$, and the higher $\Upsilon$ and $\chi_b$ states, is not included explicitly: its effect is absorbed into the following effective CO LDMEs or, alternatively, into the normalizations of the shape functions in our analysis (see Sec.~\ref{sec:results}).

At low transverse momentum, and after resumming the soft-gluon radiation, the cross section of
the gluon-gluon channel factorizes, for each intermediate Fock state $n$, into a hard factor, two
gluon TMDs, and a shape function that encodes the nonperturbative transition of the heavy-quark
pair into the observed quarkonium with mass $M_\Q$~\cite{Echevarria:2019ynx,Fleming:2019pzj}: 
\begin{align}
    \frac{{\rm d}\sigma}{{\rm d}y\,{\rm d}^2\bm{q}_{\rm T}}
    &= \sum_{n} {\cal H}(n)\, x_1 x_2 \int\!\frac{{\rm d}^2\bm{b}_{\rm T}}{(2\pi)^2}\,
    e^{i\,\bm{b}_{\rm T}\cdot\bm{q}_{\rm T}} \hat f_1^{g/h_1}\left(x_1,\bT;\mu,\zeta_1\right)\,
    \hat f_1^{g/h_2}\left(x_2,\bT;\mu,\zeta_2\right)\, \hat{\Delta}_\Q^{[n]}\left(\bT;\mu,\zeta\right)\,,
\label{e:tmdfact}
\end{align}
where $y, \bm{q}_{\rm T}$ are the quarkonium rapidity and transverse momentum, respectively, ${\cal H}(n)$ is the hard factor for the production of the state $n$, which runs over the Fock states of Eq.~\eqref{e:channels}, $\hat f_1^{g/h}$ is the unpolarized gluon TMD of hadron $h$ in $\bT$ space, which depends on the gluon fractional momentum $x_{1,2} = (M_\Q/\sqrt{s})\,e^{\pm y}$, the factorization scale $\mu$ and the rapidity scale $\zeta$, and $\hat\Delta_\Q^{[n]}$ is the TMD ShF of the Fock state $n$ in $\bT$ space. The rapidity scales satisfy $\zeta_1\zeta_2 = M_\Q^4$, and we set $\mu^2=\zeta_1=\zeta_2=M_\Q^2$ throughout. The dependence of the shape function on the rapidity scale $\zeta$ is discussed below Eq.~\eqref{e:ShF_evolution}. Note that an additional convolution of two linearly polarized gluon distributions~\cite{Mulders:2000sh} should be included in Eq.~\eqref{e:tmdfact} for the channels $n =\,  ^1S_0^{[8]}$ and $^3P_0^{[8]}$, to which they contribute with opposite signs~\cite{Boer:2012bt}. Because of this partial cancellation and the fact that these distributions are suppressed by a factor $\alpha_s$ relative to the unpolarized ones in the perturbative region, we neglect them in our phenomenological analysis.

Throughout this work, functions in $\bT$ space and in $k_\perp$ space are related by 
\begin{equation}
\hat f_1^{g}(x,\bT;\mu,\zeta) = \int {\rm d}^2\bm{k}_\perp\, e^{-i\bm{b}_{\rm T}\cdot\bm{k}_\perp}\, f_1^{g}(x,\bm{k}_\perp^2;\mu,\zeta)
= 2\pi\int_0^\infty {\rm d}|\bm{k}_\perp|\,|\bm{k}_\perp|\,J_0\big(|\bm{k}_\perp||\bm{b}_{\rm T}|\big)\, f_1^{g}(x,\bm{k}_\perp^2;\mu,\zeta)\,,
\label{e:FT}
\end{equation}
and analogously for the shape functions $\hat\Delta_\Q^{[n]}(\bT)$ and $\Delta_\Q^{[n]}(\bm{k}_\perp)$. With this convention, $\hat f_1^g(x,\bT=0)$ and $\hat\Delta_\Q^{[n]}(\bT=0)$ are the integrals over $\bm{k}_\perp$ of the corresponding momentum-space distributions.

At NLO accuracy, the hard factor can be written as
\begin{equation}
{\cal H}(n) = \sigma_0(n)\left [1 + \frac{\alpha_s(M_\Q)}{\pi} \left(B_{\cal Q}^{[n]} - \frac{\pi^2}{12}\,C_A \right) + {\cal O}(\alpha_s^2) \right]\,,
\label{e:Hn}
\end{equation}
where $B_\Q^{[n]}$ are the coefficients of the one-loop virtual corrections to the production of the state $n$ computed in Ref.~\cite{Petrelli:1997ge}. The LO cross sections $\sigma_0(n)$ of the Fock states in Eq.~\eqref{e:channels} are given by
\begin{align}
\sigma_0\big({}^3P_2^{[1]}\big) &= \frac{64}{15}\,\frac{\pi^3\alpha_s^2}{M_{\chi_2}^7}\,
  \OrdH{\chi_2}{{}^3P_2^{[1]}}\,, \notag \\
\sigma_0\big({}^1S_0^{[8]}\big) &= \frac{5}{12}\,\frac{\pi^3\alpha_s^2}{M_\Q^5}\,
  \OrdH{\Q}{{}^1S_0^{[8]}}\,, \notag \\
\sigma_0\big({}^3P_0^{[8]}\big) &= 5\,\frac{\pi^3\alpha_s^2}{M_\Q^7}\,
  \OrdH{\Q}{{}^3P_0^{[8]}}\,, \notag \\
\sigma_0\big({}^3P_2^{[8]}\big) &= \frac{4}{3}\,\frac{\pi^3\alpha_s^2}{M_\Q^7}\,
  \OrdH{\Q}{{}^3P_2^{[8]}}\,,
\label{e:sigma0}
\end{align}
where $\alpha_s = \alpha_s(M_\Q)$ , and $\OrdH{X}{{}^{2S+1}L_J}$ are the LDMEs for the intermediate Fock states.  We use the following values for the masses: $M_{J/\psi} = 3.0$~GeV, $M_\Upsilon = 9.5$~GeV, $M_{\chi_{c2}} = 3.556$~GeV, $M_{\chi_{b2}} = 9.912$~GeV, and the heavy-quark mass is set to $m_Q = M_\Q / 2$ for $\Q = J/\psi$ or $\Upsilon(1S)$.

As shown in Ref.~\cite{Sun:2012vc}, at NLO accuracy and by applying the heavy quark spin symmetry to the octet P-wave states ($\langle {\cal O}^\Q\left[^3P_2^8\right]\rangle = 5 \langle {\cal O}^\Q\left[^3P_0^8\right]\rangle$), the total contribution of the three CO channels is nearly proportional to the linear combination of CO $J=0$ LDMEs:
\begin{equation}
\label{e:sigma_octet}
 \sigma_0(\Q^{[8]}) \sim \left(\langle {\cal O}^\Q\left[^1S_0^8\right]\rangle + \frac{7}{m_Q^2} \langle {\cal O}^\Q\left[^3P_0^8\right]\rangle \right)\,.
\end{equation}
Note that the above expression is the same entering in the computation of the LO cross section. The approximation holds also for the hard factor of Eq.~\eqref{e:Hn}. In fact, the coefficients $B_\Q^{[n]}$ of the two P-wave states are related by the same proportionality coefficient as for the corresponding LDMEs above, giving $(3B_\Q^{[^3P_0^8]} + 4B_\Q^{[^3P_2^8]})/7 = 11.36$, differing from $B_\Q^{[^1S_0^8]} = 11.26$ by about 0.5\%. In the CO combination of Eq.~\eqref{e:sigma_octet}, we can therefore group the common hard factor of the ${}^1S_0^{[8]}$ state. 

In Ref.~\cite{Sun:2012vc}, these linear combinations of LDMEs were extracted, yielding the following values:
\begin{subequations}
\label{e:LDME_SYY}
\begin{align}
\langle {\cal O}_{J/\psi}\left[^1S_0^8\right]\rangle + \frac{7}{m_c^2} \langle {\cal O}_{J/\psi}\left[^3P_0^8\right]\rangle  & = 0.0197 \pm 0.0009 \; \text{GeV}^3\,, \\
 \langle {\cal O}_{\Upsilon(1S)}\left[^1S_0^8\right]\rangle + \frac{7}{m_b^2} \langle {\cal O}_{\Upsilon(1S)}\left[^3P_0^8\right]\rangle & = 0.0321 \pm 0.0014 \; \text{GeV}^3\,.
\end{align}
\end{subequations}
In what follows, we will adopt the approximation in Eq.~\eqref{e:sigma_octet} and the values in the above equations as our starting values. Therefore, we extract one color-octet shape function for each quarkonium state, $\hat{\Delta}^{[8]}_\Q(\bT)$ with $\Q = J/\psi, \Upsilon(1S)$. It is not yet clear whether the shape functions are process dependent~\cite{Echevarria:2019ynx,Boer:2023zit,Echevarria:2024idp}:  those extracted here refer to hadron-hadron collisions and in general differ from the ones that enter, {\it e.g.}, $J/\psi$ leptoproduction~\cite{Boer:2023zit,Echevarria:2024idp,Echevarria:2025oab}. However, their perturbative parts become equal to each other if a specific choice of the hard scale is made~\cite{Echevarria:2025oab}. It is also found that the perturbative tails of the shape functions in $J/\psi$ hadro- and photoproduction are identical~\cite{Jana:2027}.

Furthermore, we neglect the scale dependence of the LDMEs. In fact, at one loop, the evolution of the S-wave (P-wave) color-octet LDMEs mixes them with P-wave (D-wave) ones, for which no extractions are available. In Ref.~\cite{Echevarria:2025oab} the resulting effect on the ${}^1S_0^{[8]}$ LDME is estimated at the level of 10--20\% at large $\bT$. In our analysis, this effect is partly absorbed into the nonperturbative part of the shape functions.

The gluon TMDs in Eq.~\eqref{e:tmdfact} are evolved from the initial scales $\mu_i = \sqrt{\zeta_i} = \mu_{b_*} \equiv 2e^{-\gamma_E}/b_*(\bT)$, where the matching onto the collinear PDFs has no large logarithms, to the final scales $\mu_f = \sqrt{\zeta_f} = M_\Q$. The perturbative part of the TMD PDF at the final scale is
\begin{align}
\hat f_1^{g/h} (x,\bT;\mu_f,\zeta_f) 
 & = \sum_{a}\big[C_{ga}\otimes f_1^{a/h}\big](x,\bT;\mu_i,\zeta_i)\notag \\ 
& \times\exp\bigg\{ K_g(\bT;\mu_{i})\ln\frac{\sqrt{\zeta_{f}}}{\sqrt{\zeta_{i}}} +\int_{\mu_i}^{\mu_f} \frac{d\mu}{\mu} \Big[\gamma_{F}\big(\alpha_{s}(\mu)\big)
 -\gamma_{K}\big(\alpha_{s}(\mu)\big)\ln\frac{\sqrt{\zeta_{f}}}{\mu}\Big]\bigg\}\,,
\label{e:evolved_TMDs}
\end{align}
where $f_1^{a/h}$ are the collinear PDFs, the $\otimes$ denotes the convolution in $x$, $C_{ga}$ are the matching coefficients, and $K_g$ is the gluon Collins--Soper kernel (CSK). The function $b_*(\bT)$ keeps $\mu_{b_*}$ in the perturbative region at large $\bT$: the perturbative expressions are evaluated at $b_*(\bT)$ and multiplied by an arbitrary nonperturbative function of $\bT$, which also contains the nonperturbative part of the Collins--Soper kernel. Our choices of $b_*$ and of the nonperturbative functions are presented in Sec.~\ref{sec:results}.

According to Table~\ref{t:logcountings}, the various components of Eq.~\eqref{e:evolved_TMDs} are known at a perturbative accuracy that allows us to extract the gluon TMD at NLL$'$.

\begin{table}[t!]
\centering
\setlength{\tabcolsep}{4pt}
\begin{tabular}{|c|c|c|c|c|}
 \hline
   &  \multicolumn{4}{c|}{Perturbative order} \\
 \hline
 Accuracy & \makecell{$\cal H$ and \\ $C$} & \makecell{$K$ and \\ $\gamma_F$} & $\gamma_K$ & \makecell{PDF and \\ $\alpha_s$ evolution} \\
 \hline
 \hline
 LL      & 0 & --  & 1 & -- \\
 \hline
 NLL     & 0 & 1   & 2 & LO \\
 \hline
 NLL$'$  & 1 & 1   & 2 & NLO \\
 \hline
\end{tabular}
\caption{Perturbative accuracy of the ingredients entering the gluon TMD formula: hard factor ${\cal H}$, matching coefficients $C$, Collins--Soper kernel $K$, anomalous dimensions $\gamma_F$ and $\gamma_K$ are truncated at order $n$ in the expansion in $\alpha_s^n$, while collinear PDFs and $\alpha_s$ are evolved at the indicated order. Results of this work are at NLL$'$ accuracy.}
\label{t:logcountings}
\end{table}

Following Refs.~\cite{Bacchetta:2017gcc,Bacchetta:2022awv,Bacchetta:2024qre}, we can rewrite Eq.~\eqref{e:evolved_TMDs} by splitting the Collins--Soper kernel $K_g$ into a perturbative part $K_g(b_*; \mu_{b_*})$ and a nonperturbative part $g_K (\bT)$ that must vanish in the limit $\bT \to 0$. The final expression for the evolved gluon TMD PDF reads
\begin{align}
\hat{f}_{1}^{g/h}(x,\,\bT;\,\mu_f,\zeta_f) & = \sum_a \left[C_{ga}\otimes f_1^{a/h}\right] (x,\,b_*;\,\mu_{b_*},\mu_{b_*}^2)  \nonumber \\
& \quad \times \exp\left\{ K_g(b_*; \mu_{b_*}) \ln\frac{\sqrt{\zeta_{f}}}{\mu_{b_*}}+\int_{\mu_{b_*}}^{\mu_f} \frac{d\mu}{\mu}\, \left[\gamma_{F}(\alpha_{s}(\mu))-\gamma_{K}(\alpha_{s}(\mu))\ln\frac{\sqrt{\zeta_{f}}}{\mu}\right]\right\} \nonumber \\
& \quad \times f^g_{\rm NP} (x, \bT; \, \zeta_f, Q_0) \,,
\label{e:evolved_TMDs_b*}
\end{align}
where $f^g_{\rm NP}$ is a correction term that contains the nonperturbative part of the Collins--Soper kernel $g_K$, as well as other parameters (see Sec.~\ref{sec:results}). The function $f^g_{\rm NP}$ must satisfy the boundary condition $f^g_{\rm NP} \to 1$ for $\bT \to 0$, and it depends on an arbitrary scale $Q_0$ at which this correction is parametrized.

At NLL$'$, the CS TMD ShF is trivial, $\hat{\Delta}_\Q^{[1]} = 1$. The CO TMD ShF depends on the renormalization scale $\mu$ and on a dimensionless rapidity scale $\zeta$, and its evolution from the initial scales $(\mu_i,\zeta_i)$ to the final scales $(\mu_f,\zeta_f)$ has the same structure as the TMD one in Eq.~\eqref{e:evolved_TMDs}~\cite{Echevarria:2024idp,Echevarria:2025oab}:
\begin{align}
\hat\Delta_\Q^{[8]}(\bT;\mu_f,\zeta_f) = \hat\Delta_\Q^{[8]}(\bT;\mu_i,\zeta_i)
\,\exp\left\{ K_g(\bT;\mu_i)\ln\frac{\sqrt{\zeta_f}}{\sqrt{\zeta_i}}
+\int_{\mu_i}^{\mu_f} \frac{d\mu}{\mu} \gamma_\Delta\left(\alpha_s(\mu)\right)\right\}\,,
\label{e:ShF_evolution}
\end{align}
where $\gamma_\Delta$ is the anomalous dimension of the CO TMD ShF, which comes from the soft radiation of the CO heavy-quark pair and is absent for the CS state. At one loop, $\gamma_\Delta = C_A\,\alpha_s/\pi$~\cite{Echevarria:2019ynx,Echevarria:2024idp,Echevarria:2025oab}. In an expansion in $a_s = \alpha_s/4\pi$ (see Eq.~\eqref{e:anomalous_dimensions_f1g} below), the leading term is $\gamma_\Delta^{(0)} = 4 C_A$.

As in Ref.~\cite{Echevarria:2025oab}, we choose $\zeta_i = \zeta_f = 1$, so that the term proportional to $K_g$  in Eq.~\eqref{e:ShF_evolution} vanishes and the shape function does not evolve in rapidity. For the renormalization scale, we choose $\mu_i = \mu_{b_*}$ and $\mu_f = M_\Q$, as for the TMDs. At the initial scale, we parametrize the shape function with a nonperturbative function, $\hat\Delta_\Q^{[8]}(\bT;\mu_{b_*},1) = \hat\Delta^{[8]}_{\Q, {\rm NP}}(\bT)$, since the LDMEs are included in $\sigma_0(n)$ (see Eq.~\eqref{e:sigma0}). Writing $\hat\Delta_\Q^{[8]}(\bT;M_\Q) \equiv \hat\Delta_\Q^{[8]}(\bT;M_\Q,1)$, Eq.~\eqref{e:ShF_evolution} becomes
\begin{equation}
    \hat{\Delta}_\Q^{[8]} (b_T; M_\Q) = \hat{\Delta}^{[8]}_{_\Q,\rm pert} (b_{*}(b_T); M_\Q) \,\hat{\Delta}^{[8]}_{\Q,\rm NP} (b_T)\,, \quad \hat{\Delta}^{[8]}_{\Q,{\rm pert}} (b_T; M_\Q) = \exp \left\{-S^\Delta_{\rm pert}(b_T; M_\Q)\right\}\,,
    \label{e:ShF}
\end{equation}

with
\begin{align}
S_{\rm pert}^{\Delta}(\bT;M_\Q) = - \int_{\mu_{b_*}}^{M_\Q} \frac{d\mu}{\mu}\, \gamma_\Delta\big(\alpha_s(\mu)\big)
= - \frac{C_A}{2\pi} \int_{\mu_{b_*}^2}^{M_\Q^2}
  \frac{d \mu^2}{\mu^2}\, \alpha_s(\mu^2)
= - \frac{2 C_A}{\beta_0} \ln\Big[ 1 + \frac{\beta_0}{4\pi}\, \alpha_s(\mu_{b_*}^2)
  \ln \frac{M_\Q^2}{\mu_{b_*}^2}\Big]\,,
\label{e:pert_sud_ShF}
\end{align}
where $\beta_0 = \frac{11}{3}C_A - \frac{2}{3}n_f$, and the last expression holds for the one-loop running of $\alpha_s$. Equation~\eqref{e:pert_sud_ShF} coincides with the perturbative Sudakov factor of the shape function given in Eq.~(3.8) of Ref.~\cite{Echevarria:2025oab} for $\zeta_{B,b} = 1$. With the $b_*$ prescription of our baseline fit (Sec.~\ref{sec:results}), $\mu_{b_*} \to M_\Q$ at small $\bT$, so that $\hat\Delta^{[8]}_{\Q,{\rm pert}} \to 1$ and the normalization of the shape function is set by $\hat\Delta^{[8]}_{\Q,\rm NP}(0)$, which rescales the LDMEs. This is consistent with the operator product expansion of the shape functions onto the LDMEs at small $\bT$~\cite{Echevarria:2019ynx,Boer:2023zit,Echevarria:2024idp}.

The anomalous dimensions and the matching coefficients in Eqs.~\eqref{e:evolved_TMDs}-\eqref{e:evolved_TMDs_b*} are expanded in powers of $a_s = \alpha_s/(4\pi)$,\footnote{At variance with Ref.~\cite{Sun:2012vc}, where the expansion is in powers of $\alpha_s/\pi$.} $\gamma = \sum\limits_{k\ge 0} a_s^{k+1}\gamma^{(k)}$ and $C = \sum\limits_{k\ge 0} a_s^{k}\,C^{(k)}$. At NLL$'$, the needed coefficients are
\begin{align}
\gamma_K^{(0)} &= 8 C_A \notag \\
\gamma_K^{(1)} &= 8 C_A \left[\left(\frac{67}{9} - \frac{\pi^2}{3}\right) C_A - \frac{10}{9}\, n_f\right]\,, \notag \\
\gamma_F^{(0)} &= 2\beta_0\,, \notag \\
C_{gg}^{(0)}(x) &= \delta(1-x)\,, \notag \\
C_{gg}^{(1)}(x) &= -\frac{\pi^2}{6}\, C_A\,\delta(1-x)\,, \notag \\
C_{gq}^{(1)}(x) &= 2 C_F\, x\,.
\label{e:anomalous_dimensions_f1g}
\end{align}

The matching coefficients and the anomalous dimensions of Eq.~\eqref{e:anomalous_dimensions_f1g} contain no terms that depend on the process or on the Fock state: the perturbative tails of the extracted gluon TMDs, as well as their CS kernel, are the same as those entering, {\it e.g.}, Higgs-boson production~\cite{Anedda:2026cox}. Because of the different gauge-link structure, their nonperturbative parts may in general differ, and the comparison in the following Sec.~\ref{s:fit-comparison} can be regarded as a test of their universality. At NLL$'$ accuracy, all the process dependence of the cross section  is in the hard factor of Eq.~\eqref{e:Hn}, which contains the NLO virtual corrections, and in the TMD ShFs, whose perturbative evolution is governed by $\gamma_\Delta$ in Eqs.~\eqref{e:ShF_evolution}-\eqref{e:pert_sud_ShF}. In Ref.~\cite{Sun:2012vc}, the authors did not include any shape functions, but accounted for the same (perturbative) effects within the two gluon TMDs by adding, in an expansion in powers of $\alpha_s/\pi$, $\tfrac{1}{2}B_\Q^{[n]}\,\delta(1-x)$ to $C_{gg}^{(1)}(x)$  and $2\,C_A\,\delta_{c8}$ to $\gamma_F^{(0)}$ for each TMD. At NLL$'$ accuracy, after expanding all the terms the two procedures are equivalent: the two terms $2\,C_A\,\delta_{c8}$ add up to $\gamma_\Delta^{(0)} = 4C_A$, and the one-loop constants in the hard factor and in the matching coefficients reproduce the same ${\cal O}(\alpha_s)$ term of the cross section, the difference being of higher logarithmic order. We have verified that, by adopting the same approach as in Ref.~\cite{Sun:2012vc} and without including any nonperturbative contribution to the ShF, we reproduce the results presented in that work.

\section{Analysis framework}
\label{sec:framework}
\subsection{Data}
%%%%%%%%%%%%%%%%%%%%%%%%%%%%%%%%%%%%%%%%%%%%%%%%
\label{s:data}

Our analysis includes measurements of $J/\psi$ and $\Upsilon(1S)$ production by several Collaborations at the LHC and at the Tevatron, complemented by data from RHIC and from the fixed-target experiment E866 at Fermilab. The combined dataset spans center-of-mass energies from $\sqrt{s}=38.8$~GeV to $13$~TeV and probes quarkonium production in complementary kinematic
regions.

At the LHC, we include measurements by ALICE, ATLAS, CMS, and LHCb. The ALICE datasets cover
$J/\psi$ production at $\sqrt{s}=5.02$, $7$, $8$, and $13$~TeV, and $\Upsilon(1S)$ production
at $8$~TeV~\cite{ALICE:2019pid,ALICE:2014uja,ALICE:2015pgg,ALICE:2021dtt}. ATLAS measured
$\Upsilon(1S)$ production at $\sqrt{s}=7$~TeV~\cite{ATLAS:2012lmu}, and CMS measured both
$J/\psi$ and $\Upsilon(1S)$ production at the same energy~\cite{CMS:2010nis,CMS:2010wld}. LHCb
provides measurements of both states at $\sqrt{s}=5$, $7$, $8$, and $13$~TeV, with extensive
coverage of the forward-rapidity
region~\cite{LHCb:2021pyk,LHCb:2011zfl,LHCb:2012aa,LHCb:2013itw,LHCb:2015foc,LHCb:2018yzj}.

The Tevatron data come from CDF and consist of $\Upsilon(1S)$ production at $\sqrt{s}=1.8$~TeV~\cite{CDF:2001fdy}. At lower energy, the fixed-target experiment E866 measured $\Upsilon(1S)$ production in $p+p$ and $p+d$ collisions at $\sqrt{s}=38.8$~GeV~\cite{NuSea:2007ult}.

The dataset is completed by measurements of the PHENIX and STAR collaborations at RHIC. PHENIX provides $J/\psi$ production data at $\sqrt{s}=200$~GeV at central and forward rapidity~\cite{PHENIX:2011gyb}, while STAR measured $J/\psi$ production at $\sqrt{s}=200$~GeV and $\Upsilon(1S)$ production at $\sqrt{s}=500$~GeV~\cite{STAR:2018smh,STAR:2025ywy}.

\begin{figure}[b!]
\centering
\includegraphics[width=0.95\textwidth]{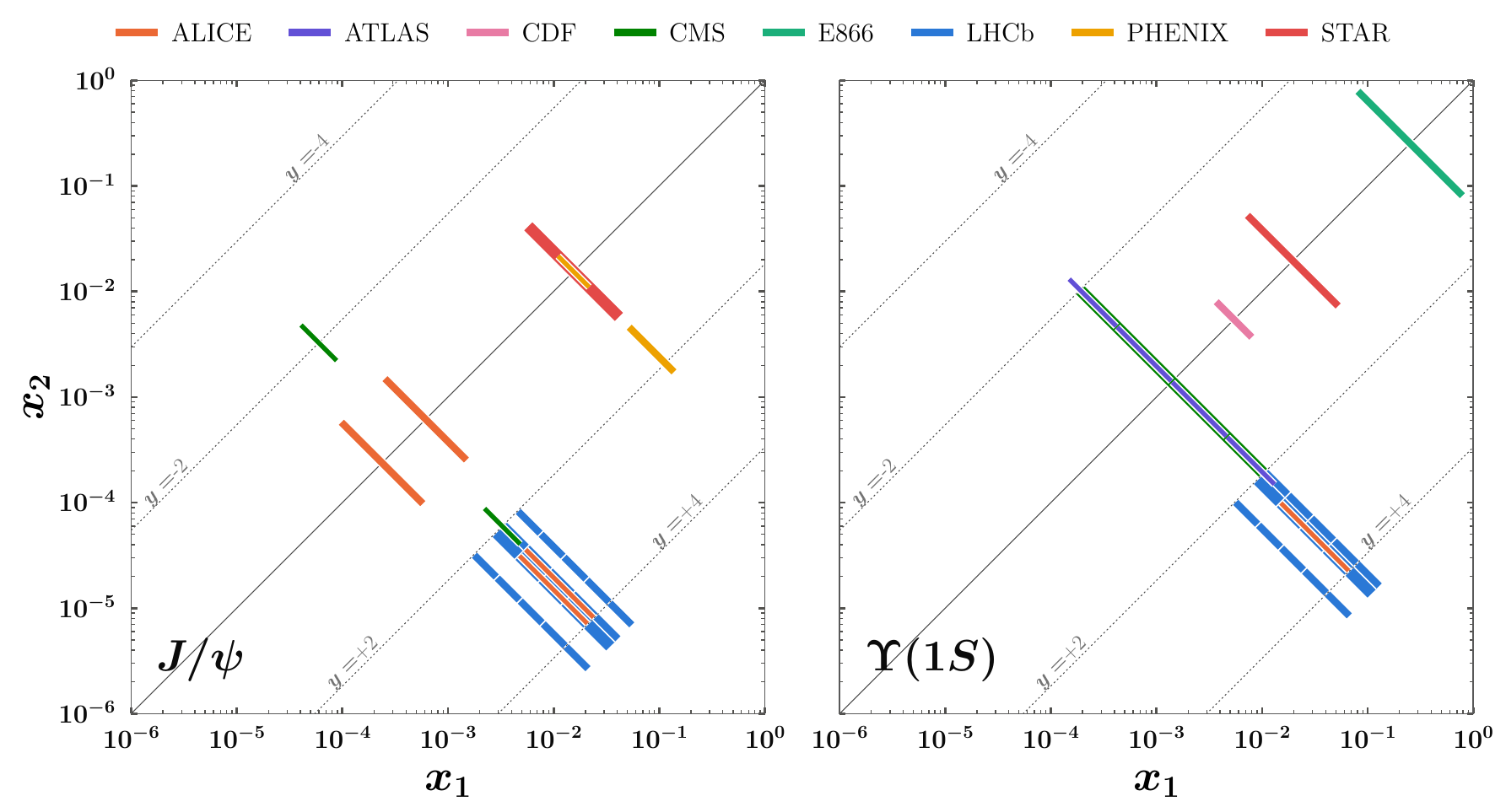}
\caption{Kinematic coverage in the $(x_1, x_2)$ plane of the datasets included in the analysis, for $J/\psi$ (left) and $\Upsilon(1S)$ (right) production. The bands show $x_{1,2} = (M_\Q/\sqrt{s})\,e^{\pm y}$, over the rapidity acceptance of each dataset. The solid diagonal corresponds to $y = 0$, the dotted lines to constant values of $y$.}
\label{f:kin_coverage}
\end{figure}

Fig.~\ref{f:kin_coverage} shows the kinematic coverage of the dataset in the plane of the momentum fractions $(x_1, x_2)$ of the two colliding gluons, separately for $J/\psi$ (left panels) and $\Upsilon(1S)$ (right panels) production. Each dataset populates a band along the constant line $x_1 x_2 = M_\Q^2/s$, whose extension reflects its rapidity acceptance. Because of the wide range of center-of-mass energies and rapidities, the data probe gluon momentum fractions from about $10^{-5}$, reached by the forward LHCb and ALICE measurements, up to $x \sim 0.5$, reached by E866. The RHIC data cover the intermediate region $10^{-3} \lesssim x \lesssim 10^{-1}$.

Table~\ref{t:data} summarizes the datasets included in the analysis: for each of them it lists the number of data points that survive the kinematic cut $q_T/M_\Q < 0.35$, the measured observable, the center-of-mass energy, the quarkonium state, the acceptance in rapidity or $x_F = x_1 - x_2$, and the experimental reference. The final dataset consists of 115 data points.

\begin{table}[t!]
\footnotesize
\begin{center}
\renewcommand{\tabcolsep}{0.5pc}
\renewcommand{\arraystretch}{1.5}
\begin{tabular}{|c|c|c|c|c|c|c|}
  \hline
  Experiment & $N_{\rm dat}$ & Observable  &  $\sqrt{s}$ & Quarkonium &  $y$ or $x_F$ & Ref. \\
\hline
  \multirow{5}{*}{ALICE} & 1 & \multirow{5}{*}{$d^2\sigma/d\qT dy$} & 5.02 TeV & $J/\psi$ & $|y|<0.9$ & \cite{ALICE:2019pid} \\ \cline{2-2}\cline{4-7}
  & 1 & & 7 TeV & $J/\psi$ & $2.5 < y < 4$ & \cite{ALICE:2014uja} \\ \cline{2-2}\cline{4-7}
  & 1 & & \multirow{2}{*}{8 TeV} & $J/\psi$ & \multirow{2}{*}{$2.5 < y < 4$} & \multirow{2}{*}{\cite{ALICE:2015pgg}} \\ \cline{2-2}\cline{5-5}
  & 1 & & & $\Upsilon(1S)$ & & \\ \cline{2-2}\cline{4-7}
  & 2 & & 13 TeV & $J/\psi$ & $|y|<0.9$ & \cite{ALICE:2021dtt} \\
\hline
  \multirow{2}{*}{ATLAS} & 6 & \multirow{2}{*}{${\rm Br}[\Upsilon\to\mu^+\mu^-]\,d^2\sigma/d\qT dy$} & \multirow{2}{*}{7 TeV} & \multirow{2}{*}{$\Upsilon(1S)$} & $|y| < 1.2$ & \multirow{2}{*}{\cite{ATLAS:2012lmu}} \\ \cline{2-2}\cline{6-6}
  & 6 & & & & $1.2 < |y| < 2.25$ & \\
\hline
  CDF & 4 & ${\rm Br}[\Upsilon\to\mu^+\mu^-]\,d^2\sigma/d\qT dy$ & 1.8 TeV & $\Upsilon(1S)$ & $|y|<0.4$ & \cite{CDF:2001fdy} \\
\hline
  \multirow{2}{*}{CMS} & 3 & ${\rm Br}[J/\psi\to\mu^+\mu^-]\,d^2\sigma/d\qT dy$ & \multirow{2}{*}{7 TeV} & $J/\psi$ & $1.6 < |y| < 2.4$ & \cite{CMS:2010nis} \\ \cline{2-3}\cline{5-7}
  & 3 & ${\rm Br}[\Upsilon\to\mu^+\mu^-]\,d^2\sigma/d\qT dy$ & & $\Upsilon(1S)$ & $|y|<2$ & \cite{CMS:2010wld} \\
\hline
  E866 & 10 & ${\rm Br}[\Upsilon\to\mu^+\mu^-]\,d\sigma/d\qT^2$ & 38.8 GeV & $\Upsilon(1S)$ & $|x_F| < 1$ & \cite{NuSea:2007ult} \\
\hline
  \multirow{7}{*}{LHCb} & 5 & \multirow{2}{*}{$d^2\sigma/d\qT dy$} & 5.02 TeV & \multirow{2}{*}{$J/\psi$} & \multirow{7}{*}{$2 < y < 4.5$} & \cite{LHCb:2021pyk} \\ \cline{2-2}\cline{4-4}\cline{7-7}
  & 5 & & \multirow{2}{*}{7 TeV} & & & \cite{LHCb:2011zfl} \\ \cline{2-3}\cline{5-5}\cline{7-7}
  & 15 & ${\rm Br}[\Upsilon\to\mu^+\mu^-]\,d^2\sigma/d\qT dy$ & & $\Upsilon(1S)$ & & \cite{LHCb:2012aa} \\ \cline{2-5}\cline{7-7}
  & 5 & $d^2\sigma/d\qT dy$ & \multirow{2}{*}{8 TeV} & $J/\psi$ & & \multirow{2}{*}{\cite{LHCb:2013itw}} \\ \cline{2-3}\cline{5-5}
  & 15 & ${\rm Br}[\Upsilon\to\mu^+\mu^-]\,d^2\sigma/d\qT dy$ & & $\Upsilon(1S)$ & & \\ \cline{2-5}\cline{7-7}
  & 5 & $d^2\sigma/d\qT dy$ & \multirow{2}{*}{13 TeV} & $J/\psi$ & & \cite{LHCb:2015foc} \\ \cline{2-3}\cline{5-5}\cline{7-7}
  & 15 & ${\rm Br}[\Upsilon\to\mu^+\mu^-]\,d^2\sigma/d\qT dy$ & & $\Upsilon(1S)$ & & \cite{LHCb:2018yzj} \\
\hline
  \multirow{2}{*}{PHENIX} & 4 & ${\rm Br}[J/\psi\to e^+e^-]\,d^2\sigma/d\qT dy$ & \multirow{2}{*}{200 GeV} & \multirow{2}{*}{$J/\psi$} & $|y| < 0.35$ & \multirow{2}{*}{\cite{PHENIX:2011gyb}} \\ \cline{2-3}\cline{6-6}
  & 4 & ${\rm Br}[J/\psi\to\mu^+\mu^-]\,d^2\sigma/d\qT dy$ & & & $1.2 < y < 2.2$ & \\
\hline
  \multirow{2}{*}{STAR} & 2 & ${\rm Br}[J/\psi\to e^+e^-]\,d^2\sigma/d\qT dy$ & 200 GeV & $J/\psi$ & \multirow{2}{*}{$|y| < 1$} & \cite{STAR:2018smh} \\ \cline{2-5}\cline{7-7}
  & 2 & ${\rm Br}[\Upsilon\to e^+e^-]\,d^2\sigma/d\qT dy$ & 500 GeV & $\Upsilon(1S)$ & & \cite{STAR:2025ywy} \\
\hline
  \multicolumn{7}{|c|}{Total: $N_{\rm dat} = 115$} \\
\hline
\end{tabular}
\caption{Experimental datasets included in this analysis. For each dataset we list the number
of data points ($N_{\rm dat}$) that survive the cut $\qT/M_\Q < 0.35$, the measured observable,
the center-of-mass energy $\sqrt{s}$, the quarkonium state, the acceptance in $y$ or $x_F$,
and the corresponding reference.}
\label{t:data}
\end{center}
\end{table}

%%%%%%%%%%%%%%%%%%%%%%%%%%%%%%%%%%%%%%%%%%%%%%%%
\subsection{Fit procedure}
\label{s:fit_procedure}

We assess the quality of the agreement between theory and experimental data through the standard $\chi^2$ function
\begin{equation}
\chi^2 = \sum_{i,j}^N (m_i - t_i) V_{ij}^{-1} (m_j - t_j) \, ,
\label{e:chi2}
\end{equation}
where $m_i$ and $t_i$ are the measured value and the theoretical prediction for the $i$-th data point, respectively, and $V_{ij}$ is the covariance matrix that encodes the experimental uncertainties and their correlations.

We treat the experimental uncertainties according to the information given in the corresponding publications. Systematic uncertainties are taken as correlated across bins only when the publication explicitly states so, while statistical uncertainties are always treated as uncorrelated. For datasets with correlated systematic uncertainties, the $\chi^2$ can be written in terms of nuisance parameters~\cite{Bacchetta:2022awv,Bacchetta:2024qre}. In this approach, the theoretical predictions are shifted as 
\begin{equation}
\label{e:th_shifts}
\overline{t}_i = t_i + \sum_{\alpha=1}^k \lambda_\alpha \, \sigma_{i, \text{corr}}^{(\alpha)} \, ,
\end{equation}
where $k$ is the number of sources of correlated uncertainty, $\sigma_{i, \text{corr}}^{(\alpha)}$ is the uncertainty from the $\alpha$-th source on the $i$-th data point, and $\lambda_\alpha$ is
the corresponding nuisance parameter. The total $\chi^2$ then splits into a contribution from
the data and a penalty term for the nuisance parameters:
\begin{equation}
\label{e:chi2terms}
\chi^2 = \chi^2_D + \chi^2_{\lambda}
= \sum_i^N \left( \frac{m_i - \overline{t}_i}{\sigma_i} \right)^2 + \chi^2_{\lambda} \, ,
\end{equation}
where $\chi^2_D$ measures the residual differences between the measurements and the shifted
predictions, and $\sigma_i$ is the sum in quadrature of the statistical and uncorrelated
systematic uncertainties,
\begin{equation}
\sigma_i^2 = \sigma_{i, {\text{stat}}}^2 + \sigma_{i, {\text{uncor}}}^2 \, .
\end{equation}
The penalty term reads
\begin{equation}
\label{e:chilambda}
\chi^2_\lambda = \sum_{\alpha=1}^k \lambda_\alpha^2 \, .
\end{equation}
The nuisance parameters are fixed by minimizing the total $\chi^2$ with respect to them.
Since the shifted predictions $\overline{t}_i$ include the fitted effect of the correlated
systematic uncertainties, we use them whenever we compare theoretical results with data for
the observables included in the fit.

Besides the experimental uncertainties, the analysis is affected by the uncertainties of the
collinear PDFs that enter the calculation. These can be sizable, in particular in kinematic
regions that are poorly constrained by global PDF analyses. For the PDF set used in this work,
we evaluate their uncertainties with the Hessian
method~\cite{Pumplin:2001ct,deFlorian:2009vb,deFlorian:2014xna}. Since PDF uncertainties induce
correlations among different bins, we follow the procedure of Ref.~\cite{Bacchetta:2022awv}
and split the PDF uncertainty into a correlated and an uncorrelated component: we treat 80\%
of it as fully correlated and the remainder as uncorrelated.

We extract the TMDs with a bootstrap procedure based on 200 Monte Carlo replicas of the
experimental data. The resulting ensemble of fits determines the uncertainty of the extracted
distributions. To quantify the overall quality of the fit, we follow previous works of the MAP
Collaboration~\cite{Bacchetta:2024qre, Bacchetta:2022awv, Bacchetta:2024yzl, Bacchetta:2025ara, Rossi:2025pwh,Cerutti:2022lmb} and quote the $\chi^2$ of the best fit to the \textit{central} replica, denoted by $\chi^2_0$. This replica is obtained by fitting the experimental data without statistical fluctuations.

\section{Results}
\label{sec:results}

In this section we present our simultaneous extraction of the unpolarized gluon TMD PDF, together with its Collins--Soper kernel, and of the quarkonium TMD shape functions. To avoid the Landau pole, we adopt the $b_*$ prescription introduced in Ref.~\cite{Collins:2016hqq} and used in Refs.~\cite{Scarpa:2019fol,Echevarria:2025oab}:
\begin{equation}
b_*(\bT) = \frac{b_c(\bT)}{\sqrt{1 + \dfrac{b_c^2(\bT)}{b_{\rm max}^2}}}\,,
\qquad b_c(\bT) = \sqrt{\bT^2 + b_{\rm min}^2}\,,
\label{e:bstarECH}
\end{equation}
with
\begin{equation}
b_{\rm min} = \frac{2 e^{-\gamma_E}}{Q}\,, \qquad b_{\rm max} = 0.75~\text{GeV}^{-1}\,.
\label{e:bminmax}
\end{equation}
With this choice, $b_*$ saturates at $b_{\rm max}$ for large $\bT$ and freezes at a value close to $b_{\rm min}$ for $\bT \to 0$. In this limit the scale $\mu_{b_*} = 2e^{-\gamma_E}/b_*$ approaches the hard scale $Q$, so that the resummed logarithms become negligible and the integrated cross section is recovered (unitarity constraint). This is our baseline choice; in Sec.~\ref{sec:bstar} we will study how the results change with different $b_*$ prescriptions.

The value of $b_{\rm max}$ is fixed in combination with the choice of the collinear PDF set. We adopt the CT18NLO set~\cite{Hou:2019efy}, whose gluon distribution has a well-defined behavior down to low scales, starting from 1.3~GeV. We choose $b_{\rm max}$ such that $\mu_{b_*}$ always stays above this threshold: its lowest value is $\mu_{b_*} = 2e^{-\gamma_E}/b_{\rm max} \simeq 1.5$~GeV.

We also performed the analysis with the NNPDF4.0~\cite{NNPDF:2021njg} and MSHT20~\cite{Bailey:2020ooq} sets. In the region probed by our data, the gluon distributions of these extractions are affected by much larger uncertainties, comparable to or even larger than the experimental errors. As a consequence, the results of the fit change significantly across the members of these sets, whereas they are stable over the whole CT18NLO set. Therefore, we consider the latter as our baseline choice.

The $b_*$ prescription must be complemented by nonperturbative functions that describe the
large-$\bT$ behavior of both the gluon TMDs and the quarkonium TMD ShF. For the gluon TMD we use
\begin{equation}
f_{\rm NP}^{g}(x,\bT;\zeta) = \exp\!\left\{- g(x)\, \bT^2 \right\}
\left(\frac{\zeta}{Q_0^2}\right)^{-\frac{g_2}{2}\bT^2} , \qquad
g(x) = N_1 \frac{x^{\alpha}(1-x)^{\beta}}{\hat{x}^{\alpha}(1-\hat{x})^{\beta}}\,, \qquad \hat{x} = 0.1\,,
\label{e:fNP}
\end{equation}
with $Q_0 = 1$~GeV. In the $f^g_{\mathrm{NP}}$ function, the first factor describes the gluon intrinsic transverse-momentum distribution as a Gaussian in $\bT$ with an $x$-dependent width $g(x)$ with three free parameters: $N_1, \alpha, \beta$.
This functional form is standard in the TMD extractions of the MAP
Collaboration~\cite{Bacchetta:2024qre, Bacchetta:2022awv, Bacchetta:2024yzl, Rossi:2025pwh,Cerutti:2022lmb}, and its Fourier transform is a
Gaussian in transverse momentum, so that the TMD is guaranteed to be positive at the initial
scale $Q_0$. The second factor is the nonperturbative part of the Collins--Soper kernel, which governs the
nonperturbative contribution to the TMD evolution through the free parameter $g_2$.

For the color-octet channels, the TMD ShFs are parameterized as
\begin{equation}
\hat{\Delta}_{\Q,{\rm NP}}^{[8]}(\bT) = N_{\mathcal Q} \exp\left\{-g_{\mathcal Q}\, \bT^2\right\}\,,
\qquad \mathcal{Q} = J/\psi,\ \Upsilon\,.
\label{e:ShF_gauss}
\end{equation}
The normalization $N_{\mathcal Q}$ acts as an overall rescaling of the CO LDMEs of each quarkonium family, while the Gaussian factor damps the shape function at large $\bT$ according to the size of the free parameter $g_\Q$.

In total, the model has eight free parameters: three for the intrinsic gluon TMD ($N_1$, $\alpha$, $\beta$), one for the gluon Collins--Soper kernel ($g_2$), and four for the ShFs ($N_{J/\psi}$, $g_{J/\psi}$, $N_\Upsilon$, $g_\Upsilon$). The number of free parameters is relatively small compared to the size of the considered data set. Before discussing the results, we note that the nonperturbative Collins--Soper kernel and the two ShFs are not independent. The scale dependence of the cross section is what allows one to constrain the Collins--Soper kernel, but in our dataset this dependence is probed at only two values of the hard scale, $Q = M_{J/\psi}$ and $Q = M_\Upsilon$, which are also the scales that distinguish the two ShFs. We are therefore trying to determine three distinct nonperturbative objects with only two scales. Since all three objects are Gaussians in $\bT$, they enter the cross section of each quarkonium family only with the exponent $g_2 \ln(M_{\mathcal Q}^2/Q_0^2) + g_{\mathcal Q}$: a change in $g_2$ can be compensated by a change in $g_{J/\psi}$ and/or $g_\Upsilon$. In Sec.~\ref{sec:baseline-fit}, we discuss the baseline fit where all three parameters are free. We then consider two alternative configurations that remove this degeneracy: in Sec.~\ref{sec:only-CSK-fit} we set $g_{J/\psi} = g_\Upsilon = 0$, keeping only the perturbative part for the evolution of the TMD ShFs, while in Sec.~\ref{sec:no-CSK-fit} we retain only the perturbative part of the CSK and set $g_2 = 0$. Finally, in Sec.~\ref{sec:power-law} we illustrate an alternative parametrization for the ShFs, that may also help in removing this degeneracy.

\subsection{Baseline fit}
\label{sec:baseline-fit}

In this section we present the results of the baseline fit, in which all the parametric nonperturbative
functions introduced above are fitted simultaneously. We fit 200 Monte Carlo replicas of the
experimental data and, for the central replica, we obtain $\chi^2_0/N_{\rm dat} = 0.92$. This
shows that our framework describes the $J/\psi$ and $\Upsilon(1S)$ data simultaneously.

\begin{table}[h!]
\centering
\renewcommand{\arraystretch}{1.3}
\begin{tabular}{|c|c|c|c|c|c|}
\hline
Experiment & Quarkonium & $N_{\rm dat}$ & $\chi^2_D/N_{\rm dat}$ & $\chi^2_\lambda/N_{\rm dat}$ & $\chi^2_0/N_{\rm dat}$ \\
\hline
\multirow{2}{*}{ALICE} & $J/\psi$ & 5 & 1.14 & 0.42 & 1.57 \\
\cline{2-6}
 & $\Upsilon(1S)$ & 1 & 0.23 & 0.01 & 0.24 \\
\hline
ATLAS & $\Upsilon(1S)$ & 12 & 0.98 & 0.37 & 1.35 \\
\hline
CDF & $\Upsilon(1S)$ & 4 & 0.25 & 0.02 & 0.26 \\
\hline
\multirow{2}{*}{CMS} & $J/\psi$ & 3 & 0.08 & 0.64 & 0.72 \\
\cline{2-6}
 & $\Upsilon(1S)$ & 3 & 2.24 & 0.97 & 3.21 \\
\hline
E866 & $\Upsilon(1S)$ & 10 & 0.43 & 0.01 & 0.44 \\
\hline
\multirow{2}{*}{LHCb} & $J/\psi$ & 20 & 0.14 & 0.34 & 0.49 \\
\cline{2-6}
 & $\Upsilon(1S)$ & 45 & 0.78 & 0.19 & 0.97 \\
\hline
PHENIX & $J/\psi$ & 8 & 0.24 & 0.18 & 0.42 \\
\hline
\multirow{2}{*}{STAR} & $J/\psi$ & 2 & 0.20 & 0.52 & 0.72 \\
\cline{2-6}
 & $\Upsilon(1S)$ & 2 & 1.72 & 1.40 & 3.13 \\
\hline
\multicolumn{2}{|c|}{Total} & 115 & 0.64 & 0.28 & 0.92 \\
\hline
\end{tabular}
\caption{Values of $\chi^2_0$ of the baseline fit for each experiment and quarkonium state, split into the contribution from the data, $\chi^2_D$, and the penalty of the nuisance parameters, $\chi^2_\lambda$ (see Eq.~\eqref{e:chi2terms}), normalized to the number of data points $N_{\rm dat}$.}
\label{t:chi2_baseline}
\end{table}

Table~\ref{t:chi2_baseline} shows the breakdown of $\chi^2_0$ into the contribution from data, $\chi^2_D$, and the penalty $\chi^2_\lambda$ for each experiment and quarkonium state, normalized to the number of data points $N_{\rm dat}$. We find no tension between the different experiments: the largest values of $\chi^2_0/N_{\rm dat}$ come from the CMS and STAR $\Upsilon(1S)$ datasets with only three and two points, respectively. The penalty term $\chi^2_\lambda$ is small for all experiments, which indicates that no large normalization shifts between theory and data are needed.

\begin{figure*}[h!]
\centering
\includegraphics[width=0.40\textwidth, keepaspectratio]{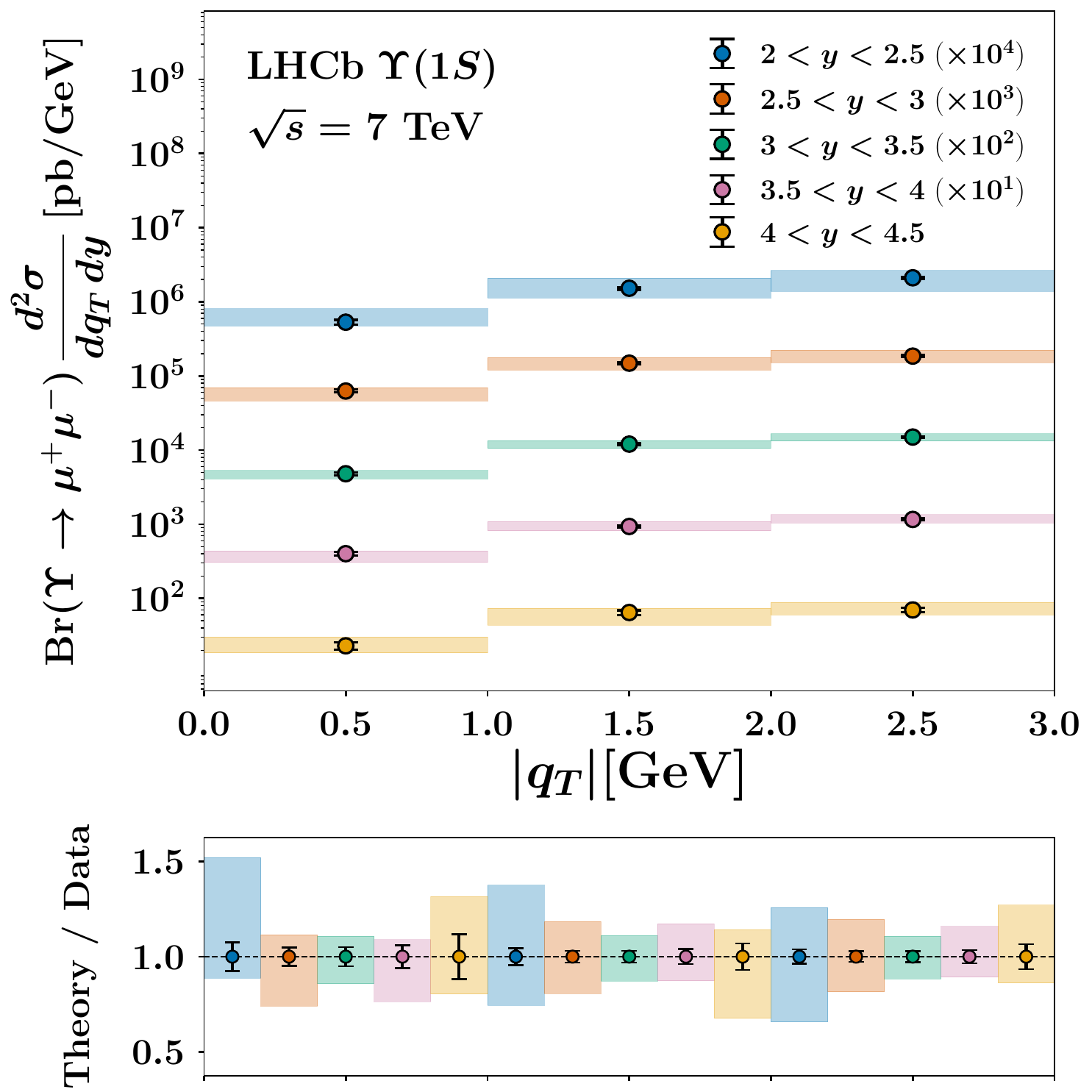}\hspace{0.04\textwidth}
\includegraphics[width=0.40\textwidth, keepaspectratio]{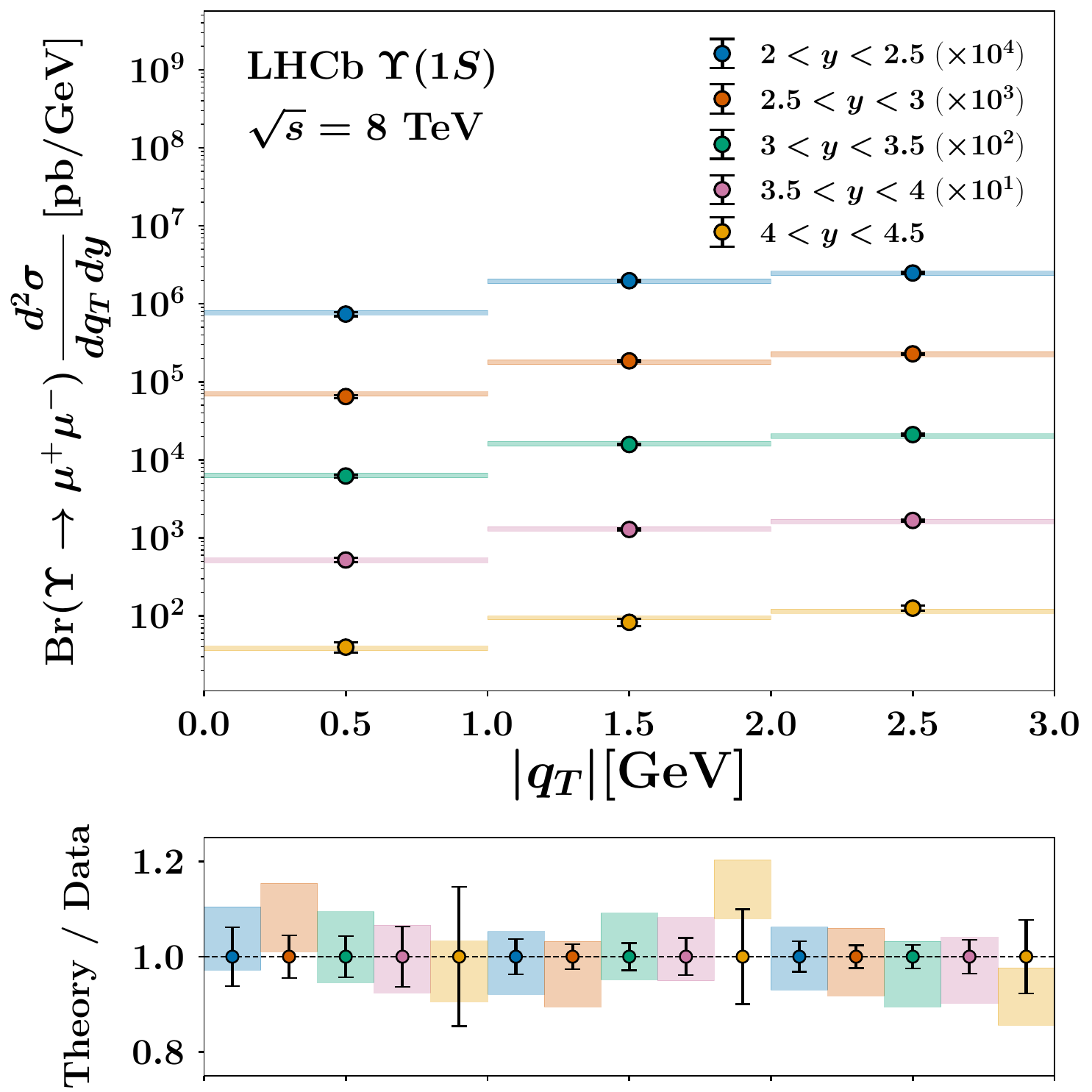}\\[2mm]
\includegraphics[width=0.40\textwidth, keepaspectratio]{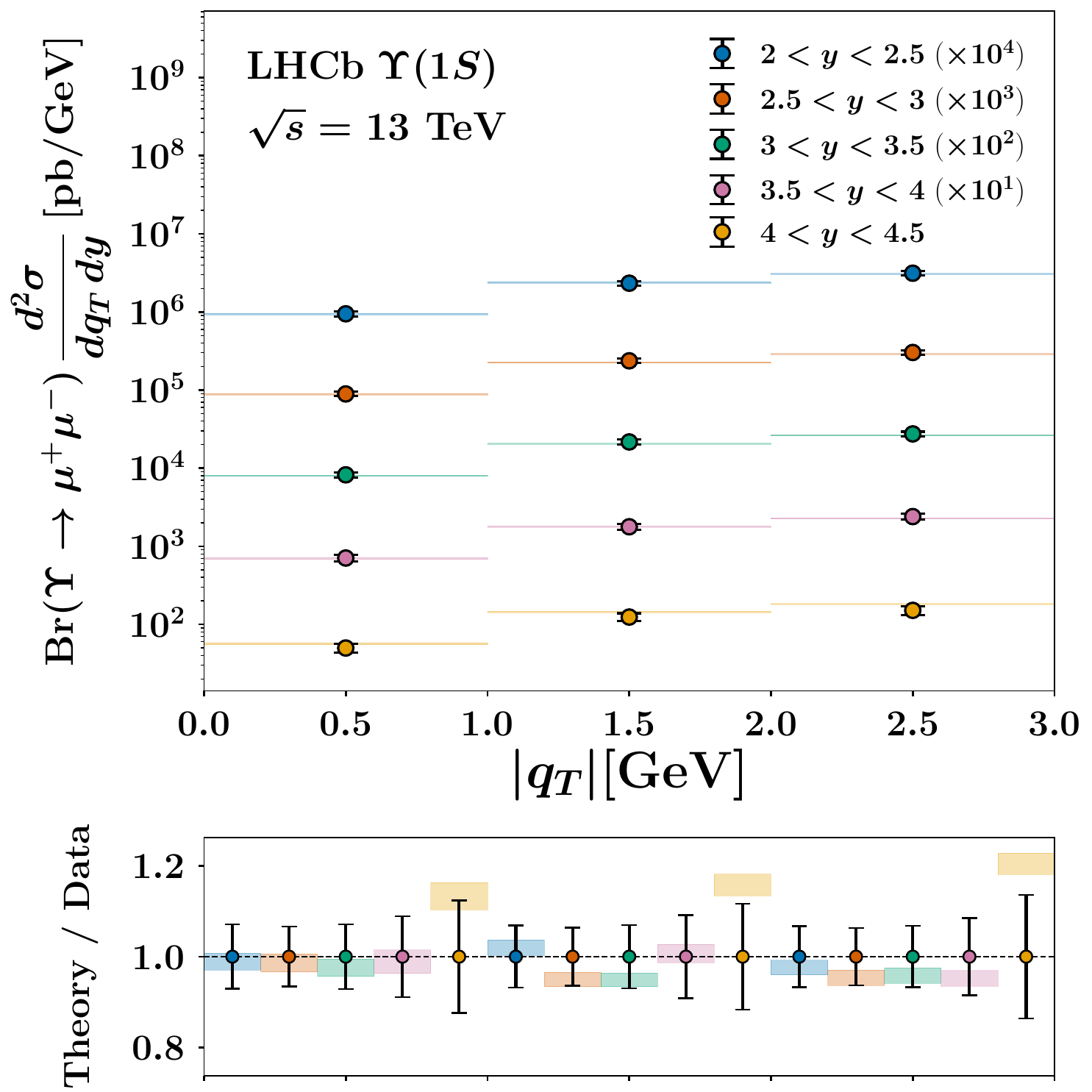}\hspace{0.04\textwidth}
\includegraphics[width=0.40\textwidth, keepaspectratio]{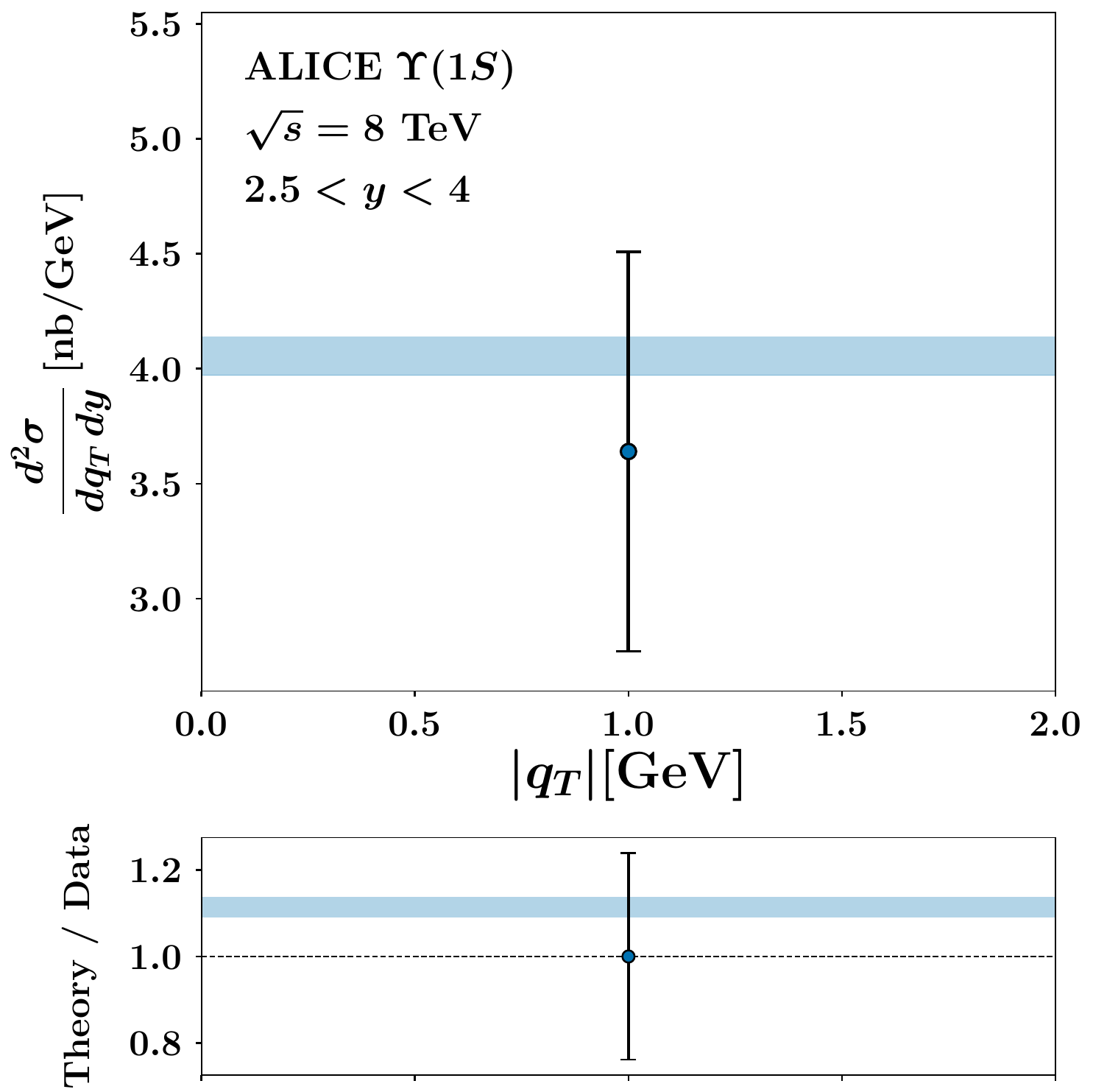}
\caption{Comparison between the baseline fit and the data for $\Upsilon(1S)$ production at forward rapidity, as a function of $\qT$: LHCb at $\sqrt{s} = 7$~TeV (top left), 8~TeV (top right), and 13~TeV (bottom left), and ALICE at $\sqrt{s} = 8$~TeV (bottom right). Upper panels: differential cross section as function of $\qT$, with different rapidity bins rescaled by the factors indicated in the legend; the boxes show the 68\% confidence interval of the fit in each $\qT$ bin, the points indicate the data with their uncorrelated uncertainties. Lower panels: ratio between theory and data.} 
\label{f:comp_Ups_fwd}
\end{figure*}

\begin{figure*}[h!]
\centering
\includegraphics[width=0.40\textwidth, keepaspectratio]{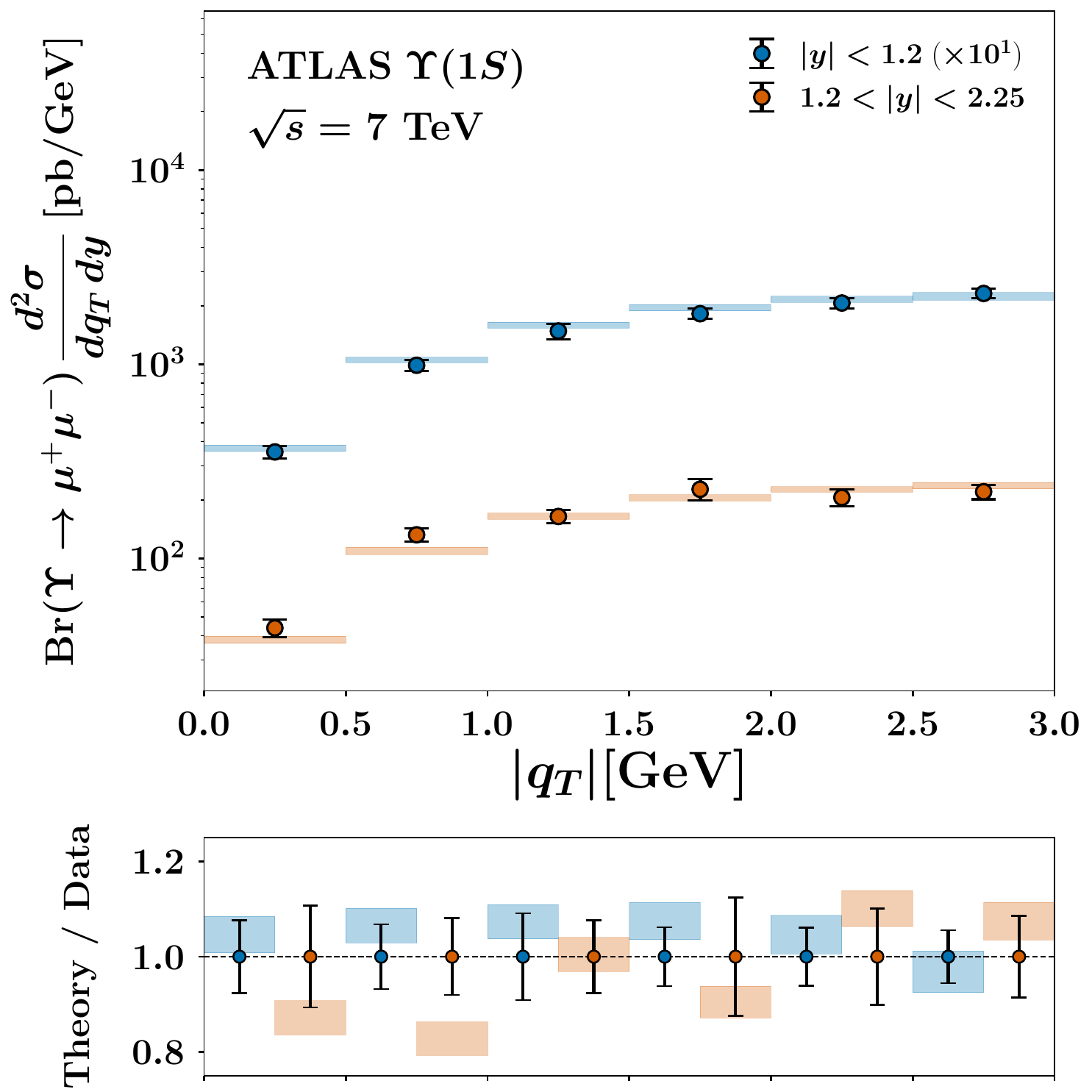}\hspace{0.04\textwidth}
\includegraphics[width=0.40\textwidth, keepaspectratio]{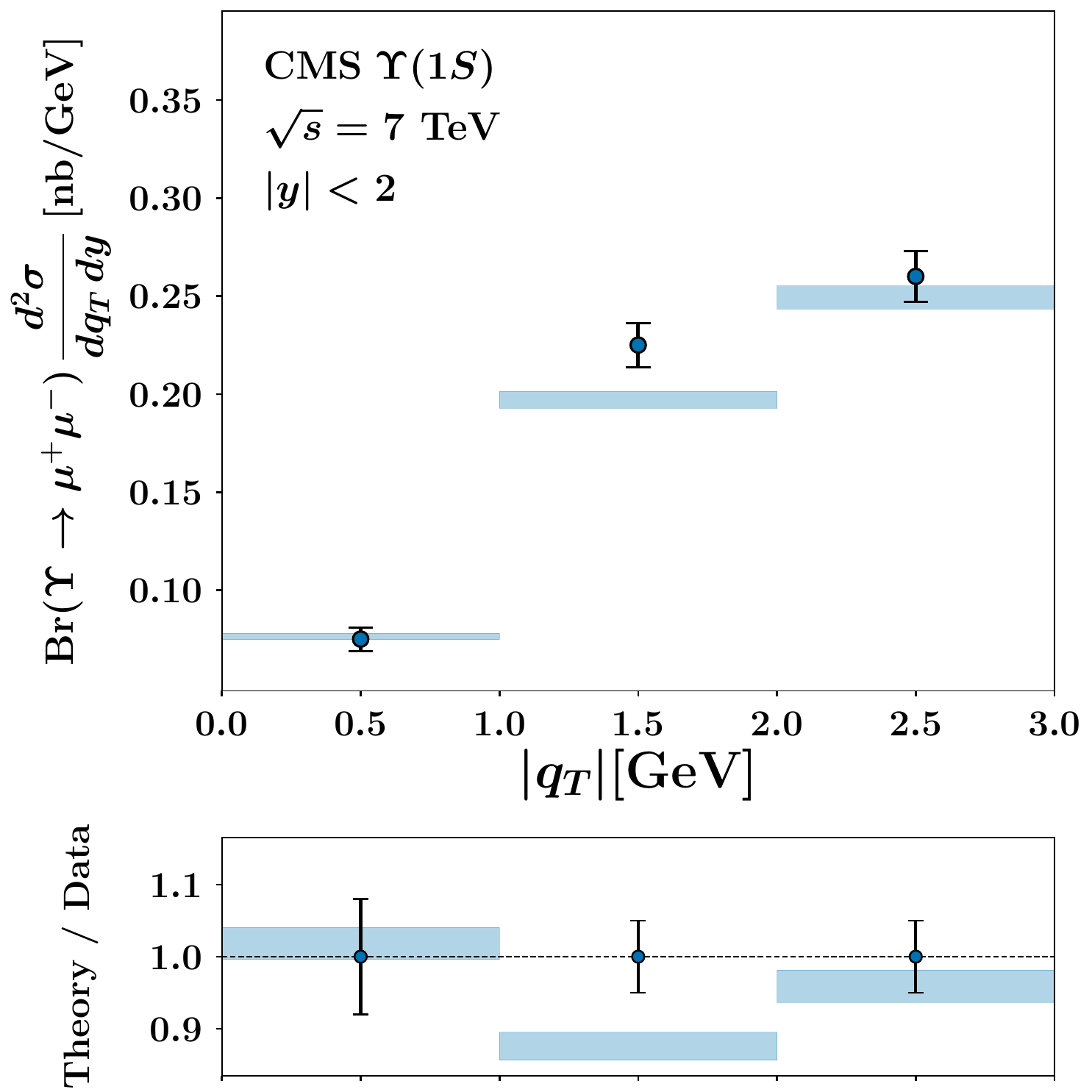}\\[2mm]
\includegraphics[width=0.40\textwidth, keepaspectratio]{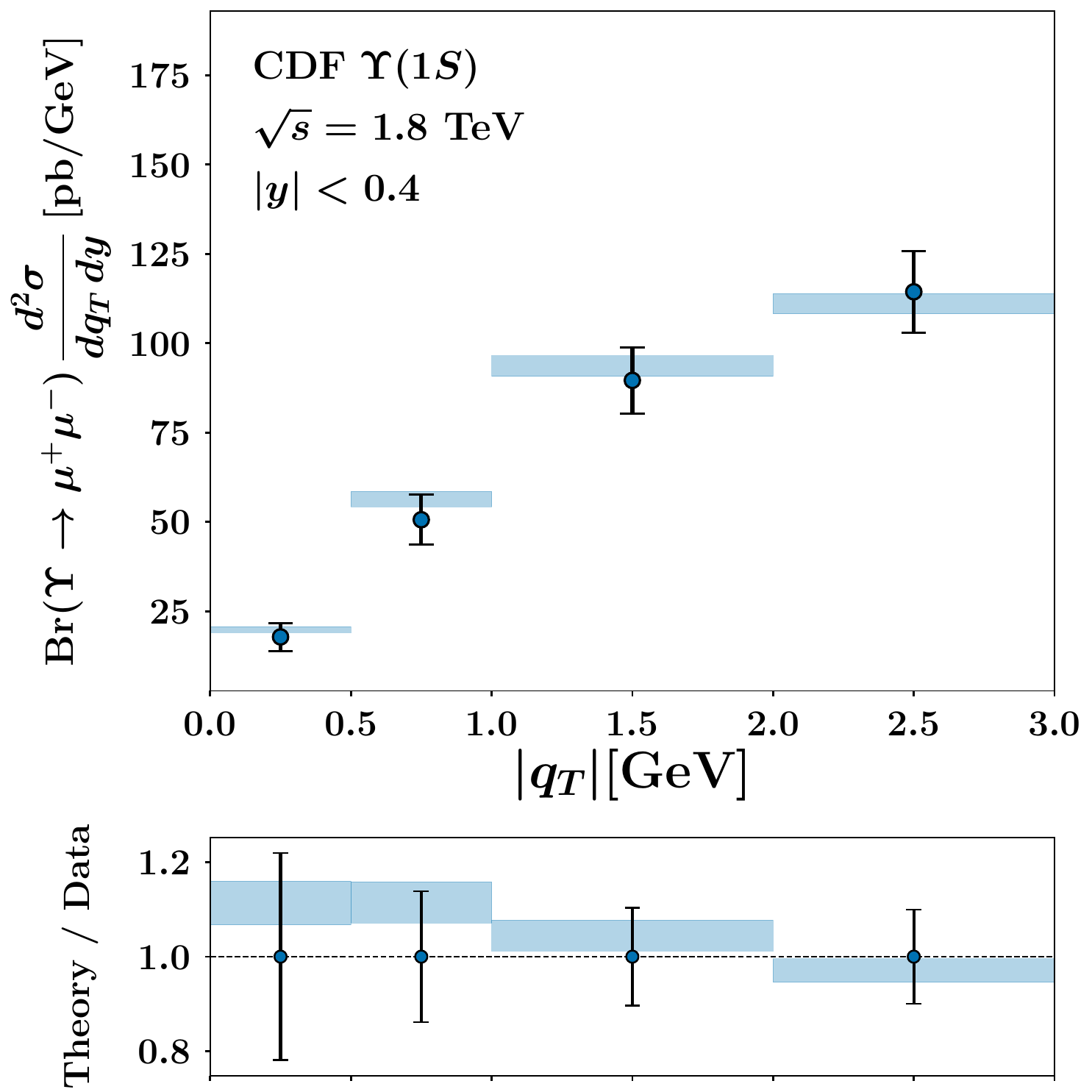}\hspace{0.04\textwidth}
\includegraphics[width=0.40\textwidth, keepaspectratio]{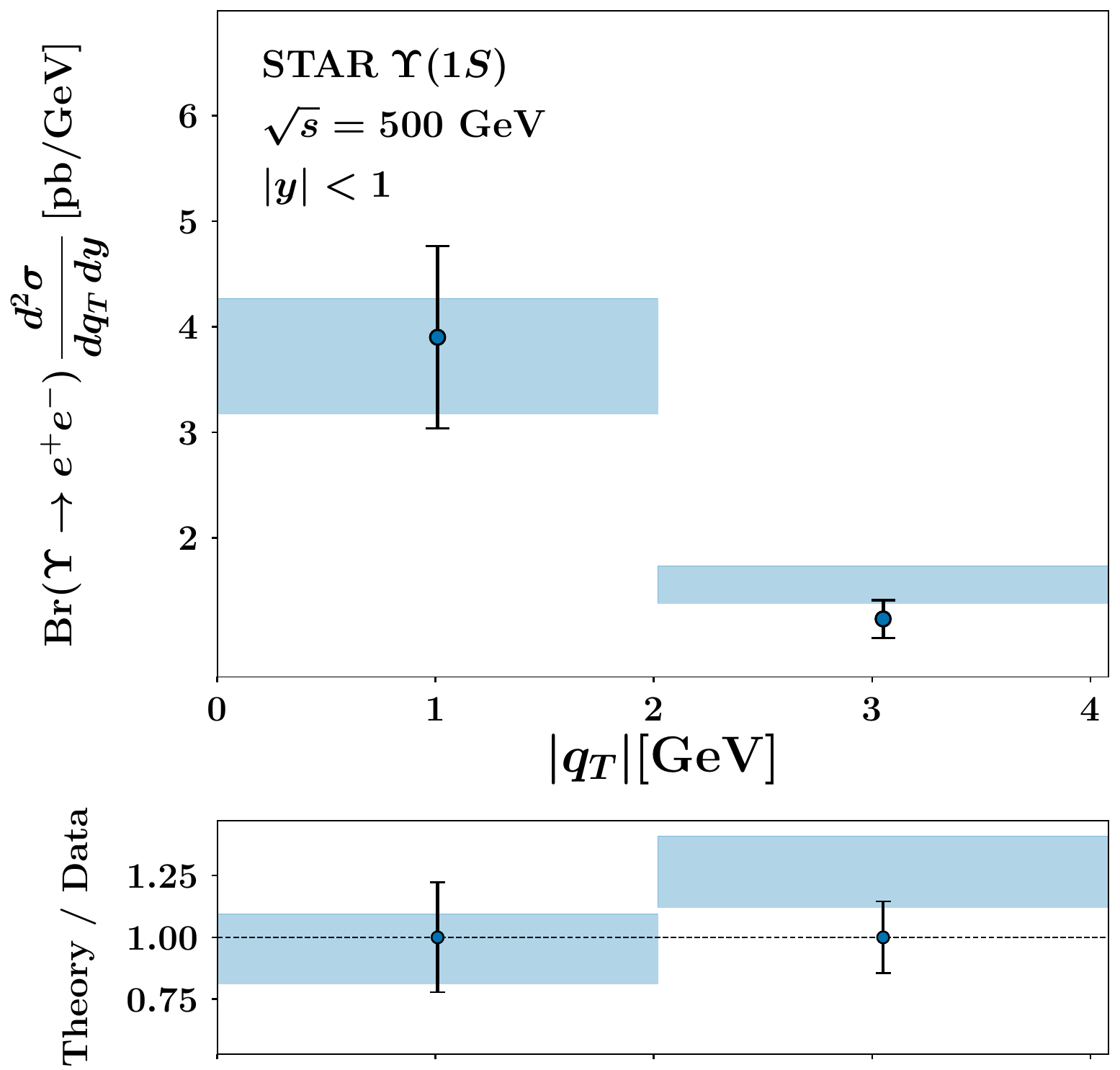}
\caption{Comparison between the baseline fit and the data for $\Upsilon(1S)$ production at central rapidity, as a function of $\qT$: ATLAS at $\sqrt{s} = 7$~TeV (top left), CMS at $\sqrt{s} = 7$~TeV (top right), CDF at $\sqrt{s} = 1.8$~TeV (bottom left), and STAR at $\sqrt{s} = 500$~GeV (bottom right). Same notation for panels and boxes as in Fig.~\ref{f:comp_Ups_fwd}.}
\label{f:comp_Ups_central}
\end{figure*}

\begin{figure}[h!]
\centering
\includegraphics[width=0.45\columnwidth]{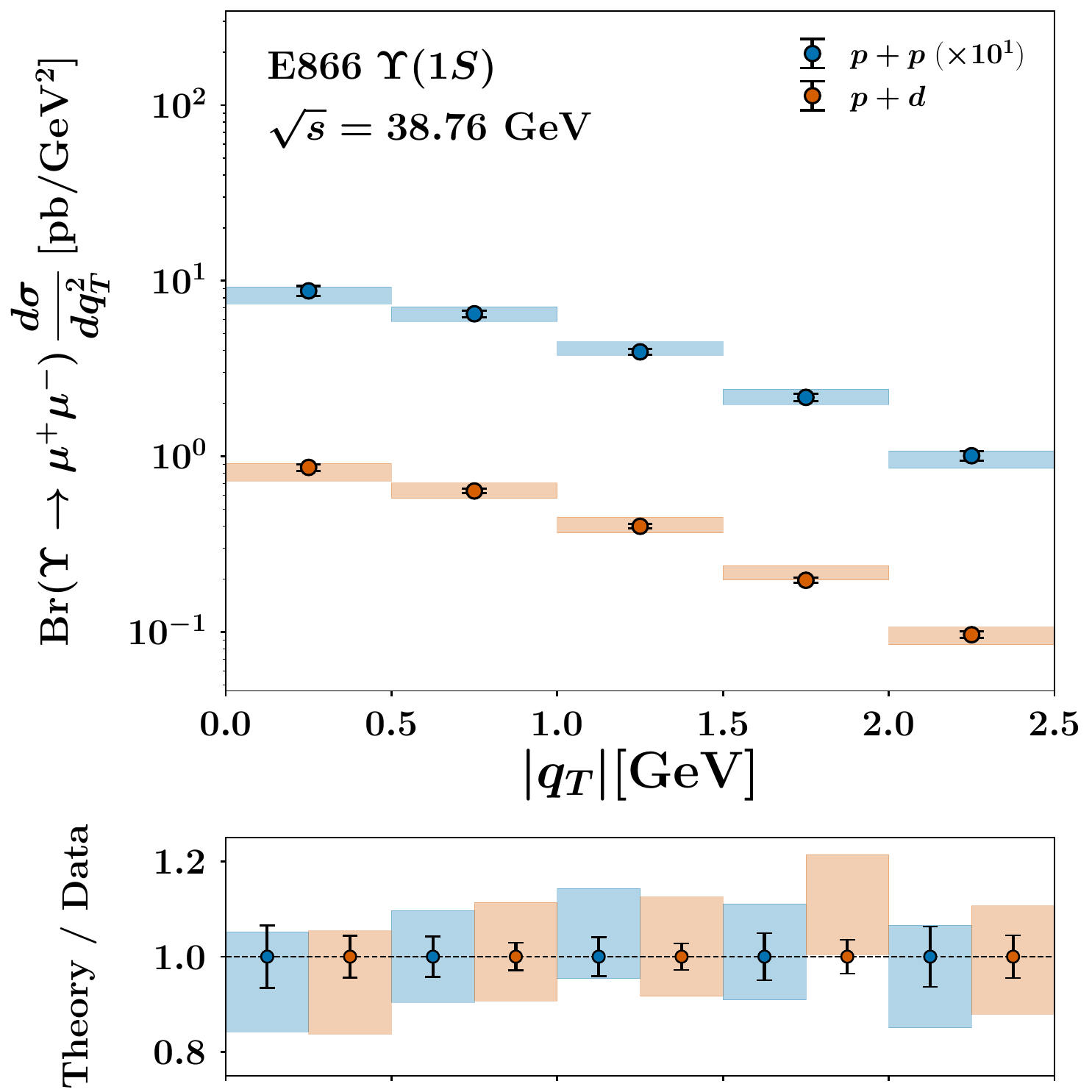}
\caption{Comparison between the baseline fit and the E866 data on $\Upsilon(1S)$ production for
$p+p$ and $p+d$ collisions at $\sqrt{s} = 38.8$~GeV, as a function of $\qT$. Same notation for panels and boxes
as in Fig.~\ref{f:comp_Ups_fwd}.}
\label{f:comp_E866}
\end{figure}

\begin{figure*}[h!]
\centering
\includegraphics[width=0.40\textwidth, keepaspectratio]{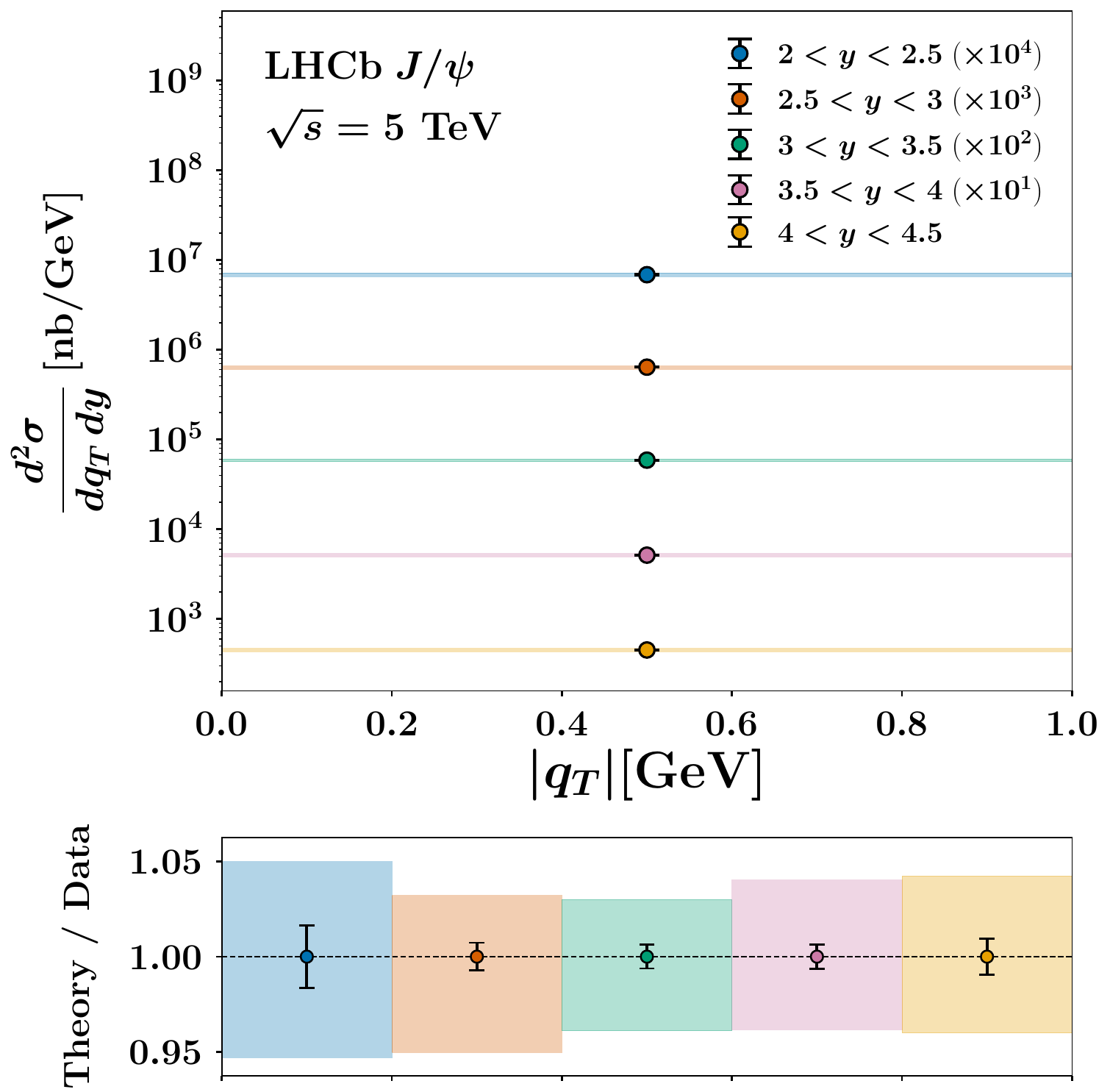}\hspace{0.04\textwidth}
\includegraphics[width=0.40\textwidth, keepaspectratio]{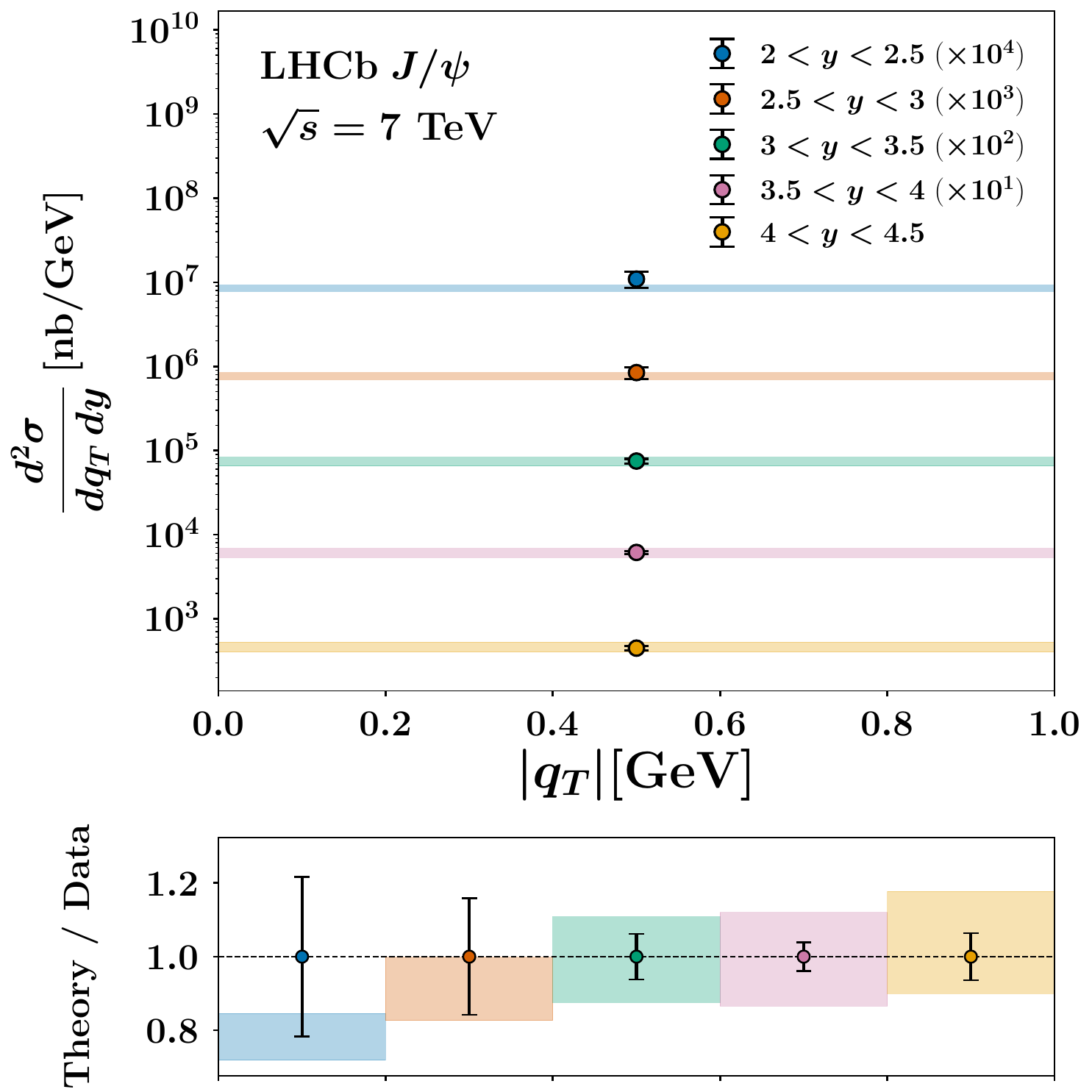}\\[2mm]
\includegraphics[width=0.40\textwidth, keepaspectratio]{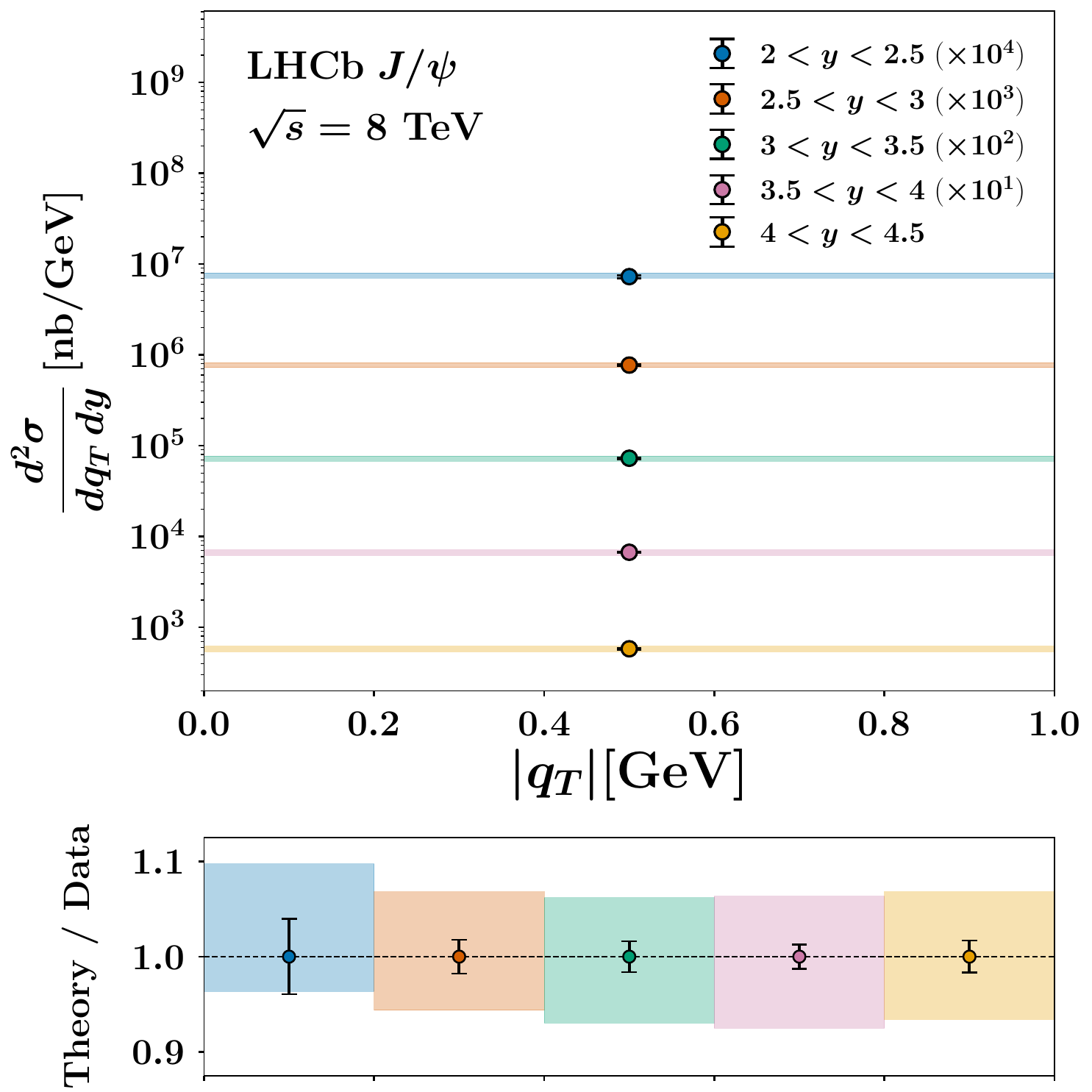}\hspace{0.04\textwidth}
\includegraphics[width=0.40\textwidth, keepaspectratio]{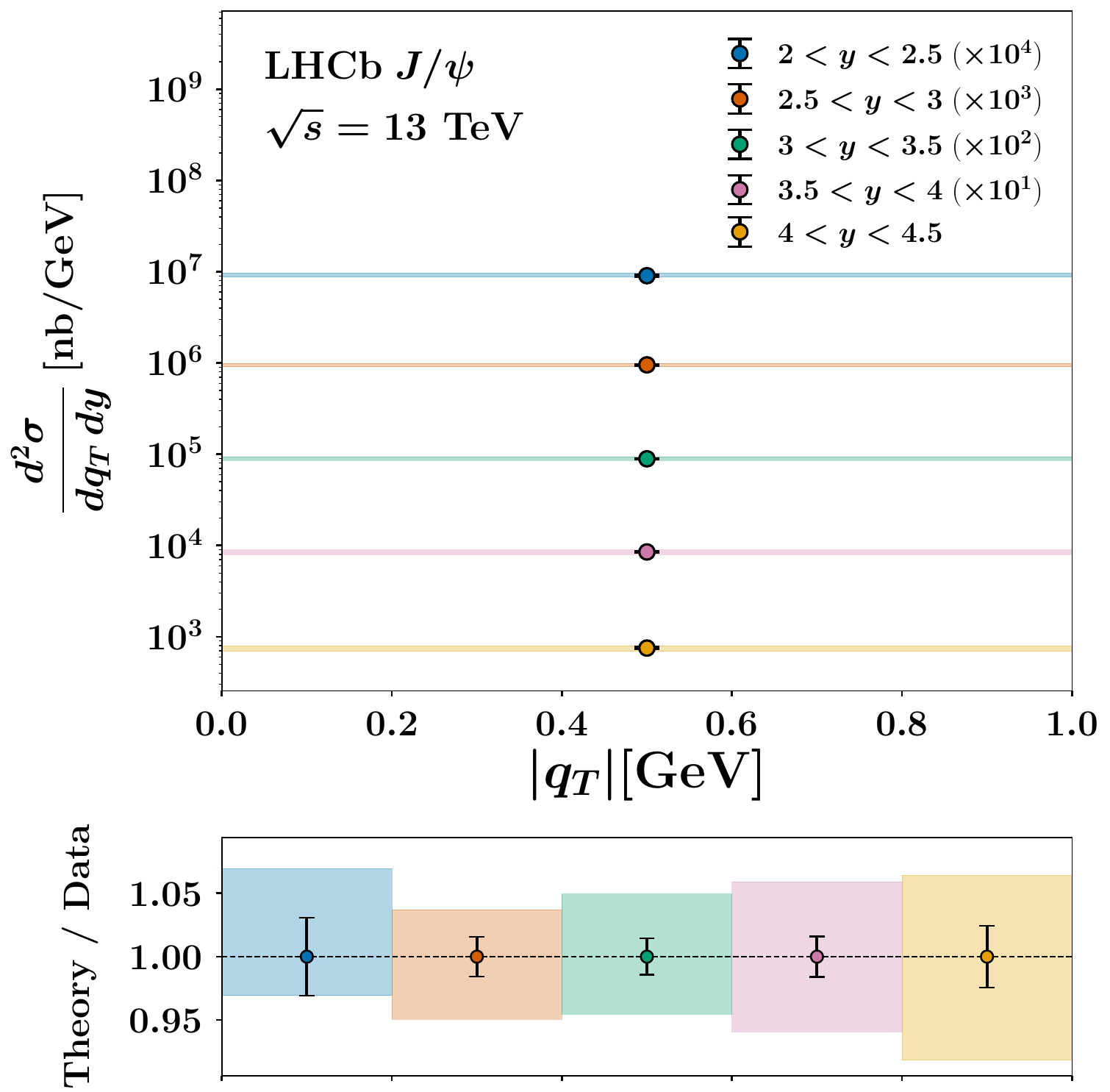}
\caption{Comparison between the baseline fit and the LHCb data on $J/\psi$ production, as a
function of $\qT$, at $\sqrt{s} = 5$~TeV (top left), 7~TeV (top right), 8~TeV (bottom left),
and 13~TeV (bottom right). Same notations for panels and boxes as in Fig.~\ref{f:comp_Ups_fwd}.}
\label{f:comp_Jpsi_LHCb}
\end{figure*}

\begin{figure*}[h!]
\centering
\includegraphics[width=0.40\textwidth, keepaspectratio]{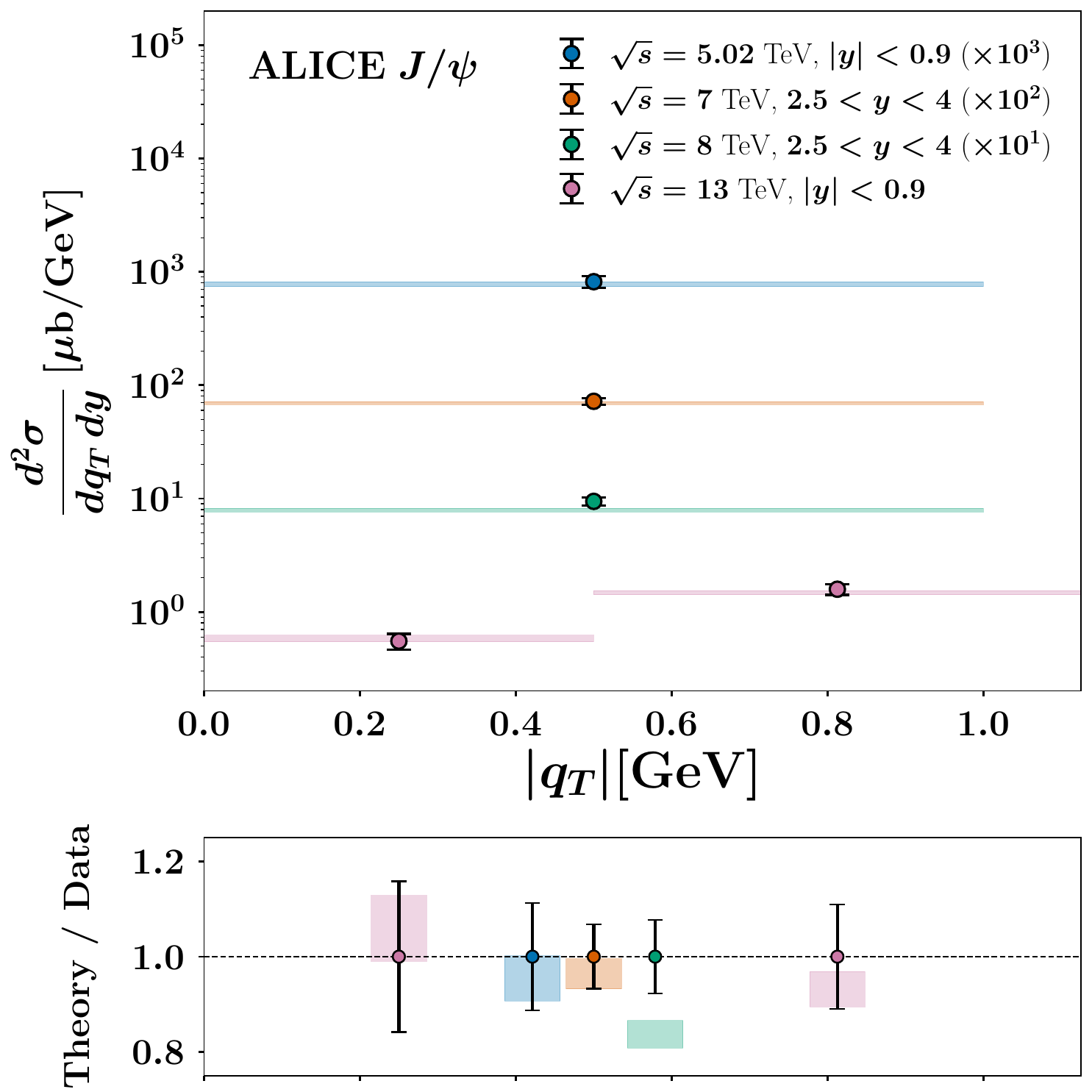}\hspace{0.04\textwidth}
\includegraphics[width=0.40\textwidth, keepaspectratio]{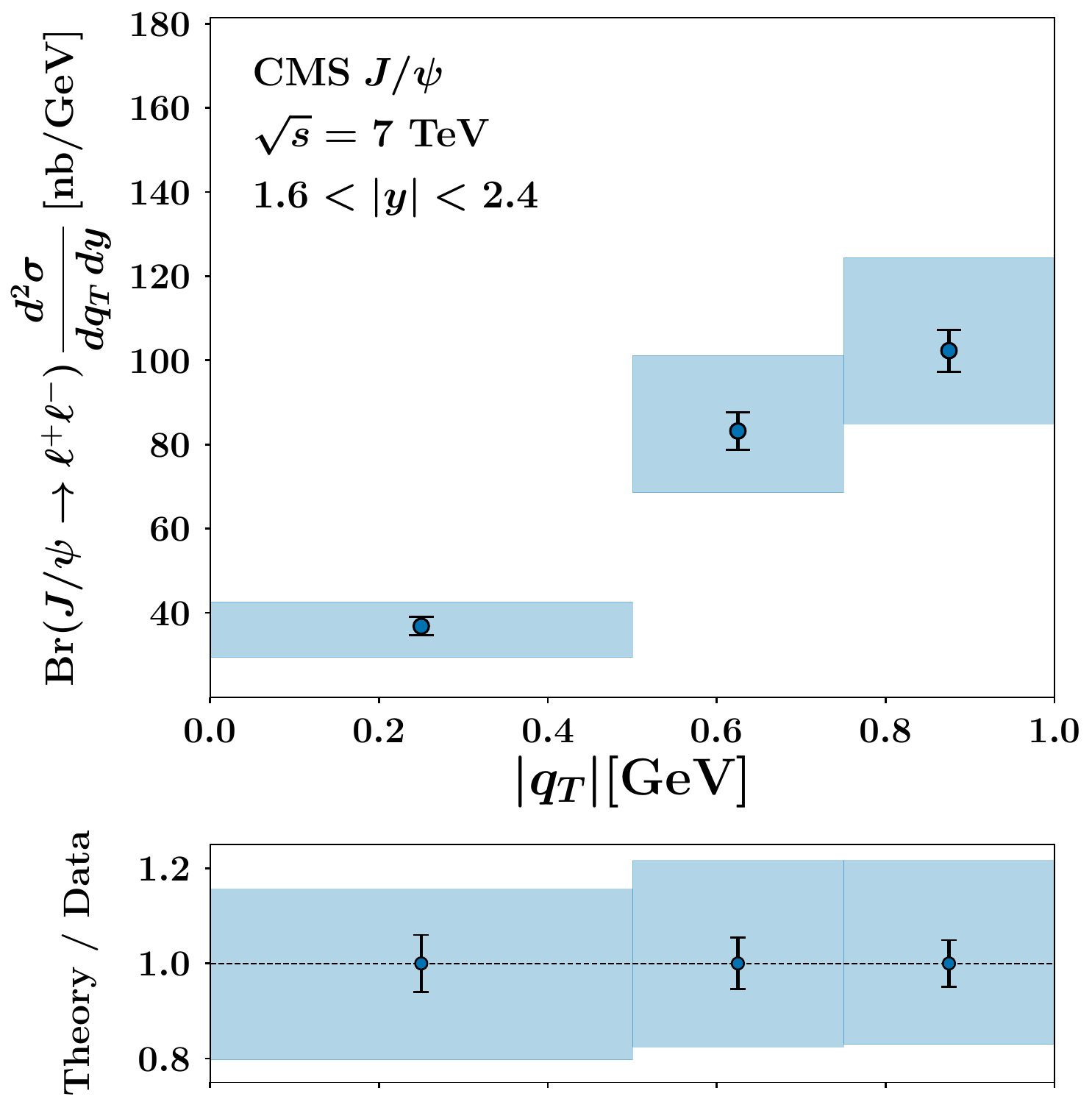}\\[2mm]
\includegraphics[width=0.40\textwidth, keepaspectratio]{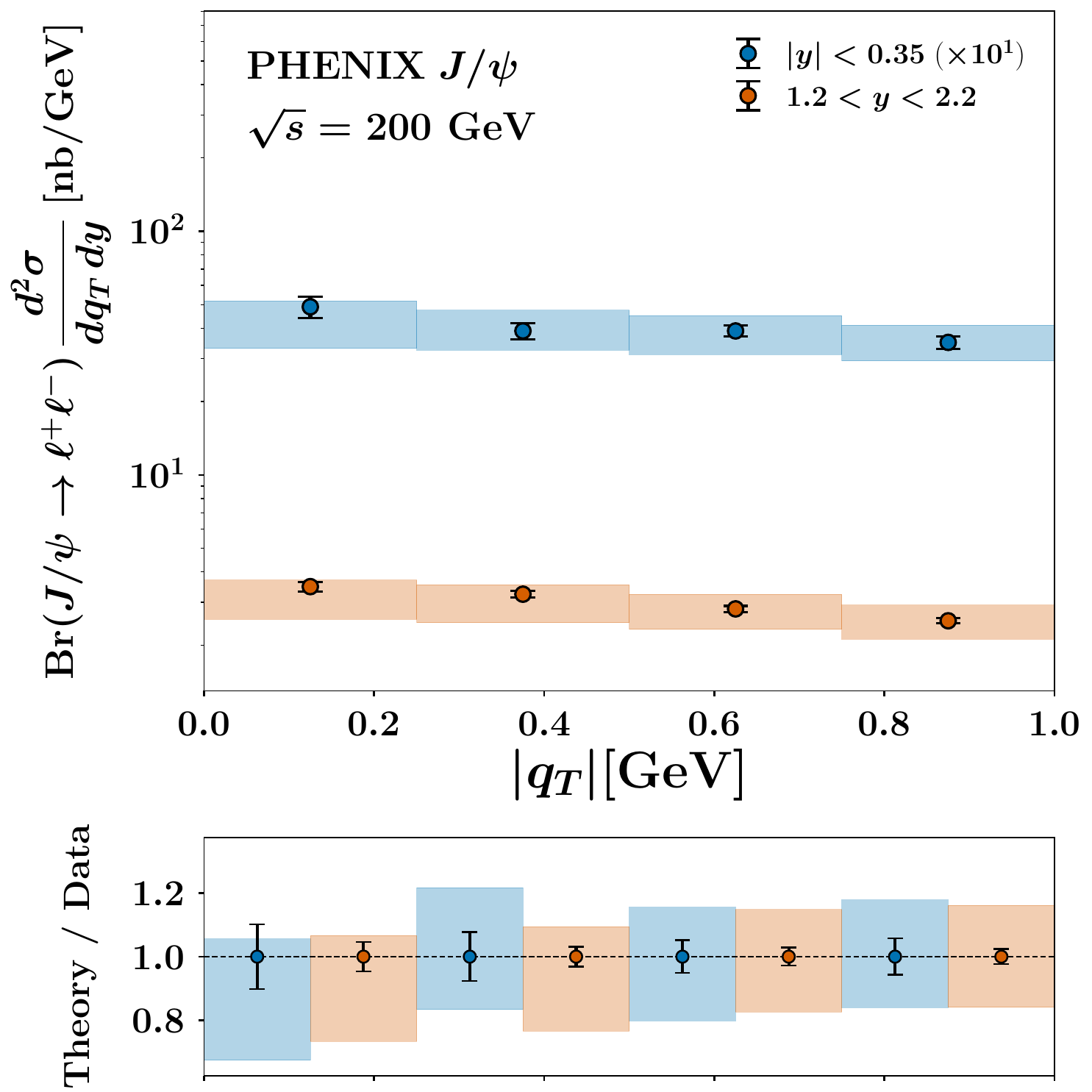}\hspace{0.04\textwidth}
\includegraphics[width=0.40\textwidth, keepaspectratio]{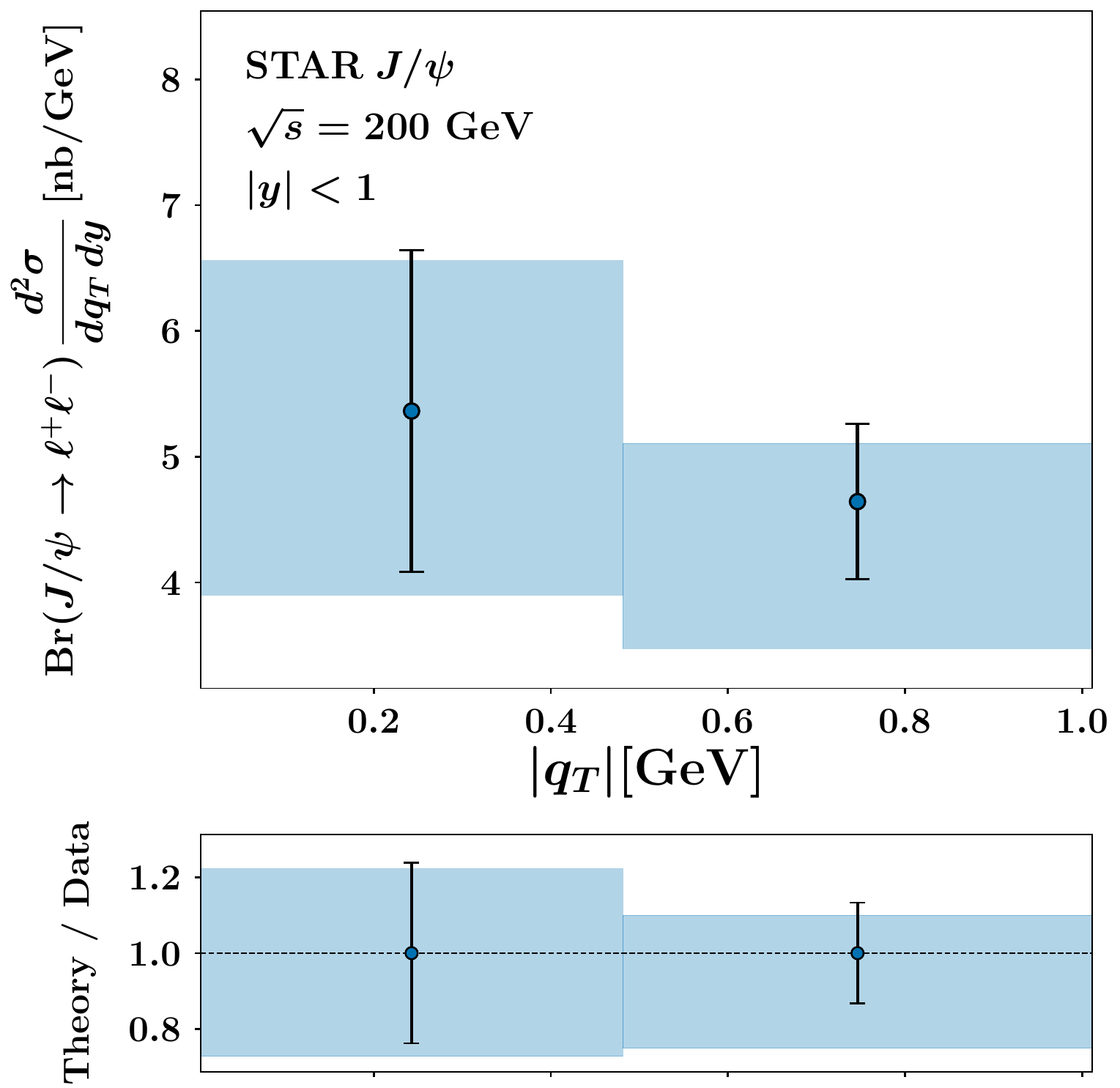}
\caption{Comparison between the baseline fit and the data on $J/\psi$ production, as a function
of $\qT$: ALICE at different $\sqrt{s}$ (top left), CMS at $\sqrt{s} = 7$~TeV (top right), and
PHENIX (bottom left) and STAR (bottom right) at $\sqrt{s} = 200$~GeV. Same notation for panels and boxes as in
Fig.~\ref{f:comp_Ups_fwd}.}
\label{f:comp_Jpsi_other}
\end{figure*}

In Figs.~\ref{f:comp_Ups_fwd}--\ref{f:comp_Jpsi_other} we compare our results  with all the data included in the fit, represented with colored boxes and points, respectively. Each panel collects the data of one experiment at a given center-of-mass energy $\sqrt{s}$, with different rapidity bins shown in different colors. For readability, when a panel contains more than one rapidity bin the cross sections are rescaled by the order of magnitude indicated in the legend. The upper panels display the differential cross section  as a function of the quarkonium transverse momentum $\qT$, multiplied by the branching ratio when applicable. The width of each box spans the width of the $\qT$ bin, while its height indicates the 68\% confidence interval of the fit results, which include the shifts due to the correlated uncertainties. The error bars on the data are the uncorrelated experimental uncertainties.

The lower panels show the ratio between theory and data. In this case, the height of the boxes reflects mostly the uncertainty on the normalization of the fit results. As in standard TMD fits, it receives a contribution from the shifts induced by the correlated uncertainties in the data through the penalty term $\chi^2_\lambda$. In our case, it also receives a contribution from the uncertainty on the parameters $N_{\mathcal Q}$, which rescale the combination of CO LDMEs acting as an overall normalization factor. For this reason, the boxes can be larger than the error bars of the data.

Fig.~\ref{f:comp_Ups_fwd} shows the comparison between fit results for $\Upsilon(1S)$ production, as function of $\qT$ at forward rapidity, and data from LHCb at $\sqrt{s} = 7$, 8, and 13~TeV and from ALICE at $\sqrt{s} = 8$~TeV. The fit reproduces the data in all rapidity bins from $2 < y < 2.5$ up to $4 < y < 4.5$, and at all energies. The largest deviation is in the most forward bin at 13~TeV, where the fit overshoots the data by about 15--20\%. The height of the boxes decreases with increasing energy, from 10--30\% at 7~TeV to a few percent at 13~TeV.

Fig.~\ref{f:comp_Ups_central} shows the comparison between fit results for $\Upsilon(1S)$ production, as function of $\qT$ at central rapidity, and data from ATLAS at $\sqrt{s} = 7$~TeV, CMS at $\sqrt{s} = 7$~TeV, CDF at $\sqrt{s} = 1.8$~TeV, and STAR at $\sqrt{s} = 500$~GeV. The ATLAS and CDF data are well described. For CMS and STAR, which have only three and two points, respectively, the largest contribution to the $\chi^2_0/N_{\rm dat}$ comes from a single point: the fit undershoots the central CMS point by about 10\% and overshoots the second STAR point by about 25\%.

Fig.~\ref{f:comp_E866} shows the E866 data for $p+p$ and $p+d$ collisions at $\sqrt{s} = 38.8$~GeV. The fit agrees with both datasets within about 10\%. This proves that the fit describes $\Upsilon(1S)$ production across the entire energy range from fixed-target up to
the LHC.

Fig.~\ref{f:comp_Jpsi_LHCb} shows the LHCb data on $J/\psi$ production at $\sqrt{s} = 5$, 7, 8, and 13~TeV. The fit agrees with them within a few percent in almost all rapidity bins. The only
sizable deviation, by about 20\%, is at 7~TeV in the lowest rapidity bin $2 < y < 2.5$. 

Finally, Fig.~\ref{f:comp_Jpsi_other} shows the remaining $J/\psi$ data: ALICE, where data at different energies are collected in the same panel, CMS at $\sqrt{s} = 7$~TeV, and PHENIX and STAR at $\sqrt{s} = 200$~GeV. The fit describes all these data well. The only exception is the ALICE data point at $\sqrt{s} = 8$~TeV, where the fit undershoots it by about 15\%.

\begin{figure}[h]
\centering
\includegraphics[width=0.7\textwidth]{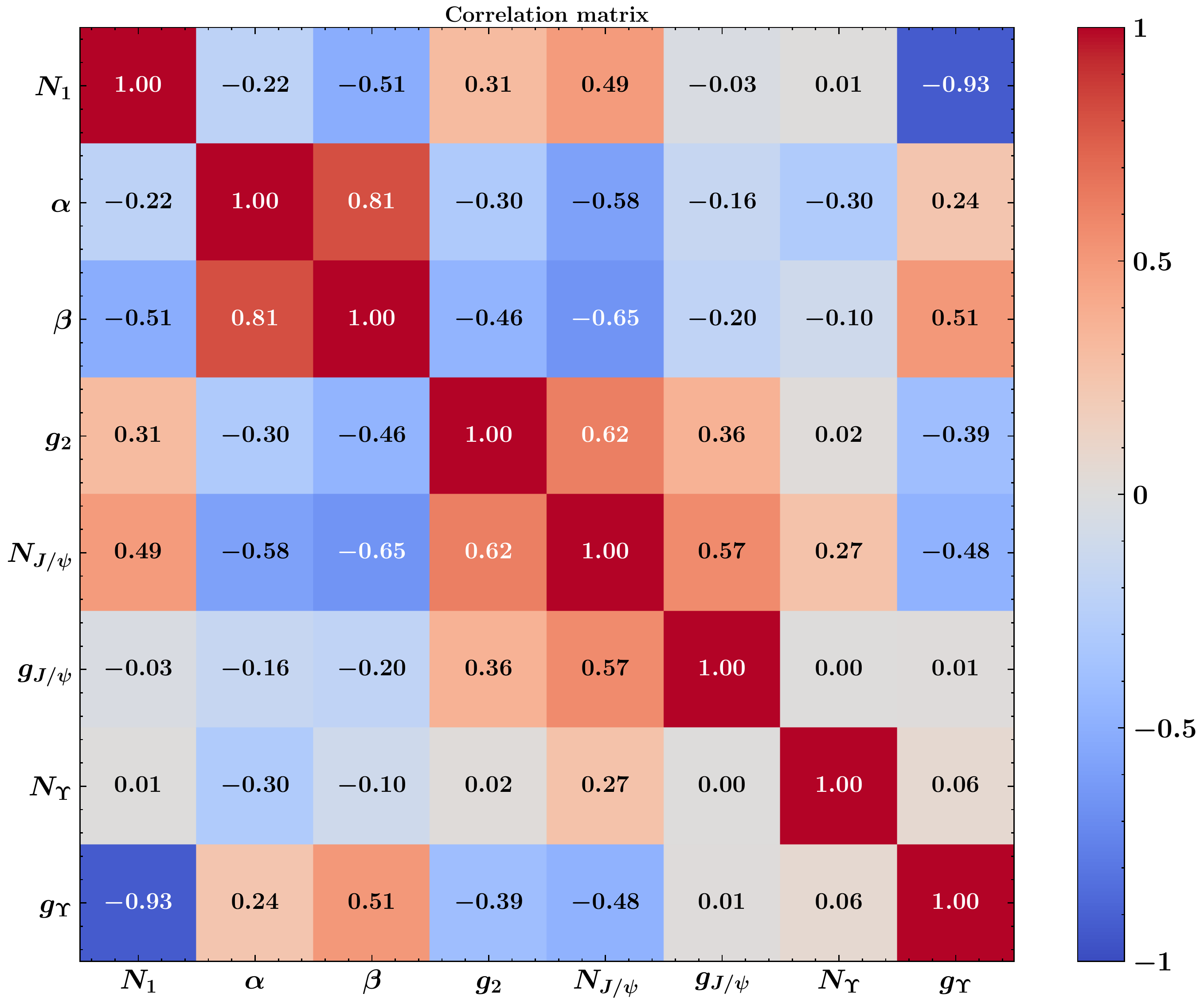}
\caption{Spearman's rank correlation matrix of the parameters of the baseline fit, computed over 200 Monte Carlo replicas.}
\label{f:corr_matrix}
\end{figure}

Table~\ref{t:parameters} reports the values of the fitted parameters, given as the central value and the half-width of the 68\% confidence interval over the Monte Carlo replicas.
\begin{table}[h!]
\centering
\renewcommand{\arraystretch}{1.3}
\begin{tabular}{|c|c|}
\hline
Parameter & Value \\
\hline
$N_1$ [GeV$^2$] & $0.48 \pm 0.14$ \\
\hline
$\alpha$ & $0.474 \pm 0.064$ \\
\hline
$\beta$ & $11.9 \pm 1.7$ \\
\hline
$g_2$ [GeV$^2$] & $0.0253 \pm 0.0053$ \\
\hline
$N_{J/\psi}$ & $1.65 \pm 0.21$ \\
\hline
$g_{J/\psi}$ [GeV$^2$] & $0.106 \pm 0.066$ \\
\hline
$N_{\Upsilon}$ & $3.288 \pm 0.074$ \\
\hline
$g_{\Upsilon}$ [GeV$^2$] & $0.21 \pm 0.17$ \\
\hline
\end{tabular}
\caption{Parameters of the baseline fit: central value and half-width of the 68\% confidence interval over the Monte Carlo replicas.}
\label{t:parameters}
\end{table}
The best constrained parameters are the normalizations of the shape functions, $N_\Upsilon$ and $N_{J/\psi}$, which are determined with small uncertainties. The parameters of the intrinsic gluon TMD PDF are also reasonably well constrained. The only exception is the small parameter $g_2$ of the Collins--Soper kernel. We believe that it is a consequence of the degeneracy between the nonperturbative Collins--Soper kernel and the shape functions discussed above. The degeneracy is visible also in the anticorrelation between $g_2$ and $g_\Upsilon$, $-0.39$, as it is displayed in the correlation matrix of Fig.~\ref{f:corr_matrix}, where we compute the Spearman's rank correlation over the replicas. The strongest correlation, $-0.93$, is between $N_1$ and $g_\Upsilon$: the intrinsic width of the gluon TMD and the width of the $\Upsilon$ shape function add up in the cross section, such that a wider gluon TMD can be compensated by a narrower shape function.
 
\begin{figure*}[h!]
\centering
\includegraphics[width=0.8\textwidth]{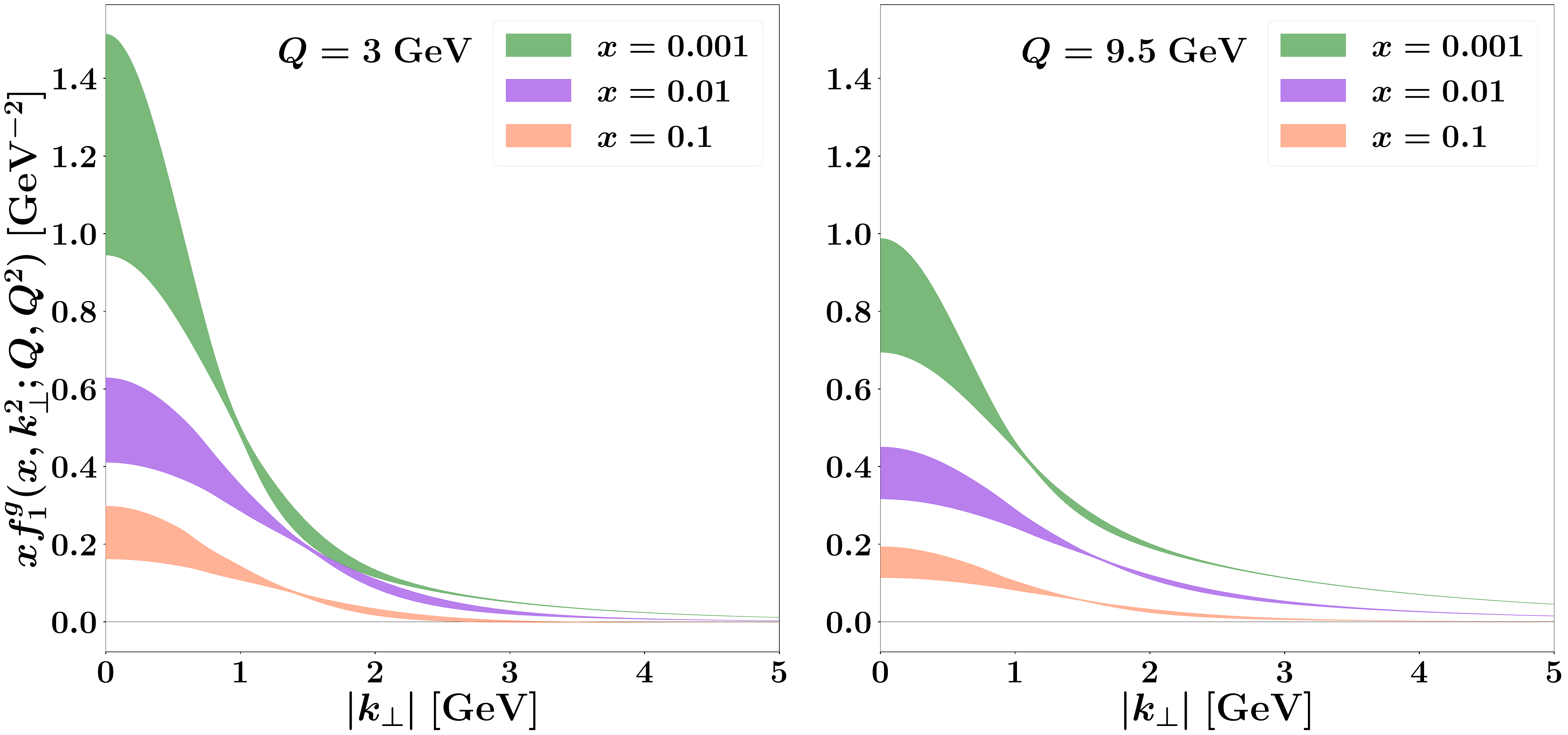}
\caption{Unpolarized gluon TMD $x f_1^g(x, k_\perp^2; Q, Q^2)$ from the baseline fit as a function of $|k_\perp|$, at $Q = 3$~GeV (left) and $Q = 9.5$~GeV (right), for $x = 10^{-3}$,
$10^{-2}$, and $10^{-1}$. The bands show the 68\% confidence interval of the Monte Carlo replicas.}
\label{f:gluon_TMD}
\end{figure*}

In Fig.~\ref{f:gluon_TMD} we show the unpolarized gluon TMD, $x f_1^g(x, k_\perp^2; \mu, \zeta)$, extracted from the baseline fit, as a function of the transverse momentum $|k_\perp|$. The TMD is evaluated at $\mu = \sqrt{\zeta} = Q = 3$ GeV (left panel) and 9.5 GeV (right panel), and for three values of $x$: $10^{-3}$, $10^{-2}$, and $10^{-1}$. The bands represent the 68\% confidence interval of the Monte Carlo replicas. The comparison between different values of $x$ shows a hint of $x$ dependence in the transverse momentum distribution: at $Q = 3$~GeV, the TMD at $x = 10^{-3}$ is slightly more peaked than the one at $x = 10^{-1}$. The comparison between the two scales shows instead the effect of TMD evolution, which lowers the peak of the distributions and shifts them towards larger values of $|k_\perp|$.

\begin{figure*}[h!]
\centering
\includegraphics[width=0.8\textwidth]{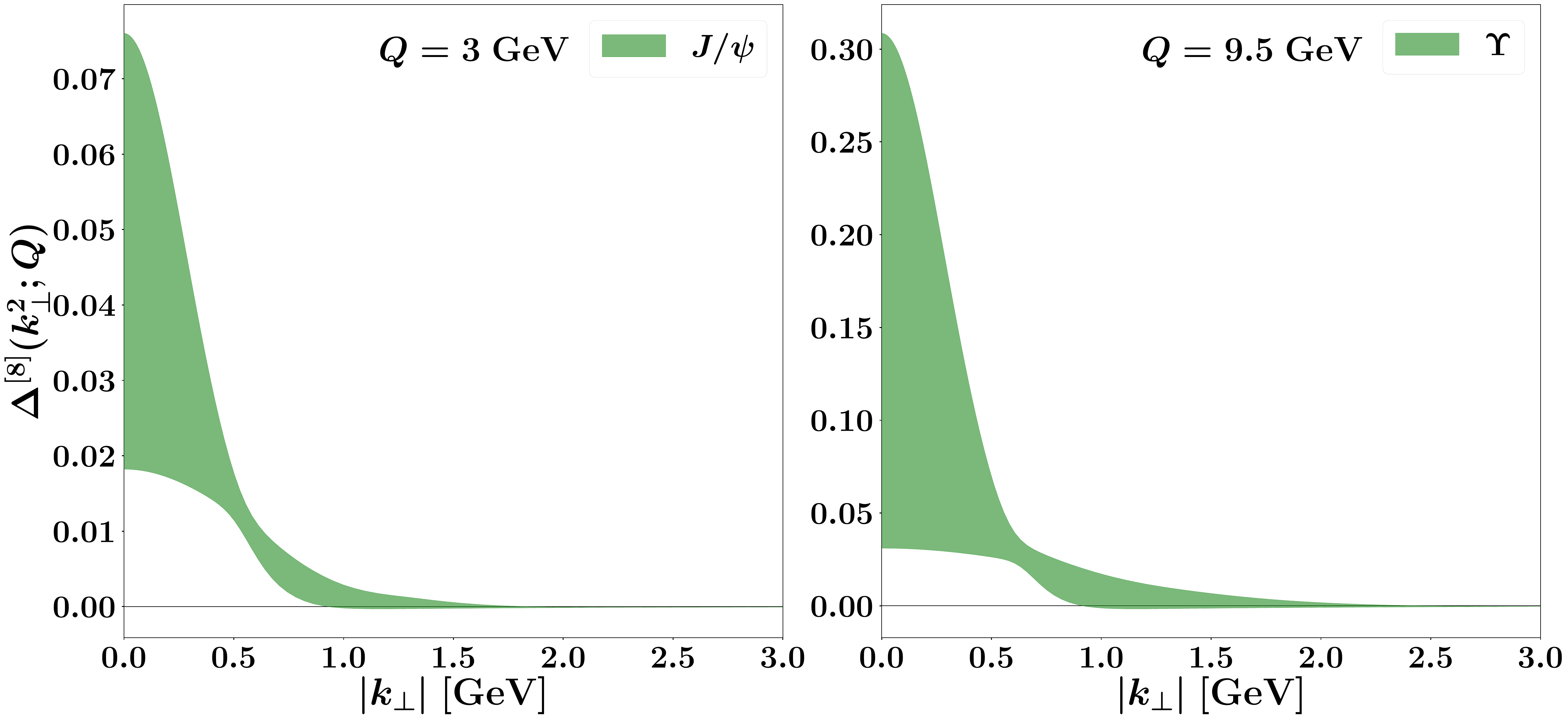}
\caption{TMD shape functions of the $J/\psi$ at $Q = 3$~GeV (left) and of the $\Upsilon(1S)$ at
$Q = 9.5$~GeV (right) from the baseline fit, as a function of $|k_\perp|$. The bands show the
68\% confidence interval of the Monte Carlo replicas.}
\label{f:shape_functions}
\end{figure*}

In Fig.~\ref{f:shape_functions} we show the TMD shape functions of the $J/\psi$ at $Q = 3$~GeV (left) and of the $\Upsilon(1S)$ at $Q = 9.5$~GeV (right), as functions of the transverse momentum $|k_\perp|$. They are obtained from the Fourier transform of the CO ShF of Eq.~\eqref{e:ShF_gauss}, after applying perturbative evolution from the scale $\mu_{b_*}$ to $Q$. The bands represent again the 68\% confidence interval of the replicas. The uncertainty on the TMD ShFs is sizable. This is expected, since the parameters of the Gaussian damping, $g_{J/\psi}$ and $g_\Upsilon$, are only loosely constrained by the data (see Table~\ref{t:parameters}). Moreover, the TMD ShF depends on the choice of the $b_*$ prescription, which cannot be constrained by present data (see Sec.~\ref{sec:bstar} for more details).

\subsection{Fit with only perturbative evolution for TMD ShFs}
\label{sec:only-CSK-fit}

As discussed at the beginning of this section, the nonperturbative Collins--Soper kernel and the shape functions enter the cross section of each quarkonium family only through the combination $g_2 \ln(M_{\mathcal Q}^2/Q_0^2) + g_{\mathcal Q}$. In the baseline fit, this degeneracy leaves $g_2$ poorly constrained and close to the lower bound of the fit in most replicas. A first way to remove the degeneracy is to repeat the analysis of the baseline fit by imposing $g_{J/\psi} = g_\Upsilon = 0$. In this configuration, the nonperturbative part of the shape functions in Eq.~\eqref{e:ShF_gauss} reduces to the normalizations $N_{J/\psi}$ and $N_\Upsilon$. In this way, we fit only the multiplicative factors of the color-octet LDMEs, and the broadening in $\bT$ is entirely attributed to the Collins--Soper kernel. The model has then six free parameters.

For the central replica we obtain $\chi^2_0/N_{\rm dat} = 0.95$, slightly worse than the baseline fit ($\chi^2_0/N_{\rm dat} = 0.92$), and with two free parameters less. The worsening is attributed to the low-energy data: $\chi^2_0/N_{\rm dat}$ increases from 0.44 to 0.67 for E866 and from 0.42 to 0.61 for PHENIX, while the description of the other datasets is essentially unchanged.

The parameters of the intrinsic gluon TMD ( $N_1$, $\alpha$, and $\beta$) and the normalizations of the shape functions ($N_{J/\psi}$ and $N_\Upsilon$) are compatible with those of the baseline fit. The parameter of the Collins--Soper kernel changes to $g_2 = 0.047 \pm 0.021$~GeV$^2$: its central value is about twice bigger than the one of the baseline fit, $g_2 = 0.0253 \pm 0.0053$~GeV$^2$.

The significant difference in the extracted values of $g_2$ reflects the current situation. On the one hand, the Collins--Soper kernel for quarks is reasonably determined up to not too large $\bT$, both from phenomenological extractions~\cite{Bacchetta:2022awv,Bacchetta:2024qre,Bacchetta:2025ara,Aslan:2024nqg,Camarda:2025lbt,Moos:2023yfa,Moos:2025sal,Barry:2025glq,Avkhadiev:2025wps,Aglietti:2026bhu,Kang:2024dja,Martinez:2024mou} and lattice QCD calculations~\cite{LatticePartonLPC:2023pdv,Avkhadiev:2024mgd,Bollweg:2024zet,Bollweg:2025iol,Tan:2025ofx,Gao:2026xxh}. On the other hand, for gluons the first lattice QCD calculation has been obtained only recently~\cite{Avkhadiev:2026xyf}, and phenomenological extractions of the gluon TMD are from Higgs production at ATLAS and CMS~\cite{Anedda:2026cox} and di-$J/\psi$ production at LHCb~\cite{Boer:2026icq}. The former phenomenological fit is performed at N$^3$LL accuracy but the gluon Collins--Soper kernel is constrained through a Casimir scaling from the quark one. The latter fit is performed at NNLL accuracy. Moreover, both fits are performed on a limited amount of data.

\begin{figure}[h!]
\centering
\includegraphics[width=0.65\columnwidth]{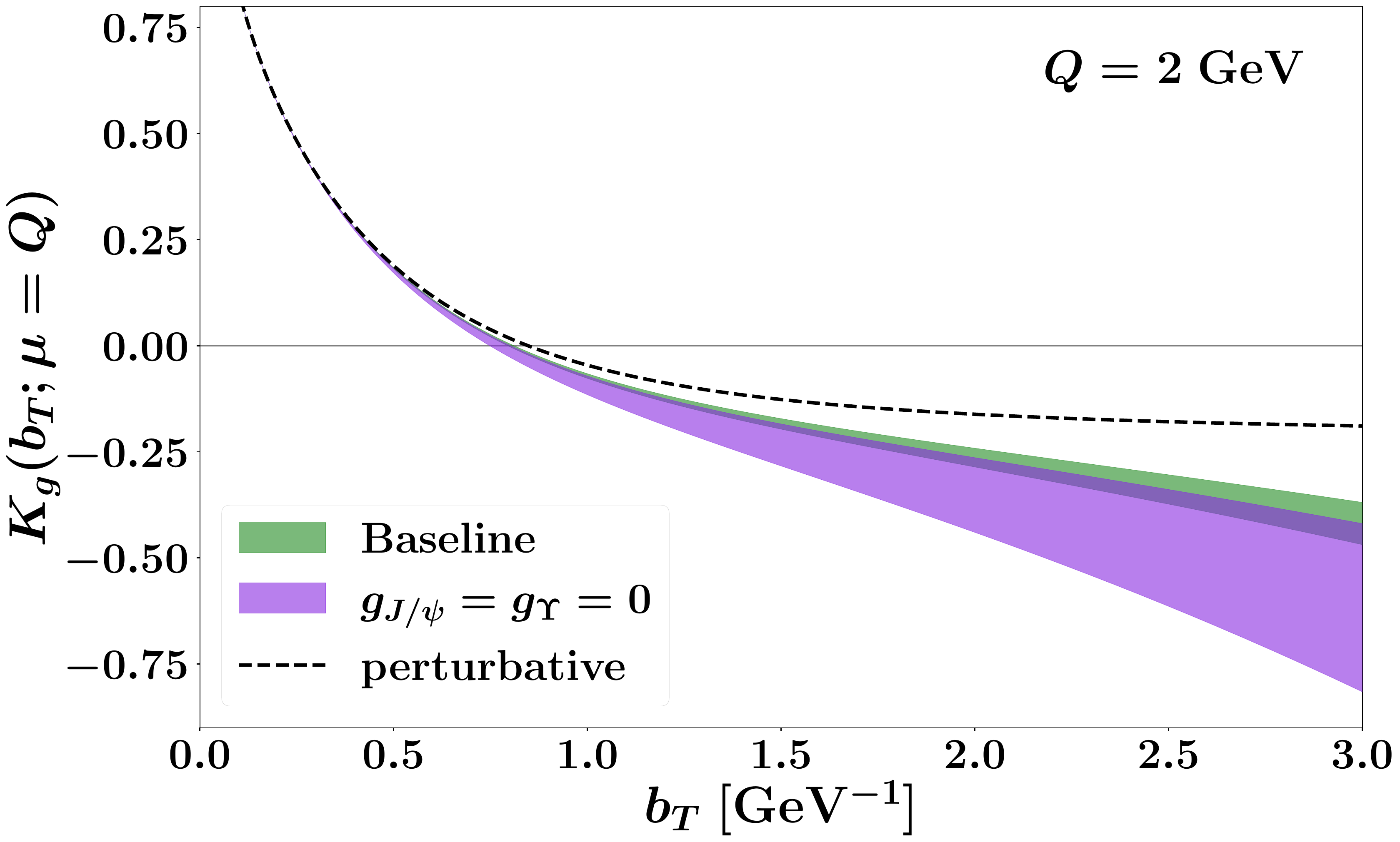}
\caption{Gluon Collins--Soper kernel $K_g(\bT;\mu)$ of Eq.~\eqref{e:CSkernel} at $\mu = Q = 2$~GeV, from the baseline fit and from the fit with $g_{J/\psi} = g_\Upsilon = 0$. The bands show the 68\% confidence interval of the Monte Carlo replicas; the dashed line is the perturbative part $K^{\rm pert}(b_*(\bT);\mu)$, which is the same in the two fits.}
\label{f:CSK_only_kernel}
\end{figure}

We recall that the Collins--Soper kernel is defined as $K_g(\bT;\mu) = \partial \ln \hat f_1^g(x, \bT; \mu, \zeta) / \partial \ln \sqrt{\zeta}$. Using the parameterization of Eq.~\eqref{e:fNP}, it reads 
\begin{equation}
K_g(\bT;\mu) = K_g^{\rm pert}\big(b_*(\bT);\mu\big) - g_2\, \bT^2\,,
\label{e:CSkernel}
\end{equation}
where $K_g^{\rm pert}$ is the perturbative part. In Fig.~\ref{f:CSK_only_kernel}, we compare $K_g$ as a function of $\bT$ at $\mu = \sqrt{\zeta} = Q = 2$~GeV, obtained in the baseline fit and in the fit with $g_{J/\psi} = g_{\Upsilon} = 0$, where $K_g^{\rm pert}$ is computed at the same perturbative order and with the same $b_*$ prescription as in the fits. The perturbative part (dashed line) is the same in the two fits, the difference between the two bands comes only from $g_2$: with $g_{J/\psi} = g_\Upsilon = 0$ the kernel decreases faster at large $\bT$, and its uncertainty band is about three times wider than in the baseline fit. The two bands overlap only partially.
In both configurations, our kernel appears to be smaller in magnitude than the lattice results of Ref.~\cite{Avkhadiev:2026xyf} at the same scale. 

\begin{figure*}[h!]
\centering
\includegraphics[width=0.8\textwidth]{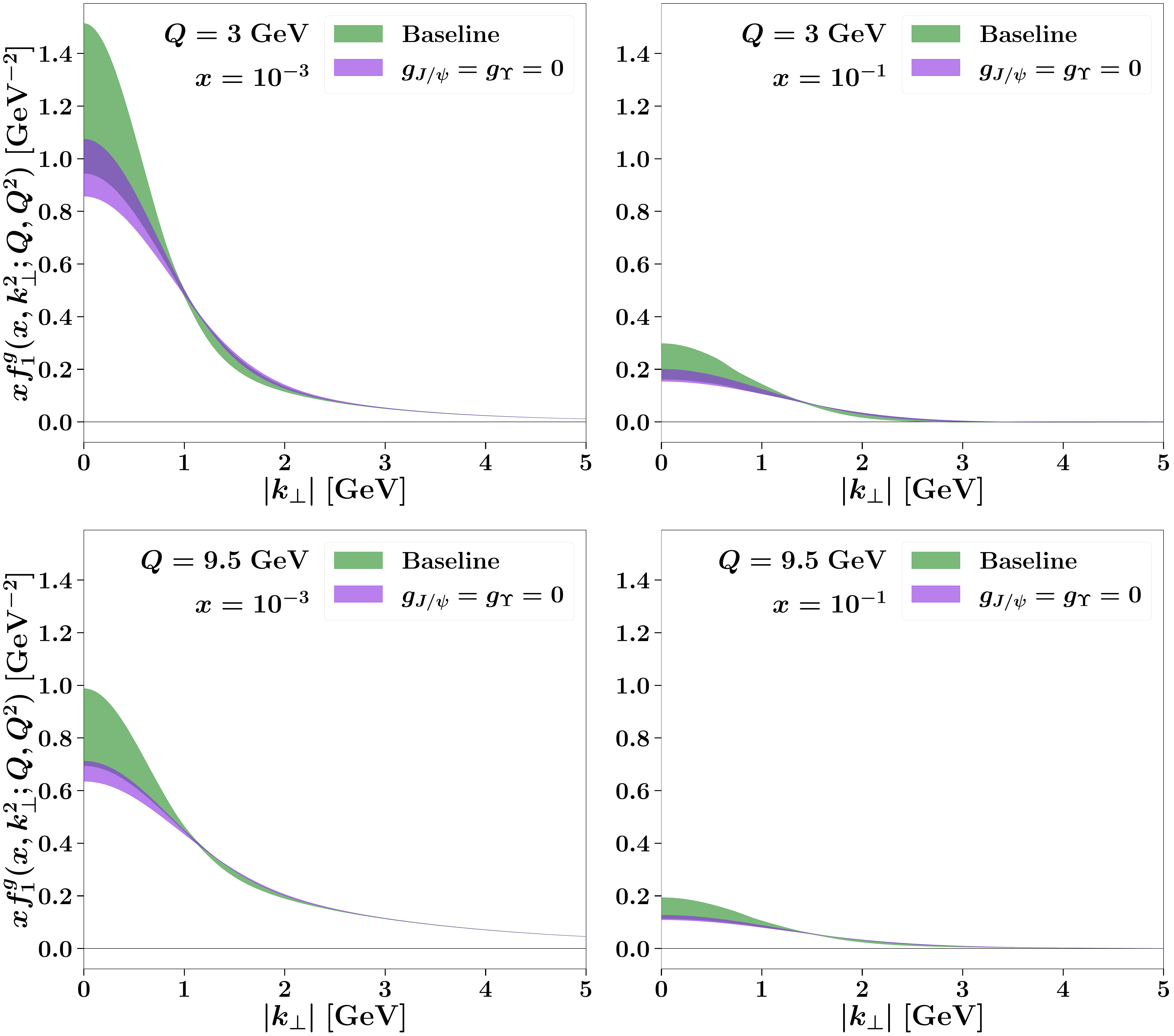}
\caption{Unpolarized gluon TMD PDF $x f_1^g(x, k_\perp^2; Q, Q^2)$ at $Q = 3$~GeV (upper panels) and $Q = 9.5$~GeV (lower panels) as a function of $|k_\perp|$, from the baseline fit and from the fit with $g_{J/\psi} = g_\Upsilon = 0$, for $x = 10^{-3}$ (left panels) and $x = 10^{-1}$ (right panels). The bands show the 68\% confidence interval of the Monte Carlo replicas.}
\label{f:CSK_only_TMD}
\end{figure*}

In Fig.~\ref{f:CSK_only_TMD}, we compare the unpolarized gluon TMDs of the two fits at $Q = 3$~GeV (upper panels) and $Q=9.5$ GeV (lower panels), for $x = 10^{-3}$ (left) and $x = 10^{-1}$ (right). The bands of the two fits partly overlap, but with $g_{J/\psi} = g_\Upsilon = 0$ the TMDs are lower at small $|k_\perp|$ and broader. Since the shape functions have no Gaussian damping in this configuration, the broadening is transferred to the gluon TMDs through larger values of $N_1$ and $g_2$. The uncertainty bands are also about three times narrower than in the baseline fit at small $|k_\perp|$: removing the effect of $g_\Upsilon$ removes the strong anticorrelation between $N_1$ and $g_\Upsilon$ observed in the baseline fit (Fig.~\ref{f:corr_matrix}).

\subsection{Fit with only perturbative evolution for gluon TMDs}
\label{sec:no-CSK-fit}

The second option to remove the degeneracy between the nonperturbative Collins--Soper kernel and the shape functions is based on repeating the analysis of the baseline fit with $g_2 = 0$. In this configuration, the Collins--Soper kernel reduces to its perturbative part and the difference between the transverse-momentum broadening of $J/\psi$ and $\Upsilon$ production is entirely attributed to the Gaussian damping of the shape functions in Eq.~\eqref{e:ShF_gauss} through the $g_{J/\psi}$ and $g_\Upsilon$ parameters. In this case, the model has seven free parameters.

For the central replica we obtain $\chi^2_0/N_{\rm dat} = 0.90$, comparable to the one of the baseline fit ($\chi^2_0/N_{\rm dat} = 0.92$) with one less free parameter, and the values of $\chi^2_0/N_{\rm dat}$ of the individual datasets are about the same as in the baseline fit.

The parameters of the intrinsic gluon TMD  ($N_1$, $\alpha$, and $\beta$) and the normalizations of the shape functions ($N_{J/\psi}$ and $N_\Upsilon$) are compatible with those of the baseline fit. The largest difference is in the Gaussian damping of the $\Upsilon$ shape function, which becomes $g_\Upsilon = 0.39 \pm 0.09$~GeV$^2$: its central value is about twice bigger than the one of the baseline fit  ($g_\Upsilon = 0.21 \pm 0.17$~GeV$^2$). In fact, in the baseline fit part of the additional $|k_\perp|$ broadening of $\Upsilon$ production with respect to $J/\psi$ production is due to the term $g_2 \ln(M_{\mathcal Q}^2/Q_0^2)$, which grows with the mass of the quarkonium, while for $g_2 = 0$ it has to be provided entirely by $g_\Upsilon$. On the contrary, the parameter of the $J/\psi$ shape function is $g_{J/\psi} = 0.12 \pm 0.08$~GeV$^2$, hence it is  compatible with the one of the baseline fit ($g_{J/\psi} = 0.106 \pm 0.066$~GeV$^2$).  The strong anticorrelation between $N_1$ and $g_\Upsilon$ ($-0.91$) is the same as in the baseline fit (see Fig.~\ref{f:corr_matrix}).

\begin{figure*}[h!]
\centering
\includegraphics[width=0.8\textwidth]{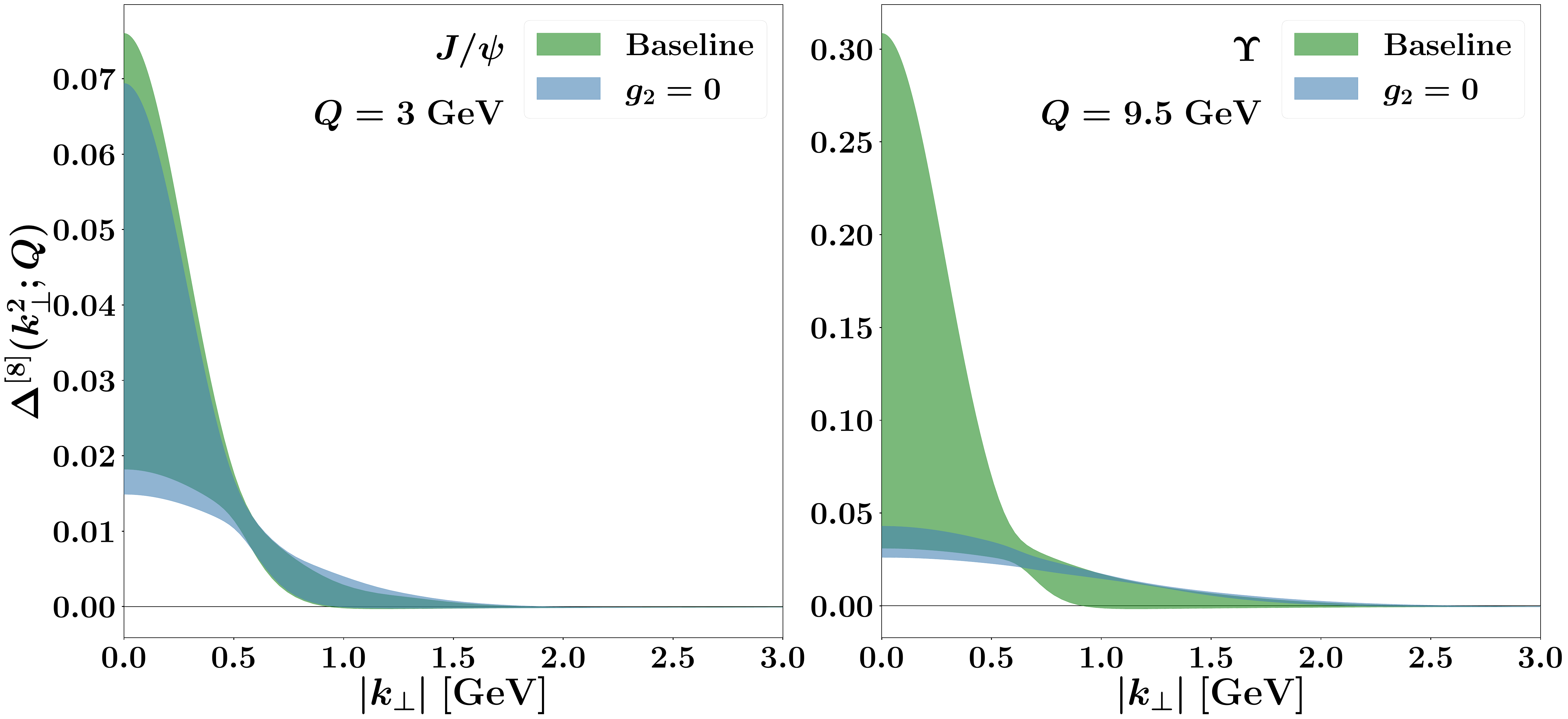}
\caption{TMD shape functions of the $J/\psi$ at $Q = 3$~GeV (left) and of the $\Upsilon(1S)$ at $Q = 9.5$~GeV (right) as a function of $|k_\perp|$, from the baseline fit and from the fit with $g_2 = 0$. The bands show the 68\% confidence interval of the Monte Carlo replicas.}
\label{f:noCSK_ShF}
\end{figure*}

In Fig.~\ref{f:noCSK_ShF} we compare the shape functions of the two fits for $J/\psi$ (left panel) and $\Upsilon$ (right panel), as functions of $|k_\perp|$. The shape function of
the $J/\psi$ is essentially unchanged. The result of the $g_2=0$ fit for the $\Upsilon$ is instead broader and much better
determined than in the baseline fit: the larger value of $g_\Upsilon$ excludes replicas with small $g_\Upsilon$, which are responsible for the peaked shape of the baseline fit.

\begin{figure*}[h!]
\centering
\includegraphics[width=0.8\textwidth]{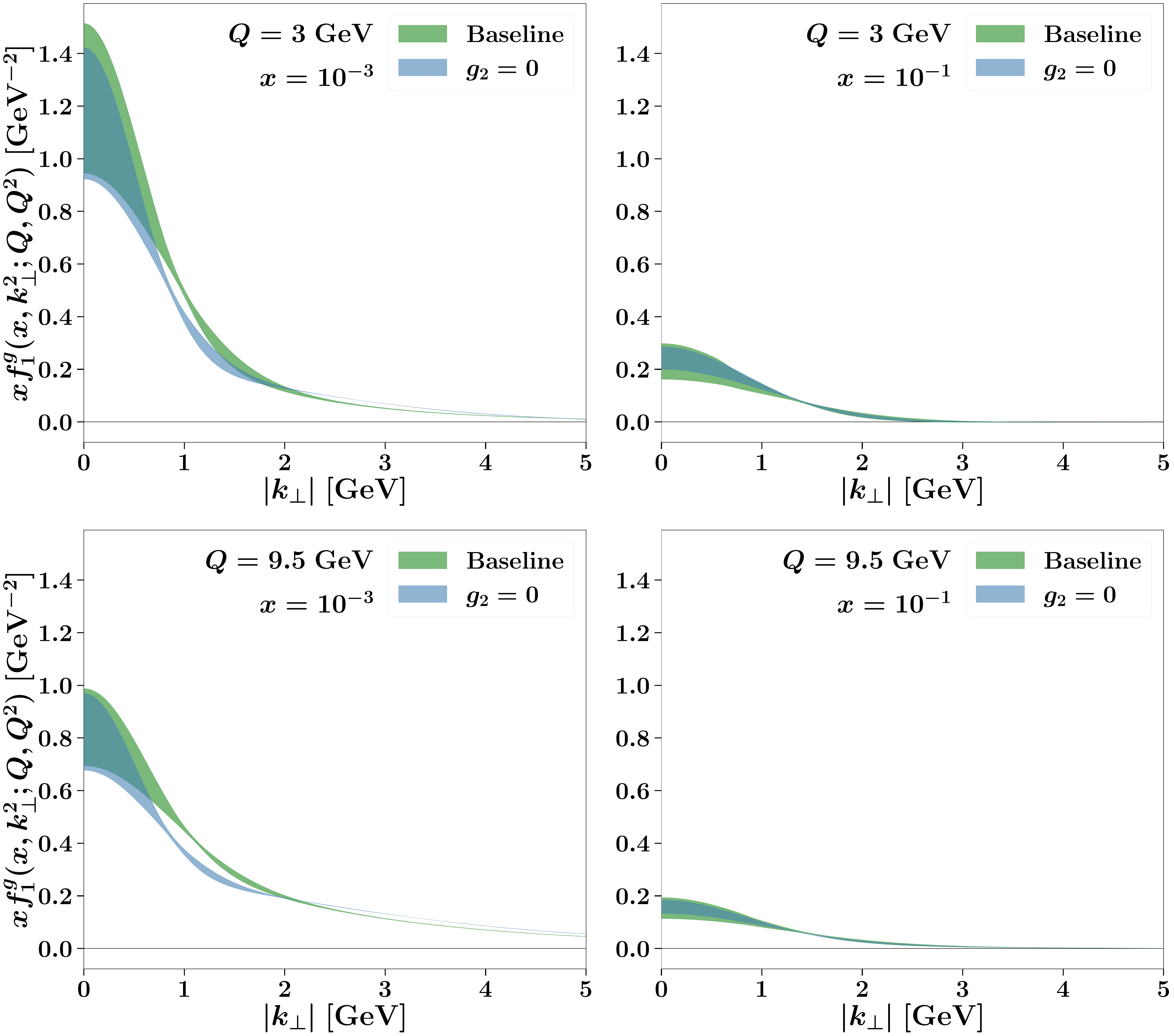}
\caption{Unpolarized gluon TMD $x f_1^g(x, k_\perp^2; Q, Q^2)$ at $Q = 3$~GeV (upper panels) and at $Q = 9.5$~GeV (lower panels) as a function of $|k_\perp|$ for $x = 10^{-3}$ (left) and $x = 10^{-1}$ (right), from the baseline fit and from the fit with $g_2 = 0$. The bands show the 68\% confidence interval of the Monte Carlo replicas.}
\label{f:noCSk_perpMD}
\end{figure*}

In Fig.~\ref{f:noCSk_perpMD}, we compare the unpolarized gluon TMDs of the two fits at $Q = 3$~GeV (upper panels) and at $Q = 9.5$~GeV (lower panels), for $x = 10^{-3}$ (left) and $x = 10^{-1}$ (right). The bands of the two fits overlap. Contrary to the fit with $g_{J/\psi} = g_\Upsilon = 0$ in Sec.~\ref{sec:only-CSK-fit}, with $g_2 = 0$ the TMDs are slightly narrower at small $|k_\perp|$, since the nonperturbative part of the TMD evolution is absent and $N_1$ is slightly smaller. At $x = 10^{-1}$, the uncertainty band is also narrower than in the baseline fit.

\subsection{Adopting different $b_\star$-prescriptions}
\label{sec:bstar}

We study also the dependence of our results on the choice of the $b_*$ prescription by repeating the baseline fit with the following prescriptions, keeping the dataset and the nonperturbative model unchanged:
\begin{subequations}
\label{e:bstar}
\begin{align}
b_*^{\text{MAP}p}(\bT) &= b_{\text{max}}
\left( \frac{1 - e^{-\bT^p / b_{\text{max}}^p}}{1 - e^{-\bT^p / b_{\text{min}}^p}} \right)^{1/p},
\quad p = 2 \text{ or } 4\,, \label{e:bstarMAPp} \\
b_*^{\rm CSS}(\bT) & = \frac{\bT}{\sqrt{1 + \dfrac{\bT^2}{b^2_{\rm max}}}} \, .
\label{e:bstarCSS}
\end{align}
\end{subequations}
The values of $b_{\rm min}$ and $b_{\rm max}$ are those of Eq.~\eqref{e:bminmax}. For all prescriptions, $b_*$ saturates at $b_{\rm max}$ for $\bT \to \infty$, but its behavior differs at small $\bT$: for the MAP prescriptions in Eq.~\eqref{e:bstarMAPp} $b_*$ freezes at $b_{\rm min}$, similarly to the one of the baseline fit of Eq.~\eqref{e:bstarECH}, while for the CSS prescription in Eq.~\eqref{e:bstarCSS} $b_*$ has no lower cutoff and $b_* \to \bT$. The power $p$ in the MAP prescriptions determines how rapidly $b_*$ approaches its limits: with $p = 4$ the transitions to $b_{\rm min}$ and $b_{\rm max}$ are sharper.

Table~\ref{t:chi2_bstar} reports the values of $\chi^2_0/N_{\rm dat}$ of the four fits for each experiment and quarkonium state. The CSS prescription gives the best description of the data, $\chi^2_0/N_{\rm dat} = 0.90$. This result is slightly better than the baseline fit mainly because of the E866 data, for which $\chi^2_0/N_{\rm dat}$ decreases from 0.44 to 0.30, and of the STAR $\Upsilon$ data. The MAP prescription with $p = 2$ gives an overall description of the data similar to the baseline fit, $\chi^2_0/N_{\rm dat} = 0.98$, while with $p = 4$ the description clearly worsens, $\chi^2_0/N_{\rm dat} = 1.30$: the $\chi^2$ increases for almost all the datasets, in particular for the $\Upsilon$ data.

\begin{table*}[b!]
\centering
\renewcommand{\arraystretch}{1.3}
\begin{tabular}{|c|c|c|c|c|c|c|}
\hline
Experiment & Quarkonium & $N_{\rm dat}$ & Baseline & MAP ($p = 2$) & MAP ($p = 4$) & CSS \\
\hline
\multirow{2}{*}{ALICE} & $J/\psi$ & 5 & 1.57 & 1.87 & 2.07 & 1.54 \\
\cline{2-7}
 & $\Upsilon(1S)$ & 1 & 0.24 & 0.13 & 0.06 & 0.26 \\
\hline
ATLAS & $\Upsilon(1S)$ & 12 & 1.35 & 1.40 & 1.64 & 1.34 \\
\hline
CDF & $\Upsilon(1S)$ & 4 & 0.26 & 0.64 & 0.68 & 0.27 \\
\hline
\multirow{2}{*}{CMS} & $J/\psi$ & 3 & 0.72 & 0.75 & 0.90 & 0.76 \\
\cline{2-7}
 & $\Upsilon(1S)$ & 3 & 3.21 & 3.74 & 4.96 & 3.18 \\
\hline
E866 & $\Upsilon(1S)$ & 10 & 0.44 & 0.46 & 0.60 & 0.30 \\
\hline
\multirow{2}{*}{LHCb} & $J/\psi$ & 20 & 0.49 & 0.42 & 0.47 & 0.57 \\
\cline{2-7}
 & $\Upsilon(1S)$ & 45 & 0.97 & 1.06 & 1.57 & 0.95 \\
\hline
PHENIX & $J/\psi$ & 8 & 0.42 & 0.41 & 0.58 & 0.47 \\
\hline
\multirow{2}{*}{STAR} & $J/\psi$ & 2 & 0.72 & 0.09 & 0.00 & 0.93 \\
\cline{2-7}
 & $\Upsilon(1S)$ & 2 & 3.13 & 3.23 & 4.35 & 1.77 \\
\hline
\multicolumn{2}{|c|}{Total} & 115 & 0.92 & 0.98 & 1.30 & 0.90 \\
\hline
\end{tabular}
\caption{Values of $\chi^2_0/N_{\rm dat}$ for each experiment and quarkonium state in the baseline fit and in the fits with the $b_*$ prescriptions of Eq.~\eqref{e:bstar}.}
\label{t:chi2_bstar}
\end{table*}

We do not report the values of all the parameters of these fits: since the $b_*$ prescription modifies the perturbative part of the cross section at small and intermediate $\bT$, the nonperturbative parameters change accordingly. We comment only on the parameters of the shape functions and the Collins--Soper kernel $g_2$. The ShF normalizations, which act as multiplicative factors of the CO LDMEs, change by $\lesssim 10$\% for the $\Upsilon$ and by $\lesssim 30$\% for the $J/\psi$. The Gaussian damping of the $J/\psi$ shape function, $g_{J/\psi}$, is stable across the four fits, while $g_\Upsilon$ changes considerably, ranging from a small value with MAP $p = 4$ to a higher one with CSS. Finally, $g_2$ remains stable and small for all the prescriptions. Changing the way in which the perturbative and nonperturbative regions are separated does not change this picture. This is an indirect indication that the small value of $g_2$ is not due to the treatment of the nonperturbative region, but to the interplay between the nonperturbative Collins--Soper kernel and the shape functions discussed at the beginning of this section.

\begin{figure*}[t!]
\centering
\includegraphics[width=0.8\textwidth]{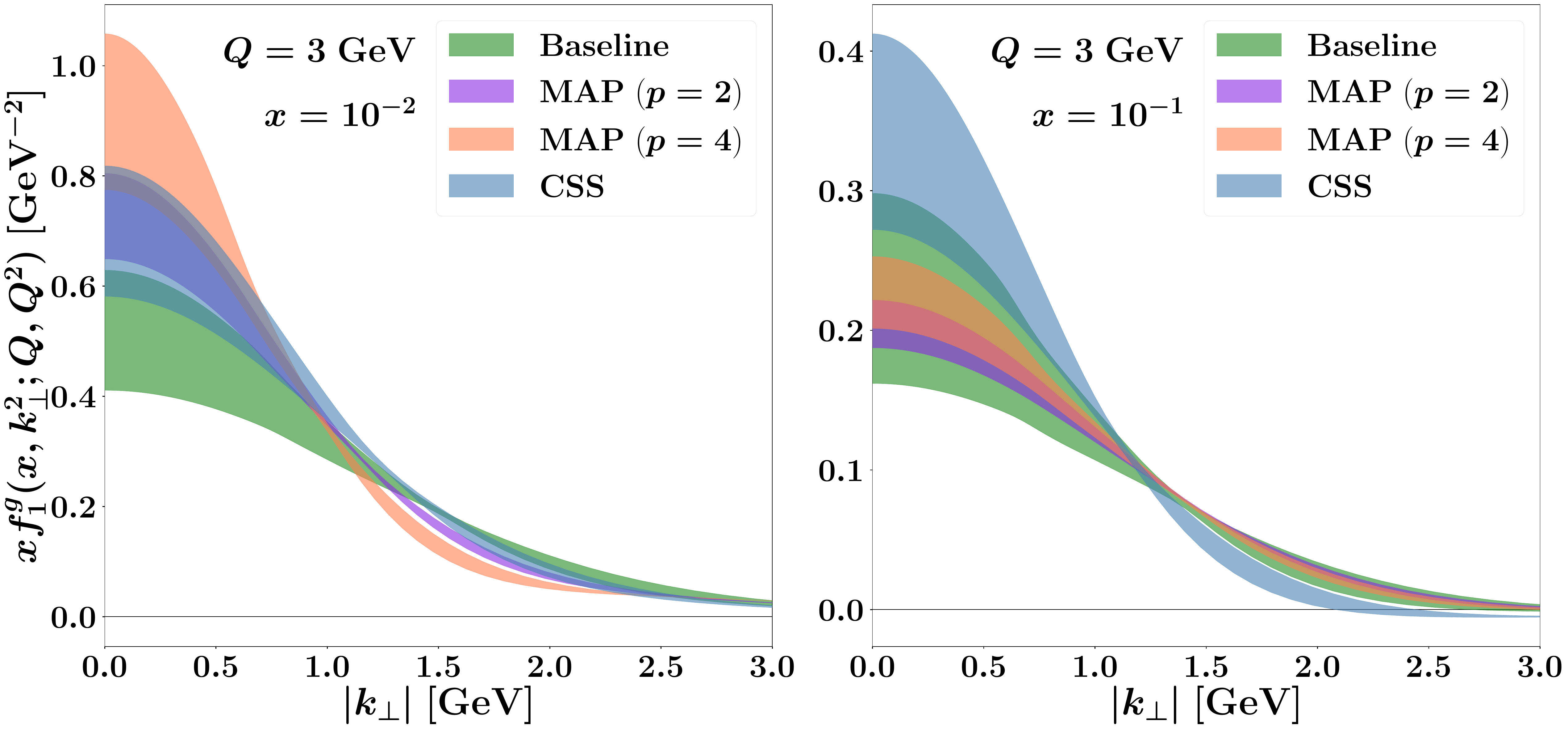}
\caption{Unpolarized gluon TMD $x f_1^g(x, k_\perp^2; Q, Q^2)$ at $Q = 3$~GeV as a function of
$|k_\perp|$ for $x = 10^{-2}$ (left panel) and $x = 10^{-1}$ (right panel), from the baseline fit and from the fits with the $b_*$ prescriptions of Eq.~\eqref{e:bstar} (see text). The bands show the 68\% confidence interval of the Monte Carlo replicas.}
\label{f:bstar_TMD}
\end{figure*}

\begin{figure*}[h!]
\centering
\includegraphics[width=0.8\textwidth]{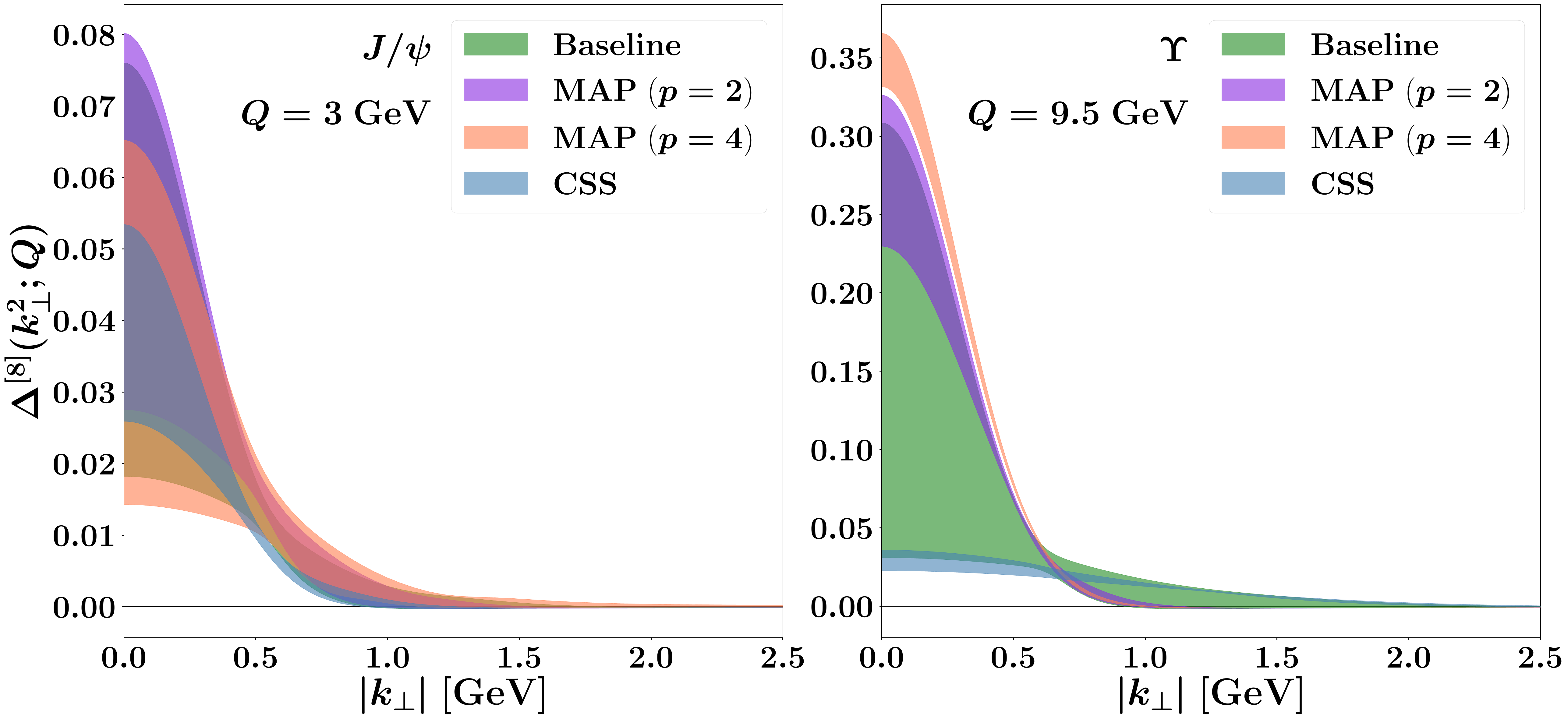}
\caption{TMD shape functions of the $J/\psi$ at $Q = 3$~GeV (left) and of the $\Upsilon(1S)$ at
$Q = 9.5$~GeV (right) as a function of $|k_\perp|$, from the baseline fit and from the fits with the
$b_*$ prescriptions of Eq.~\eqref{e:bstar}. The bands show the 68\% confidence interval of the
Monte Carlo replicas.}
\label{f:bstar_ShF}
\end{figure*}

In Fig.~\ref{f:bstar_TMD} we compare the unpolarized gluon TMDs for the four fits at $Q = 3$~GeV, for $x = 10^{-2}$ (left panel) and $x = 10^{-1}$ (right panel). The TMDs have a similar shape and
extend over the same range of $|k_\perp|$, but there are some differences. At $x = 10^{-2}$, the
TMDs of the MAP prescriptions are sharper than the one of the baseline fit, especially with $p = 4$, while the one of the CSS prescription lies in
between. At $x = 10^{-1}$, the TMDs of the MAP prescriptions are compatible with the one of the
baseline fit, with a narrower uncertainty band, while the one of the CSS prescription is sharper.

In Fig.~\ref{f:bstar_ShF} we compare the TMD shape functions of the four fits. The $J/\psi$ ShFs are compatible within their uncertainties, the one of the MAP prescription with
$p = 4$ being slightly broader. The $\Upsilon$ ShFs instead strongly depend on the prescription, as a consequence of the different values of $g_\Upsilon$: with the MAP prescriptions
they are narrow and peaked at small $|k_\perp|$, while with the CSS prescription it is much broader
and lower. The width of its uncertainty band makes the baseline fit compatible with them.

In summary, our finding is that different $b_*$ prescriptions, even if describing data equally well, have an impact on the extracted gluon TMD and shape functions that is larger than their uncertainties. Therefore, we confirm the finding of Ref.~\cite{Cerutti:2026apy}, namely that the choice of a $b_*$ prescription must be considered as an additional source of uncertainty. 

\subsection{TMD ShFs: an alternative parameterization}
\label{sec:power-law}

In this section, we discuss an alternative parametrization of the TMD shape function based on a power--law choice (see, {\it e.g.},~Refs.~\cite{Boglione:2017jlh, Boglione:2020auc, Boglione:2022nzq, DAlesio:2023ozw}):
\begin{equation}
\label{e:power-law}
    \hat\Delta^{[8]}_{{\rm NP},\Q}(b_T)=N_\Q\,\frac{2}{\Gamma(\alpha_\Delta-1)}\left(\frac{b_T M_\Delta}{2}\right)^{\alpha_\Delta-1}K_{\alpha_\Delta-1}(b_T M_\Delta)
\end{equation}
where $N_\Q$, $\alpha_\Delta$ and $M_\Delta$ are free parameters and $K_{\alpha_\Delta - 1}(b_T M_\Delta)$ is the modified Bessel function of the second kind. 

As for the baseline fit in Sec.~\ref{sec:baseline-fit}, we simultaneously extract all the nonperturbative functions for the gluon TMD, the CSK and the quarkonia ShFs. Once again, we fit 200 Monte Carlo replicas of the experimental data and we obtain $\chi^2_0/N_{\rm dat} = 0.88$. The $\chi^2$ breakdown for each experiment and quarkonium state is summarized in Table~\ref{t:chi2_powerlaw}. Also in this case we do not find any tension between the different experiments, and all penalty contributions are small, indicating that even in this case no large normalization shifts between theory and data are required.

\begin{table}[t!]
\centering
\renewcommand{\arraystretch}{1.3}
\begin{tabular}{|c|c|c|c|c|c|}
\hline
Experiment & Quarkonium & $N_{\rm dat}$ & $\chi^2_D/N_{\rm dat}$ & $\chi^2_\lambda/N_{\rm dat}$ & $\chi^2_0/N_{\rm dat}$ \\
\hline
\multirow{2}{*}{ALICE} & $J/\psi$ & 5 & 1.10 & 0.42 & 1.52 \\
\cline{2-6}
 & $\Upsilon(1S)$ & 1 & 0.18 & 0.01 & 0.19 \\
\hline
ATLAS & $\Upsilon(1S)$ & 12 & 1.03 & 0.44 & 1.47 \\
\hline
CDF & $\Upsilon(1S)$ & 4 & 0.50 & 0.05 & 0.55 \\
\hline
\multirow{2}{*}{CMS} & $J/\psi$ & 3 & 0.17 & 0.61 & 0.78 \\
\cline{2-6}
 & $\Upsilon(1S)$ & 3 & 2.14 & 0.85 & 2.99 \\
\hline
E866 & $\Upsilon(1S)$ & 10 & 0.11 & 0.00 & 0.11 \\
\hline
\multirow{2}{*}{LHCb} & $J/\psi$ & 20 & 0.13 & 0.29 & 0.42 \\
\cline{2-6}
 & $\Upsilon(1S)$ & 45 & 0.77 & 0.20 & 0.97 \\
\hline
PHENIX & $J/\psi$ & 8 & 0.26 & 0.04 & 0.30 \\
\hline
\multirow{2}{*}{STAR} & $J/\psi$ & 2 & 0.15 & 0.39 & 0.54 \\
\cline{2-6}
 & $\Upsilon(1S)$ & 2 & 1.72 & 1.47 & 3.19 \\
\hline
\multicolumn{2}{|c|}{Total} & 115 & 0.62 & 0.27 & 0.88 \\
\hline
\end{tabular}
\caption{Values of $\chi^2_0$, normalized to the number of data points  $N_{\rm dat}$, of the power--law fit for each experiment and quarkonium state, split into the contribution from the data, $\chi^2_D$, and the penalty from the nuisance parameters, $\chi^2_\lambda$ (see Eq.~\eqref{e:chi2terms}).}
\label{t:chi2_powerlaw}
\end{table}

We report in Table~\ref{t:parameters_pl} the values of the fitted parameters, given as the central value and the half-width of the 68\% confidence interval over the Monte Carlo replicas. The comparison between theory and data for this fit is shown in Appendix~\ref{s:app-data-comparison}.
 
\begin{table}[h!]
\centering
\renewcommand{\arraystretch}{1.3}
\begin{tabular}{|c|c|}
\hline
Parameter & Value \\
\hline
$N_1$ [GeV$^2$] & $0.15 \pm 0.13$ \\
\hline
$\alpha$ & $0.62 \pm 0.44$\\
\hline
$\beta$ & $24.6 \pm 5.0$ \\
\hline
$g_2$ [GeV$^2$] & $0.0437 \pm 0.0037$ \\
\hline
$N_{J/\psi}$ & $1.89 \pm 0.15$ \\
\hline
$N_{\Upsilon}$ & $3.38 \pm 0.11$ \\
\hline
$M_\Delta$ [GeV] & $1.92 \pm 0.31$ \\
\hline
$\alpha_\Delta$ & $3.41 \pm 0.87$ \\
\hline
\end{tabular}
\caption{Parameters of the power--law fit: central value and half-width of the 68\% confidence interval over the Monte Carlo replicas.}
\label{t:parameters_pl}
\end{table}

\begin{figure}[h]
\centering
\includegraphics[width=0.7\textwidth]{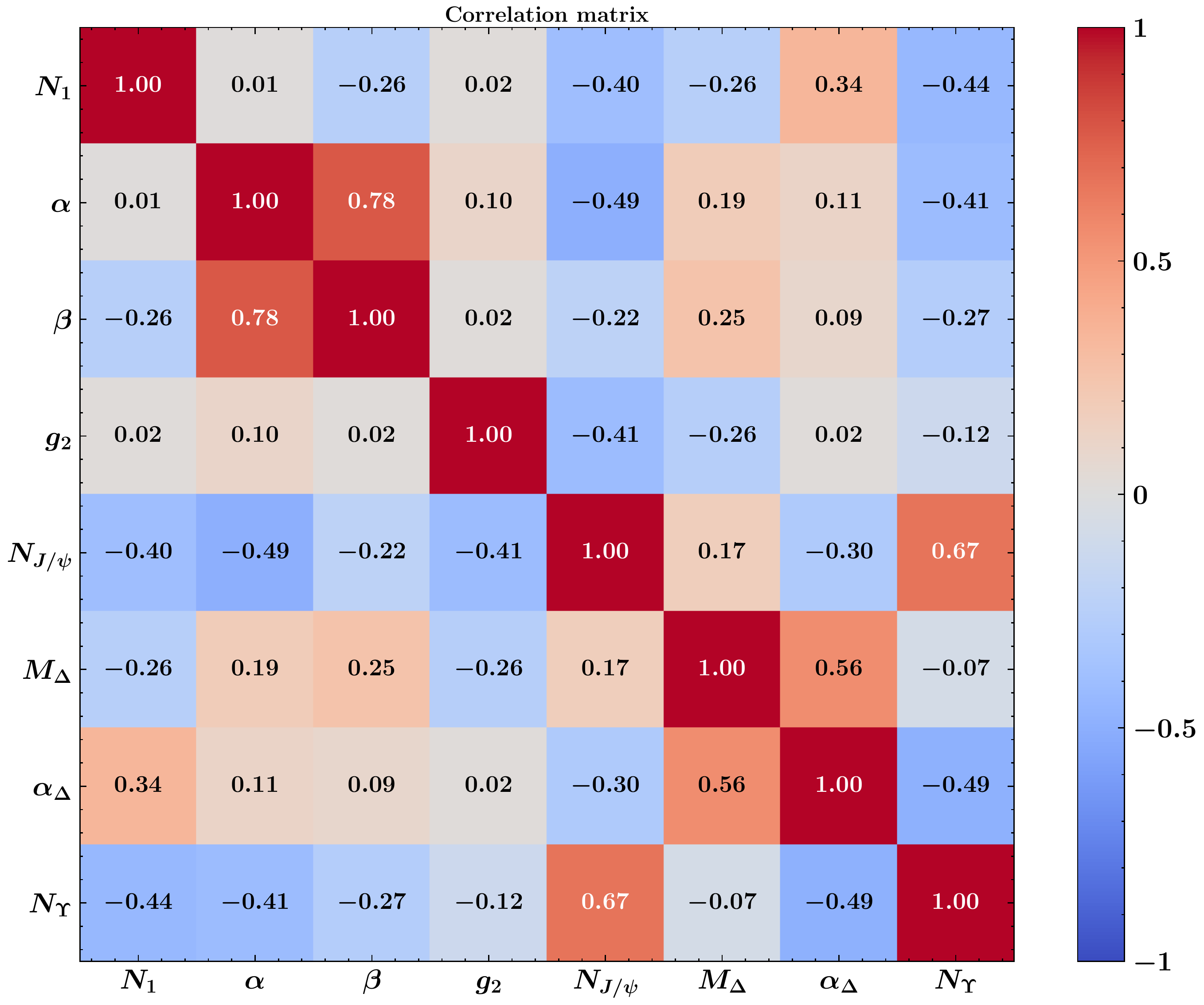}
\caption{Spearman's rank correlation matrix of the parameters of the power--law fit, computed over 200 Monte Carlo replicas.}
\label{f:pl_corr_matrix}
\end{figure}

As for the baseline fit (cfr.~Table~\ref{t:parameters}), the parameters $N_\Upsilon$ and $N_{J/\psi}$ are determined with relative small uncertainties. In Fig.~\ref{f:pl_corr_matrix}, we show the full correlation matrix for the power--law fit, computed again as the Spearman's rank correlation over the replicas. Overall, the degree of correlation seems milder. The strongest correlations are present only in different subsectors involving the parameters of the gluon TMD and the TMD ShF separately. Also in this case, the $g_2$ parameter is small, but at variance with the baseline fit it is no longer strongly (anti)correlated with the ShF parameters. 

\begin{figure}[h!]
\centering
\includegraphics[width=0.7\columnwidth]{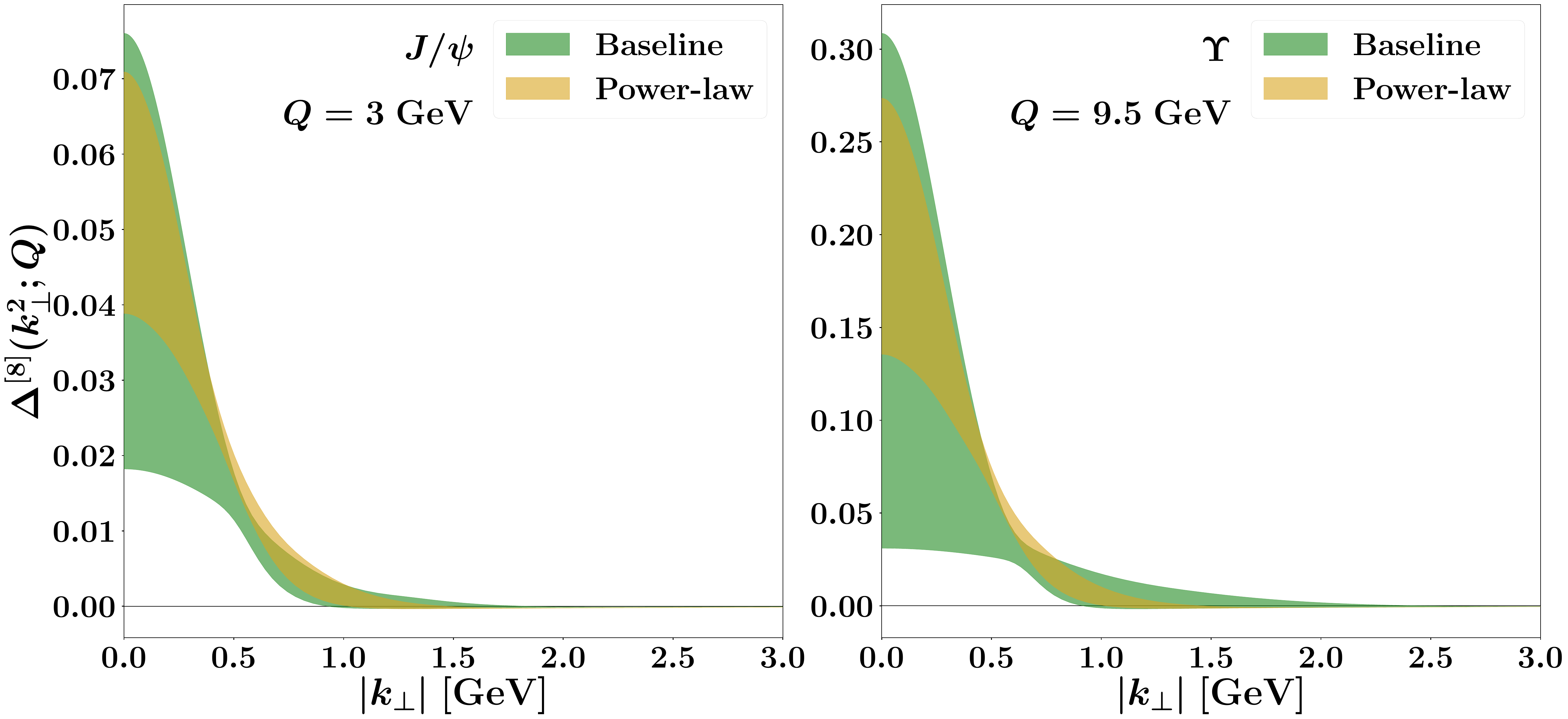}
\caption{TMD shape functions of the $J/\psi$ at $Q = 3$~GeV (left) and of the $\Upsilon(1S)$ at $Q = 9.5$~GeV (right) as a function of $|k_\perp|$, from the baseline fit and from the power--law fit in Eq.~\eqref{e:power-law}. The bands show the 68\% confidence interval of the Monte Carlo replicas.}
\label{f:ShF_comparison}
\end{figure}

In Fig.~\ref{f:ShF_comparison} we present the comparison between the baseline fit and the power--law fit for the TMD shape functions of $J/\psi$ (left panel) and of $\Upsilon(1S)$ (right panel). Both results are similar in size, but the power--law fit gives a reduced uncertainty. Notice also that the shapes of the $J/\psi$ and $\Upsilon(1S)$ ShFs are the same as they share the same $M_\Delta$ and $\alpha_\Delta$ parameters (see Eq.~\eqref{e:power-law}).  The corresponding normalizations have slightly larger absolute values than the baseline fit, but with comparable relative uncertainties (cfr.~Tables~\ref{t:parameters} and~\ref{t:parameters_pl}).

\begin{figure}[h!]
\centering
\includegraphics[width=0.7\columnwidth]{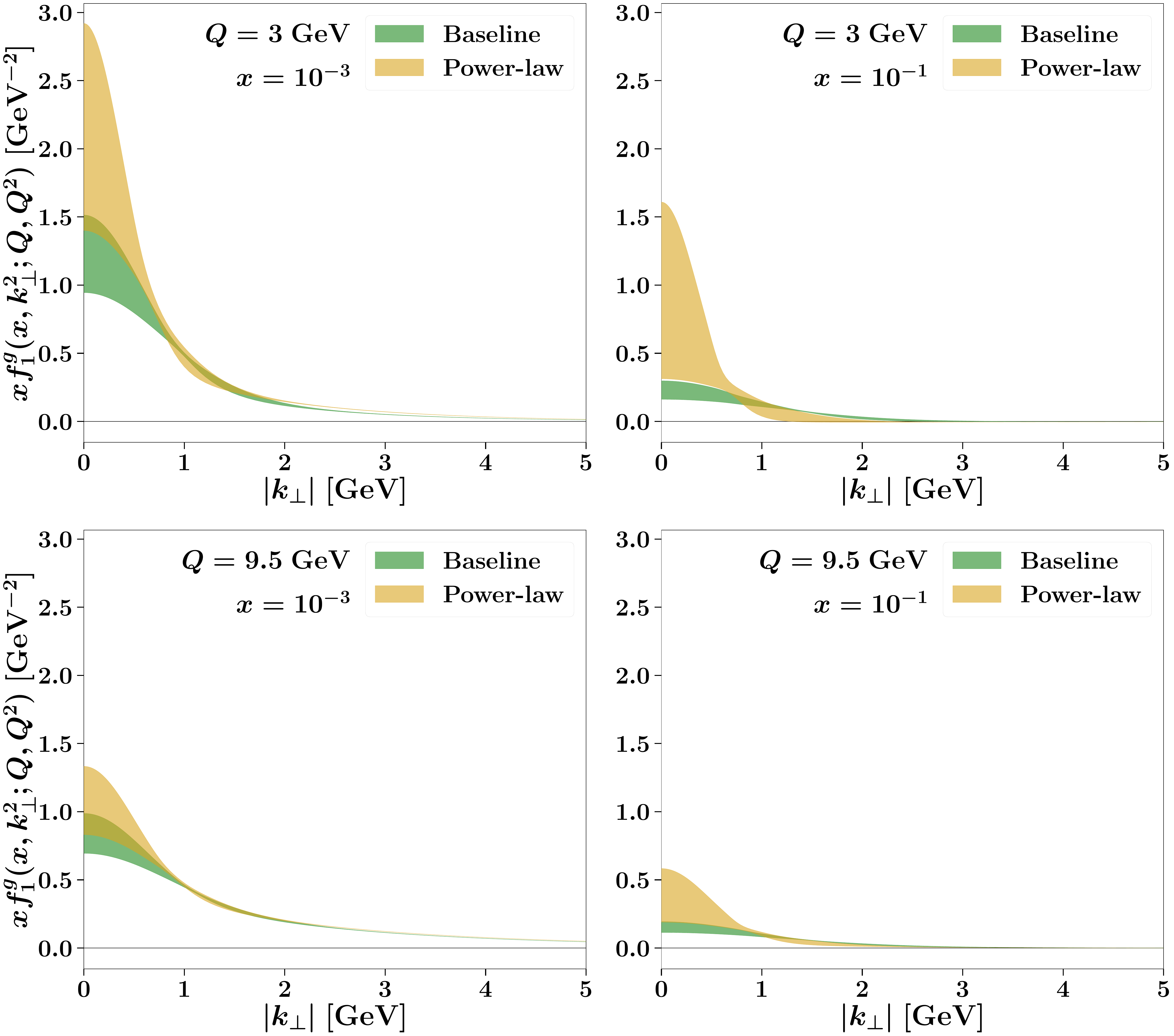}
\caption{Comparison of the unpolarized gluon TMD $x f_1^g(x, k_\perp^2; Q, Q^2)$ as a function of $|k_\perp|$ at $Q = 3$ GeV (upper panel) and 9.5 GeV (lower panel), $x = 10^{-3}$ left panel) and $10^{-1}$ (right panel), from the baseline fit and the power--law fit. The bands show the 68\% confidence interval of the respective replicas.}
\label{f:TMD_base_powerlaw}
\end{figure}

\begin{figure}[h!]
\centering
\includegraphics[width=0.65\columnwidth]{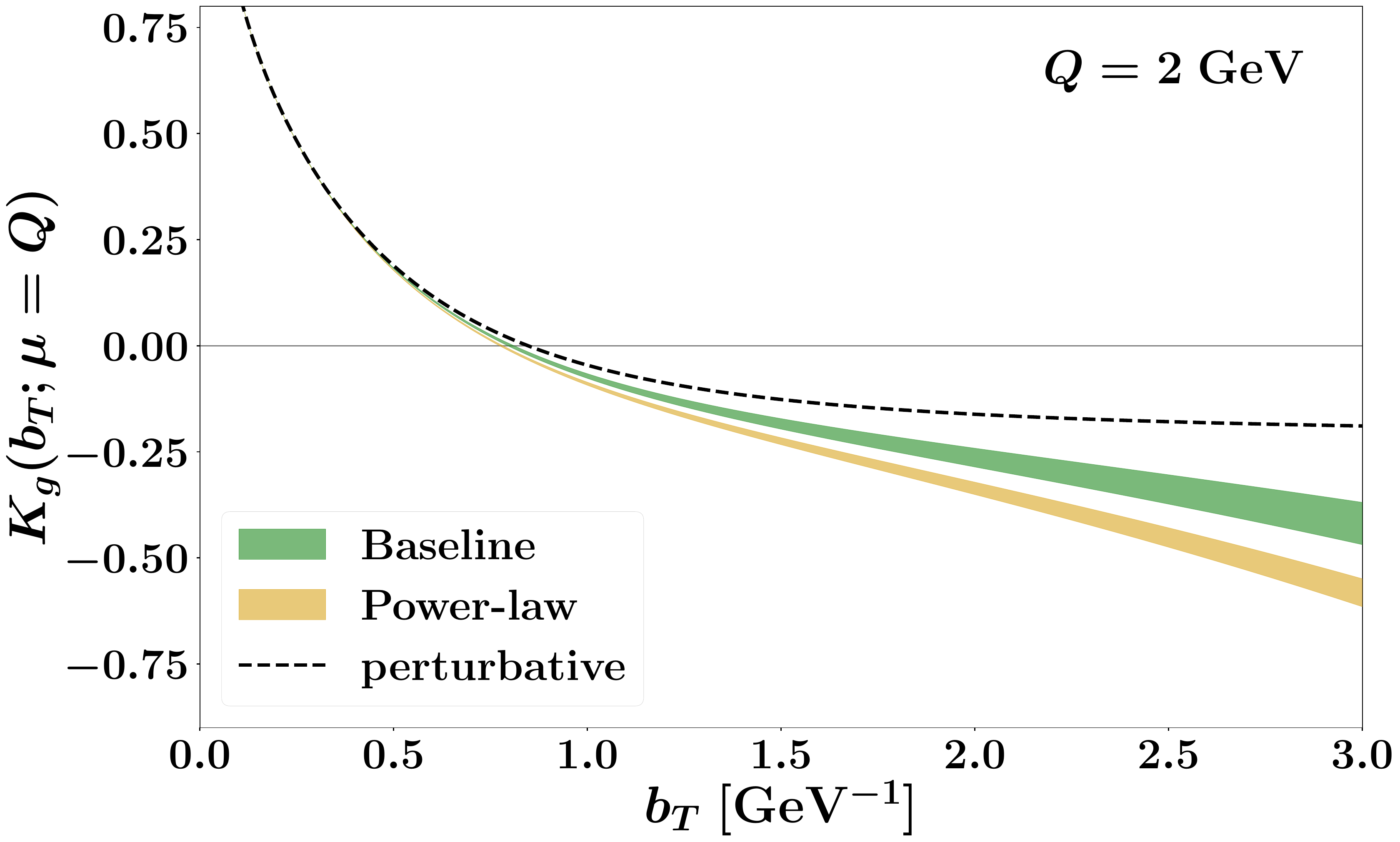}
\caption{Comparison between the gluon Collins--Soper kernel $K_g(\bT;\mu)$ of Eq.~\eqref{e:CSkernel} at $\mu = Q = 2$~GeV from the baseline and the power--law fits. The bands show the 68\% confidence interval of the Monte Carlo replicas; the dashed line is the perturbative part $K^{\rm pert}(b_*(\bT);\mu)$, which is the same in the two fits.}
\label{f:CSK_baseline_vs_pl}
\end{figure}

In Fig.~\ref{f:TMD_base_powerlaw}, we present a comparison of the unpolarized gluon TMDs extracted in the baseline fit (Sec.~\ref{sec:baseline-fit}) and the power--law fit, at $x = 10^{-3}$ (left panels) and $x = 10^{-1}$ (right panels) and at $Q = 3$~GeV (upper panels) and $Q = 9.5$ GeV (lower panels). The gluon TMDs extracted in the power--law fit are on average larger than the ones from the baseline fit, but they decrease faster to zero at larger values of $|k_\perp|$, as the extracted $\beta$ parameter is more than twice larger than the one of the baseline fit. 

Finally, in Fig.~\ref{f:CSK_baseline_vs_pl}, we compare the Collins--Soper kernel extracted in the power--law  fit and the baseline fit. As the $g_2 $ parameter of the power--law fit is almost twice as large as the one of the baseline fit, the corresponding CSK has a larger absolute size at large $b_T$, and its magnitude is similar to the one extracted in Sec.~\ref{sec:only-CSK-fit} with $g_{J/\psi} = g_{\Upsilon} = 0$.

\subsection{\label{s:meankT2s} Average squared gluon transverse momentum}

For many years, the average squared transverse momentum of gluons has been estimated as a constant parameter by fitting data with Gaussian models of the gluon TMDs~\cite{DAlesio:2017rzj,Lansberg:2017dzg,Scarpa:2019fol}. In this section, we calculate the average squared transverse momentum from the gluon TMDs extracted in this work as a function of $x$ and $\mu = \sqrt{\zeta} = Q$. Following Refs.~\cite{Boer:2011xd,Boer:2014bya}, we define this quantity as
\begin{equation}
    \langle k_{\perp g}^2\rangle (x, Q) = \frac
    {\int d^2\bm{k}_\perp\,\bm{k}_\perp^2 \, f_1^g \left (x, \bm{k}_\perp^2, Q, Q^2\right)}
    {\int d^2\bm{k}_\perp \, f_1^g \left(x, \bm{k}_\perp^2, Q, Q^2\right)}
    =
    \frac
    {2M^2 \hat{f}_1^{g\,(1)}\left(x, |\bm{b}_T|, Q, Q^2\right)}
    {\hat{f}_1^{g}\left(x, |\bm{b}_T|, Q, Q^2\right)}
    \big\rvert_{|\bm{b}_T| = 0}\,, 
\end{equation}
where the first Bessel moment is defined as
\begin{equation}
    \hat{f}_1^{g\,(1)}\left(x, |\bm{b}_T|, Q, Q^2\right) = \frac{2\pi}{M} \int\limits_0^{+\infty} d|\bm{k}_\perp| \frac{\bm{k}_\perp^2}{|\bm{b}_T|} J_1\left(|\bm{k}_\perp||\bm{b}_T|\right)  f_1^g \left (x, \bm{k}_\perp^2, Q, Q^2\right) = -\frac{2}{M^2} \frac{\partial}{\partial \bm{b}_T^2} \hat{f}_1^{g}\left(x, |\bm{b}_T|, Q, Q^2\right)\,.
\end{equation}
This definition has been also adopted in the extraction of quark TMDs~\cite{Bacchetta:2022awv,Bacchetta:2024qre}.

\begin{figure}[h!]
\centering
\includegraphics[width=0.95\columnwidth]{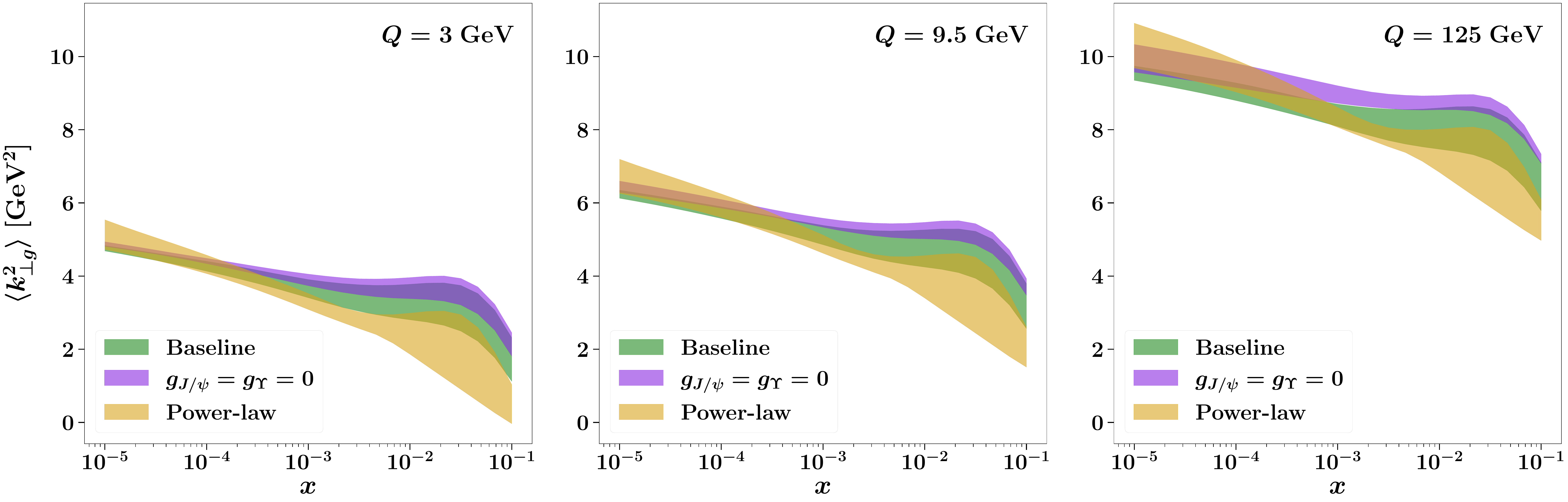}
\caption{Average squared gluon transverse momentum $\langle k_{\perp g}^2\rangle$ as a function of $x$ at $Q = 3, 9.5$ and $125$~GeV (from left to right), for the baseline fit (Sec.~\ref{sec:baseline-fit}), the fit without shape functions (Sec.~\ref{sec:only-CSK-fit}) and for the power--law fit (Sec.~\ref{sec:power-law}). The bands show the 68\% confidence interval of the respective replicas.}
\label{f:meankT2s}
\end{figure}

Our results are shown in Fig.~\ref{f:meankT2s} for three representative values of $Q$: 3, 9.5 and 125 GeV, {\it i.e.}~at the $J/\psi$, $\Upsilon(1S)$ and Higgs masses, and for the baseline fit, the fit with $g_{J/\psi} = g_{\Upsilon} = 0$ (see Sec.~\ref{sec:only-CSK-fit}), and the power--law fit.

The $\langle k_{\perp g}^2\rangle$ width increases at large values of $Q$ and at small $x$. Most of the differences are located in the large-$x$ region, where the power--law fit presents the lowest $\langle k_{\perp g}^2\rangle$ values. On the other hand, the power--law fit has the largest values at small $x$. The fit where we kept only the perturbative evolution of the ShFs, (see Sec.~\ref{sec:only-CSK-fit}) presents the largest values in the large-$x$ region. The result of the baseline fit lies  between the two other extractions but for the small-$x$ region, where it takes the lowest values.

\subsection{\label{s:fit-comparison} Comparison with recent extractions}

We finally present a comparison between our result and recent phenomenological extractions of gluon TMD from Higgs~\cite{Anedda:2026cox} and di-$J/\psi$ data~\cite{Boer:2026icq}. About the former, the comparison is performed at the same logarithmic accuracy adopted in this work, {\it i.e.}~at NLL$'$. The latter extraction is performed instead at NLL.

\begin{figure}[h!]
\centering
\includegraphics[width=0.8\columnwidth]{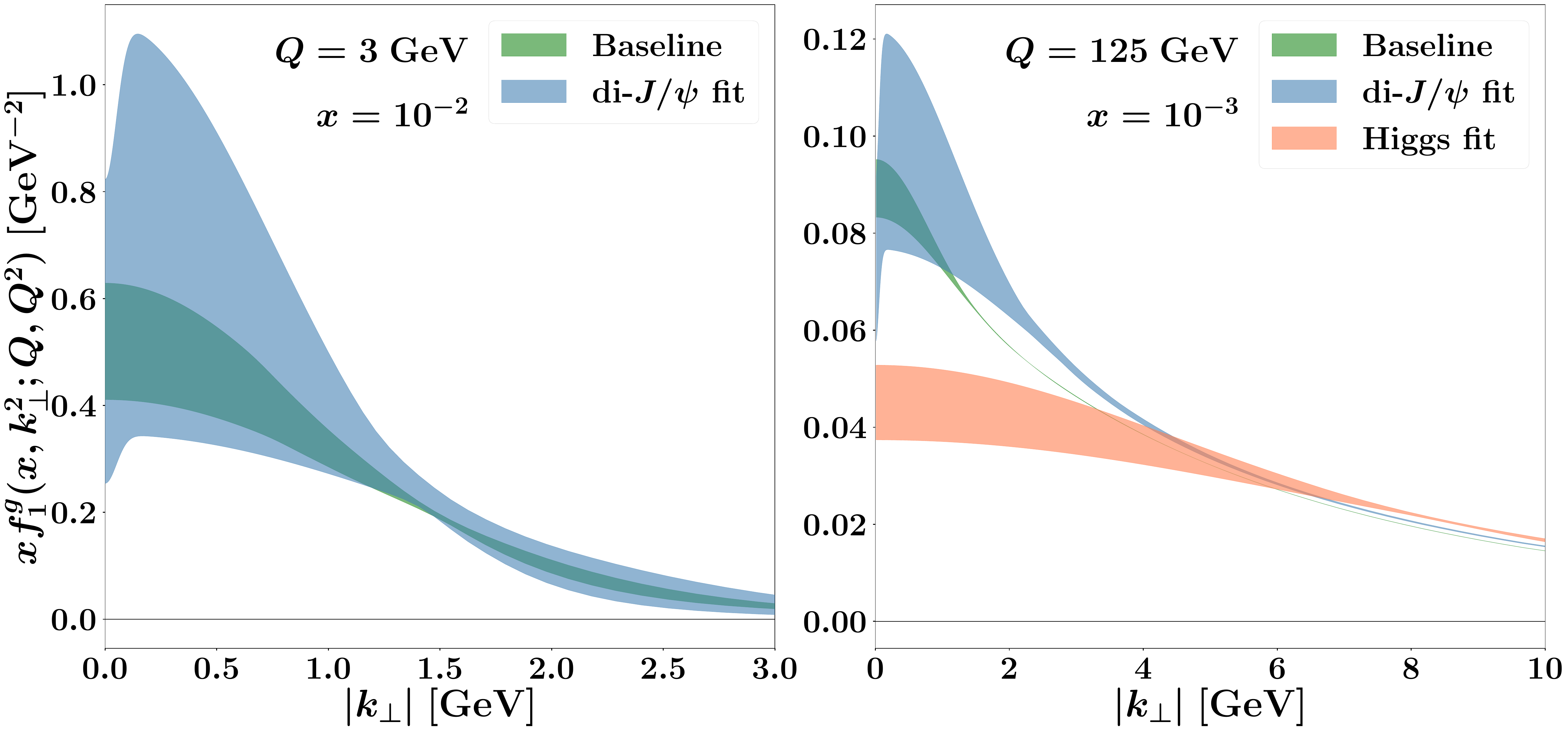}
\caption{Left: unpolarized gluon TMD $x f_1^g(x, k_\perp^2; Q, Q^2)$ at $Q = 3$ GeV and $x = 10^{-2}$  as a function of $|k_\perp|$, from our baseline fit at NLL' and the one extracted in Ref.~\cite{Boer:2026icq} at NLL. Right: comparison at $Q = 125$~GeV and $x = 10^{-3}$ among our baseline fit at NLL', the fit from Ref.~\cite{Boer:2026icq} at NLL, and the extraction from Higgs-boson data of Ref.~\cite{Anedda:2026cox} at NLL$'$. The bands show the 68\% confidence interval of the respective replicas.}
\label{f:TMD_comparison}
\end{figure}

The comparison is shown in Fig.~\ref{f:TMD_comparison}. On the left panel we compare the gluon TMDs from the baseline fit in Sec.~\ref{sec:baseline-fit} and from the di-$J/\psi$ fit of Ref.~\cite{Boer:2026icq}, at $Q = 3$ GeV and $x = 10^{-2}$. On the right panel we compare these two extractions with the one performed on Higgs data in Ref.~\cite{Anedda:2026cox}, at $Q = 125$~GeV and $x = 10^{-3}$. On the one hand, the gluon TMDs from quarkonium data are compatible with each other within uncertainties at $Q = 3$ GeV and partly also at Q=125 GeV. The same applies also at larger and smaller values of $x$ (not shown here). We recall that our baseline fit is performed assuming TMD factorization, while for the di-$J/\psi$ fit of Ref.~\cite{Boer:2026icq} TMD factorization is expected to hold. The similarity of the two extracted gluon TMDs suggests that factorization breaking effects in the former case are small. On the other hand, the TMD from Higgs data is much broader than those of the quarkonium fits. The larger value of $g_2$ in our work enhances the broadening due to TMD evolution and moves our gluon TMD towards the one from Higgs data, but the difference remains large. This difference can certainly come from different choices of the perturbative ingredients, such as the $b_*$ prescription and the collinear PDFs, but also from the fact that quarkonium data seem to only weakly constrain the actual value of $g_2$. This is a clear signal that a global fit is needed to obtain a reliable description of the gluon TMDs and, consequently, of the gluon Collins--Soper kernel.

\section{Conclusions and outlook}
\label{sec:conclusions}

We have presented the first simultaneous extraction of the unpolarized gluon TMD and of the color-octet TMD shape functions for the inclusive production of $J/\psi$ and $\Upsilon(1S)$ mesons in hadronic collisions, assuming that TMD factorization can be applied to these processes. The analysis is performed at NLL$'$ accuracy, with the formation of the quarkonium described within the framework of NRQCD. It includes 115 data points at small transverse momentum ranging from the fixed-target energy of E866 up to the LHC. Our baseline fit, with eight free parameters, describes all the data with $\chi^2/N_{\rm dat} = 0.92$, without tensions between different experiments or between the two quarkonium states.

The best determined quantities are the normalizations of the shape functions, which rescale the color-octet LDMEs extracted in Ref.~\cite{Sun:2012vc}. Therefore, the data at small transverse momentum constrain well the effective color-octet LDMEs. The parameters of the nonperturbative part of the gluon TMD are also reasonably well determined, which shows that this process can be used to study the three-dimensional distribution of gluons in the proton.

The main limitation of the present dataset is that it probes only two values of the hard scale, the masses of the $J/\psi$ and of the $\Upsilon(1S)$ mesons. As a consequence, the widths of the shape functions are only loosely constrained by the data.

Since this is the first analysis of this kind, we have also studied how the results depend on the nonperturbative model and, in particular, on the choice of the $b_*$ prescription. Attributing the nonperturbative broadening of the transverse momentum only to the Collins--Soper kernel or only to the shape functions gives a good description of the data in both cases, which confirms that with the present data it is not possible to disentangle the nonperturbative contribution to the Collins–Soper kernel from the transverse-momentum  broadening generated by the shape functions. The choice of the $b_*$ prescription and of the functional form of the shape functions changes the extracted gluon TMD and shape functions more than their uncertainties, in particular for the $\Upsilon(1S)$ case.

Our results also suggest directions for future investigations. Although the degeneracy between the nonperturbative Collins--Soper kernel and the shape functions can be partly reduced by adopting a different parametrization for the latter, it can be only resolved with additional information at different scales. The most direct way is a global analysis that combines quarkonium production (in those processes and kinematic regimes where the CS mechanism dominates, such as the production of $J/\psi$ pairs in hadron-hadron collisions~\cite{Lansberg:2017dzg,Scarpa:2019fol,Boer:2026icq,Flore:2025rmo}) and Higgs-boson production~\cite{Anedda:2026cox}, because the unpolarized gluon TMD is probed at different scales and without shape functions, and effects from linearly polarized gluons could be possibly disentangled. After fixing the evolution of the gluon TMD in this way, vector quarkonium data at small transverse momentum could directly constrain the shape functions. 

In the future, further information can come from other quarkonium observables, e.g.\ $J/\psi$ lepto- and photoproduction~\cite{Mukherjee:2016qxa, Bacchetta:2018ivt,Echevarria:2024idp,Echevarria:2025oab,Flett:2026hci}, where the process dependence of the shape functions can be studied.

On the theory side, the analysis can be extended to higher logarithmic accuracy, and the approximations of the present work, such as the omission of the quark-antiquark channel and of the explicit feed-down from $P$-wave quarkonium states, can be removed. Together with our present work, these developments will make quarkonium production a quantitative tool to study the three-dimensional distributions of gluons in the proton.

\begin{acknowledgments}
We thank V.~Bertone for his help in the inital stages of this work and for useful discussions. We also thank M.~Cerutti and S.~Romera for providing us with their gluon TMD results extracted from Higgs and di-$J/\psi$ production data.
A.B., C.F., C.P.~and M.R.~are grateful to the BNL EIC Theory Institute at Brookhaven National Laboratory for his support, where the seminal discussions about this work were held. 
C.F.~is supported by the European Union’s Horizon Europe research and innovation programme under the Marie Sk{\lslash}odowska-Curie grant agreement n.~101150792 (STAT-TMDs). 
The work of L.R.~is supported by the The Foundation BLANCEFLOR Boncompagni-Ludovisi, née Bildt. 
The work of C.P.\ is supported by Fondazione di Sardegna through the project  ``Studies of charmonia and bottomonia to understand quarkonium formation and transverse momentum dependent distributions in both collider and fixed-target modes at the Large Hadron Collider at CERN'', No.~F83C26000350007. 
This project has received funding from the European Union’s Horizon Europe research and innovation programme under the grant agreement No.~101292522 (HADRON-2030).
\end{acknowledgments}

\appendix
\section{\label{s:app-data-comparison}Data comparison}

\begin{figure*}[h!]
\centering
\includegraphics[width=0.375\textwidth, keepaspectratio]{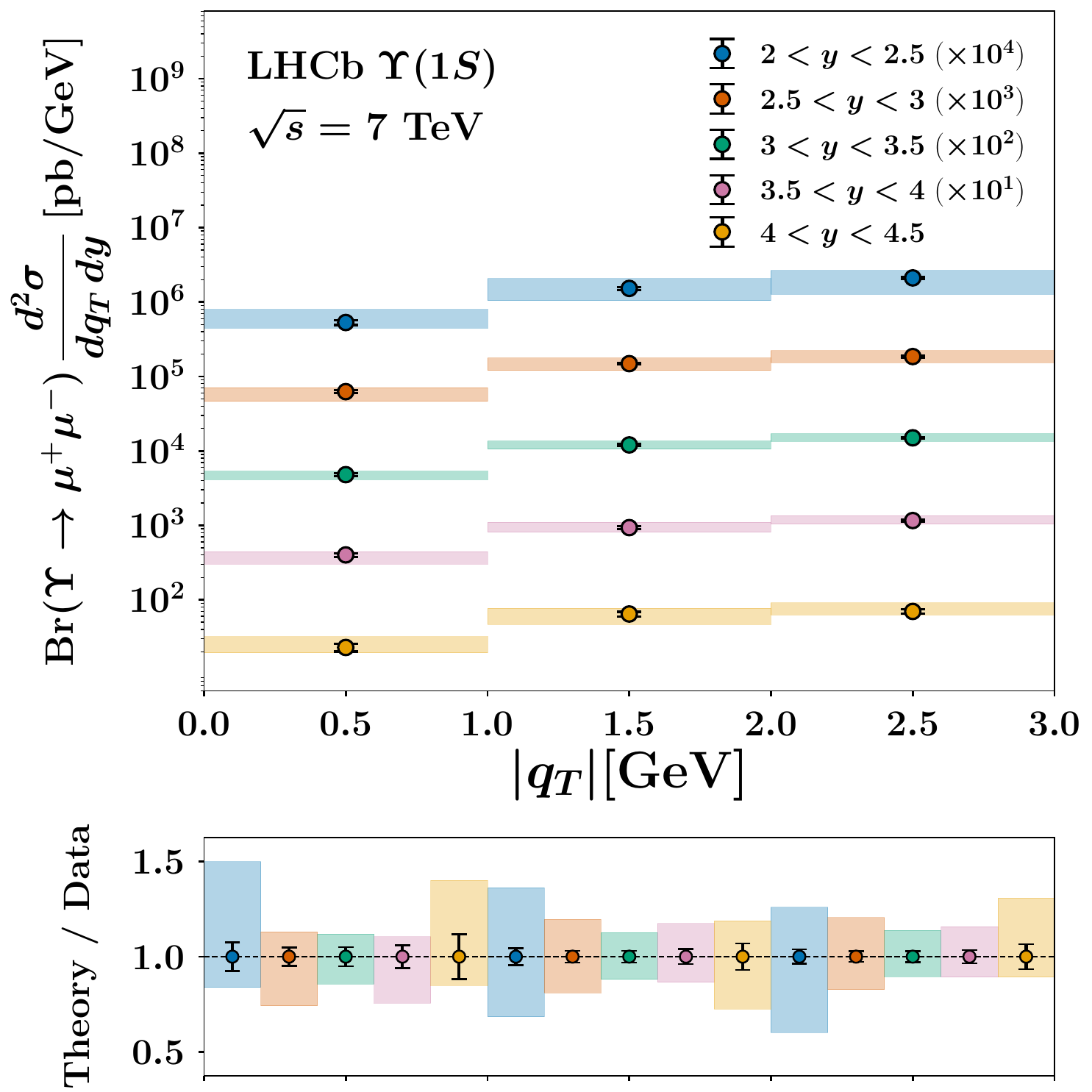}\hspace{0.04\textwidth}
\includegraphics[width=0.375\textwidth, keepaspectratio]{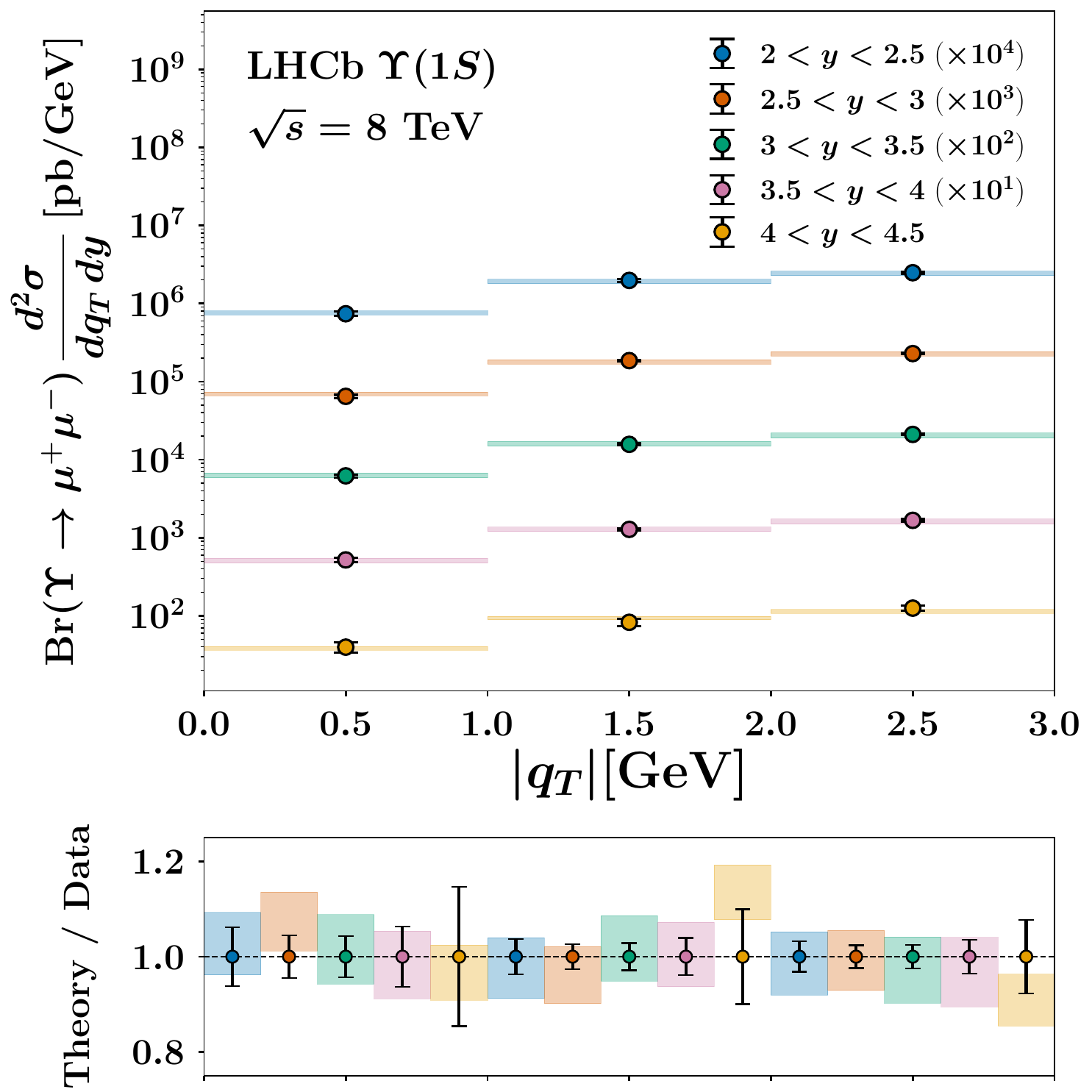}\\[2mm]
\includegraphics[width=0.375\textwidth, keepaspectratio]{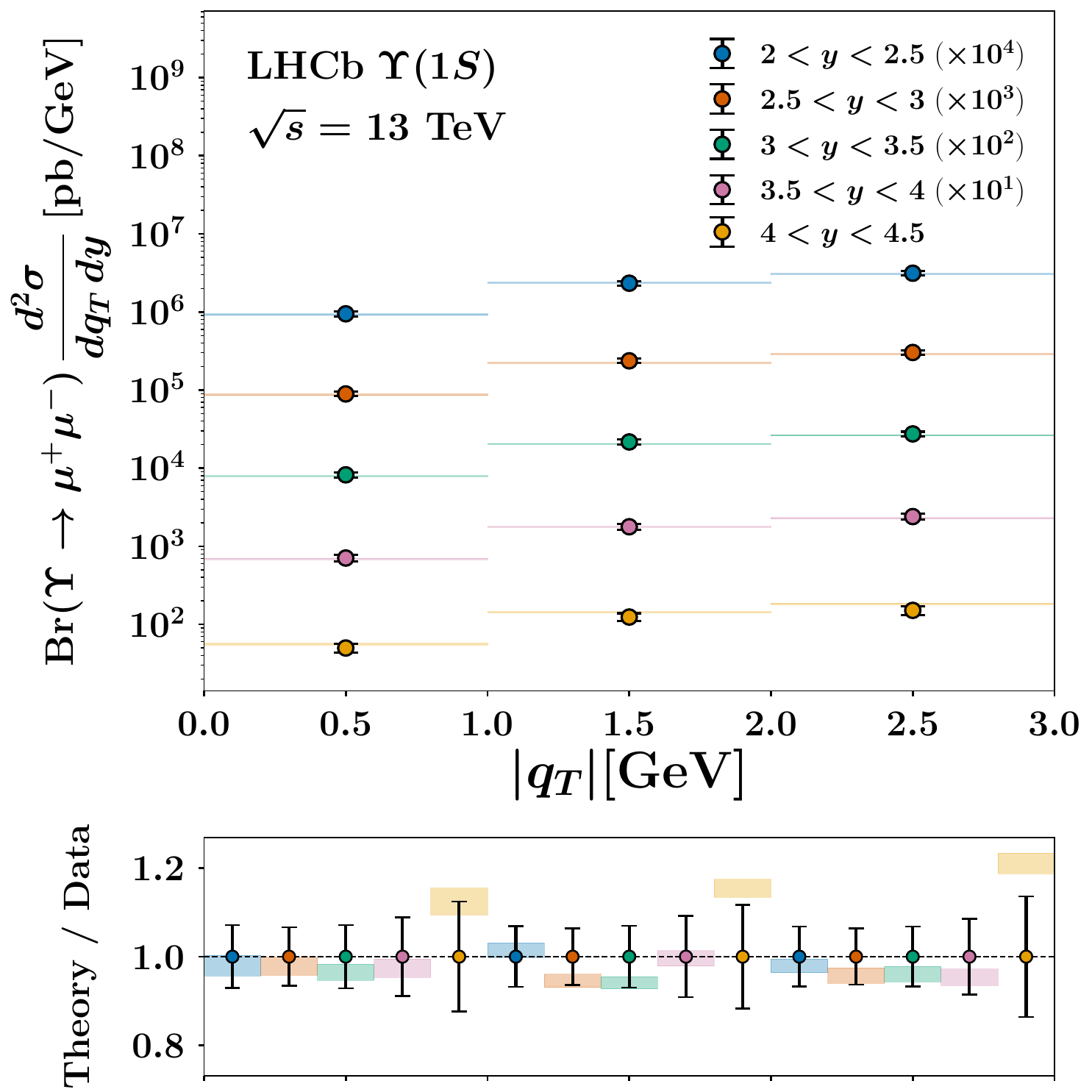}\hspace{0.04\textwidth}
\includegraphics[width=0.375\textwidth, keepaspectratio]{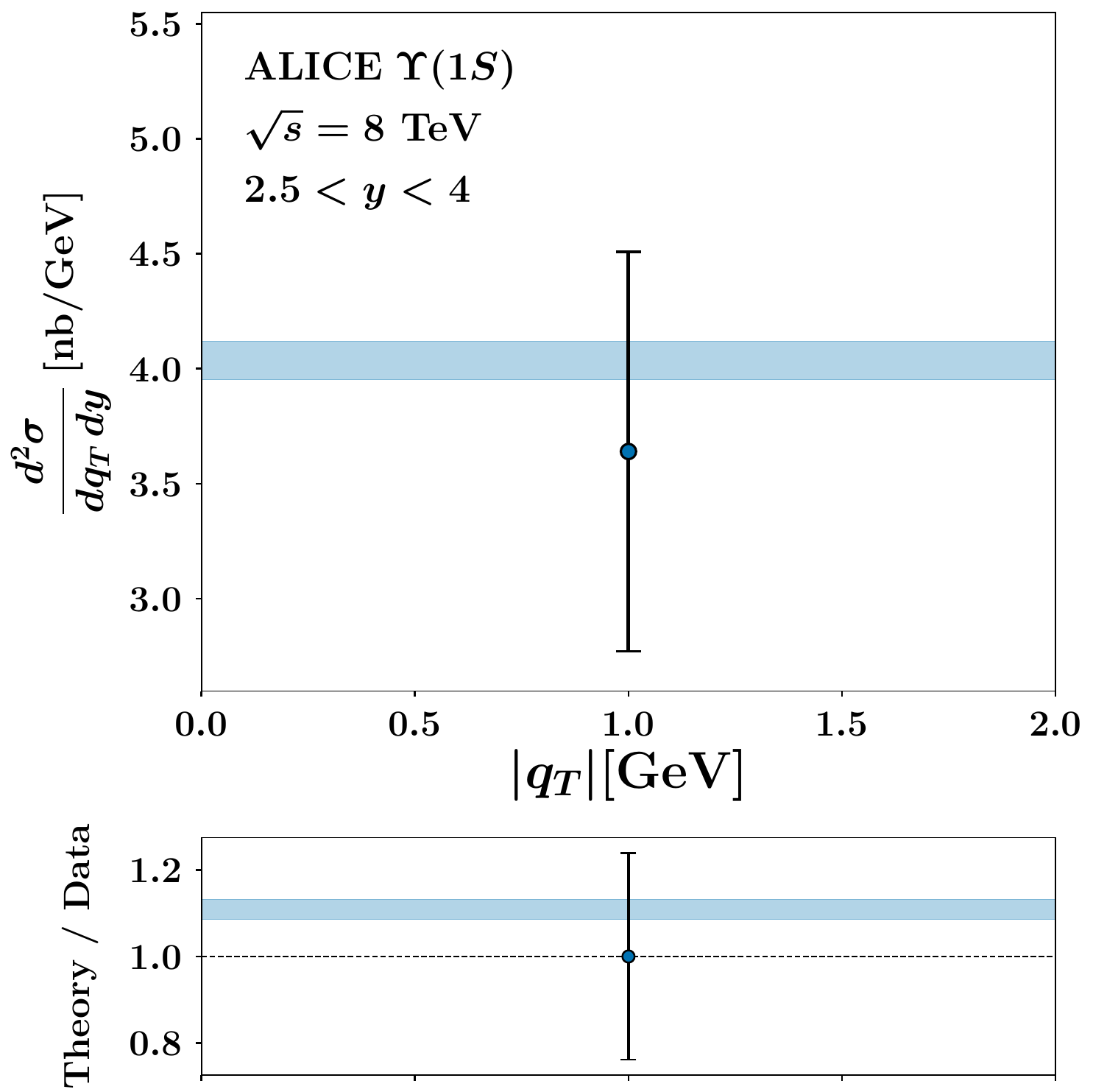}
\caption{Comparison between the power law fit and the data on $\Upsilon(1S)$ production at
forward rapidity, as a function of $\qT$: LHCb at $\sqrt{s} = 7$~TeV (top left), 8~TeV (top
right), and 13~TeV (bottom left), and ALICE at $\sqrt{s} = 8$~TeV (bottom right). Upper panels:
differential cross section, with different rapidity bins rescaled by the factors indicated in
the legend; the boxes show the 68\% confidence interval of the fit in each $\qT$ bin, the points
the data with their uncorrelated uncertainties. Lower panels: ratio between fit results and
data.}
\label{f:comp_Ups_fwd_pl}
\end{figure*}

\begin{figure*}[h!]
\centering
\includegraphics[width=0.375\textwidth, keepaspectratio]{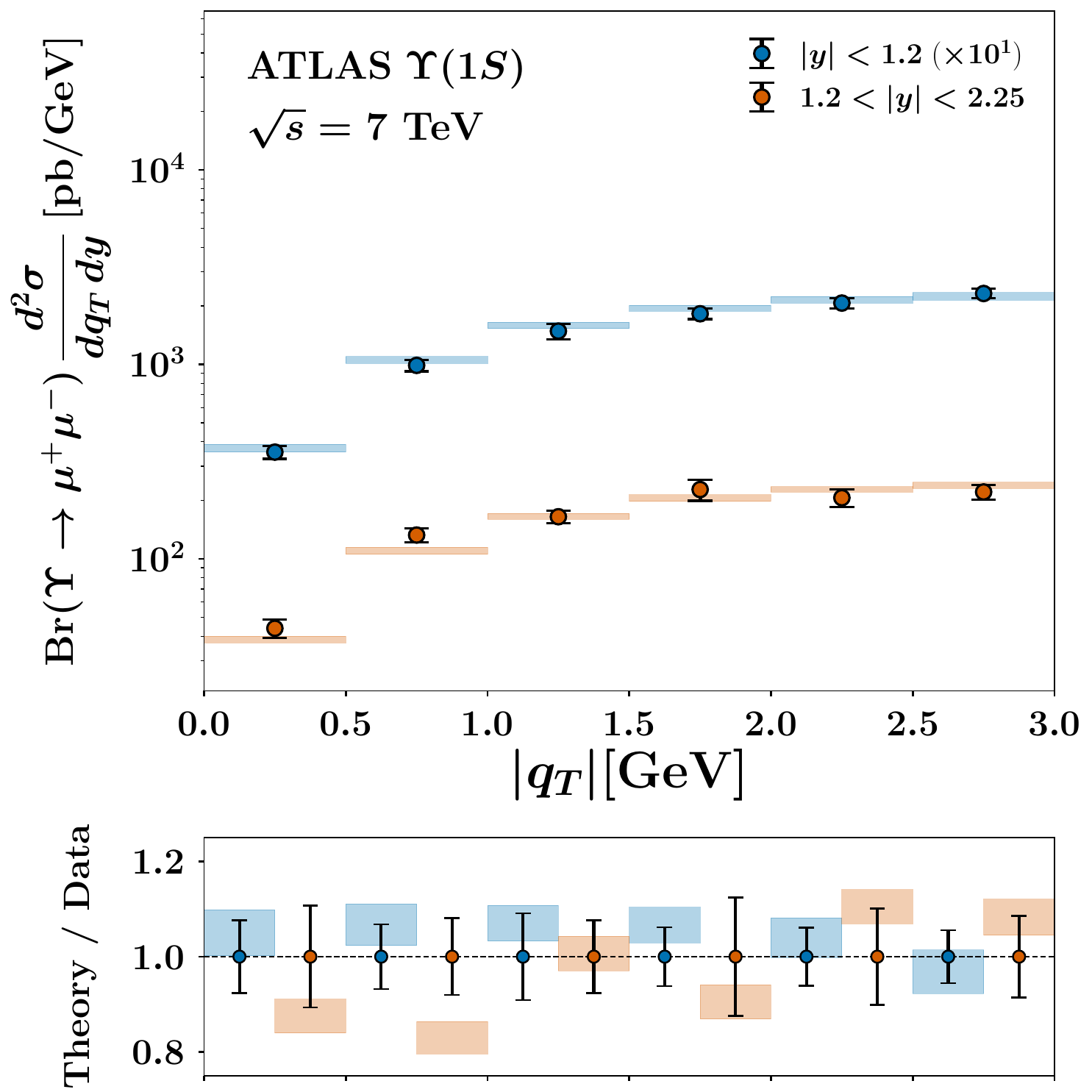}\hspace{0.04\textwidth}
\includegraphics[width=0.375\textwidth, keepaspectratio]{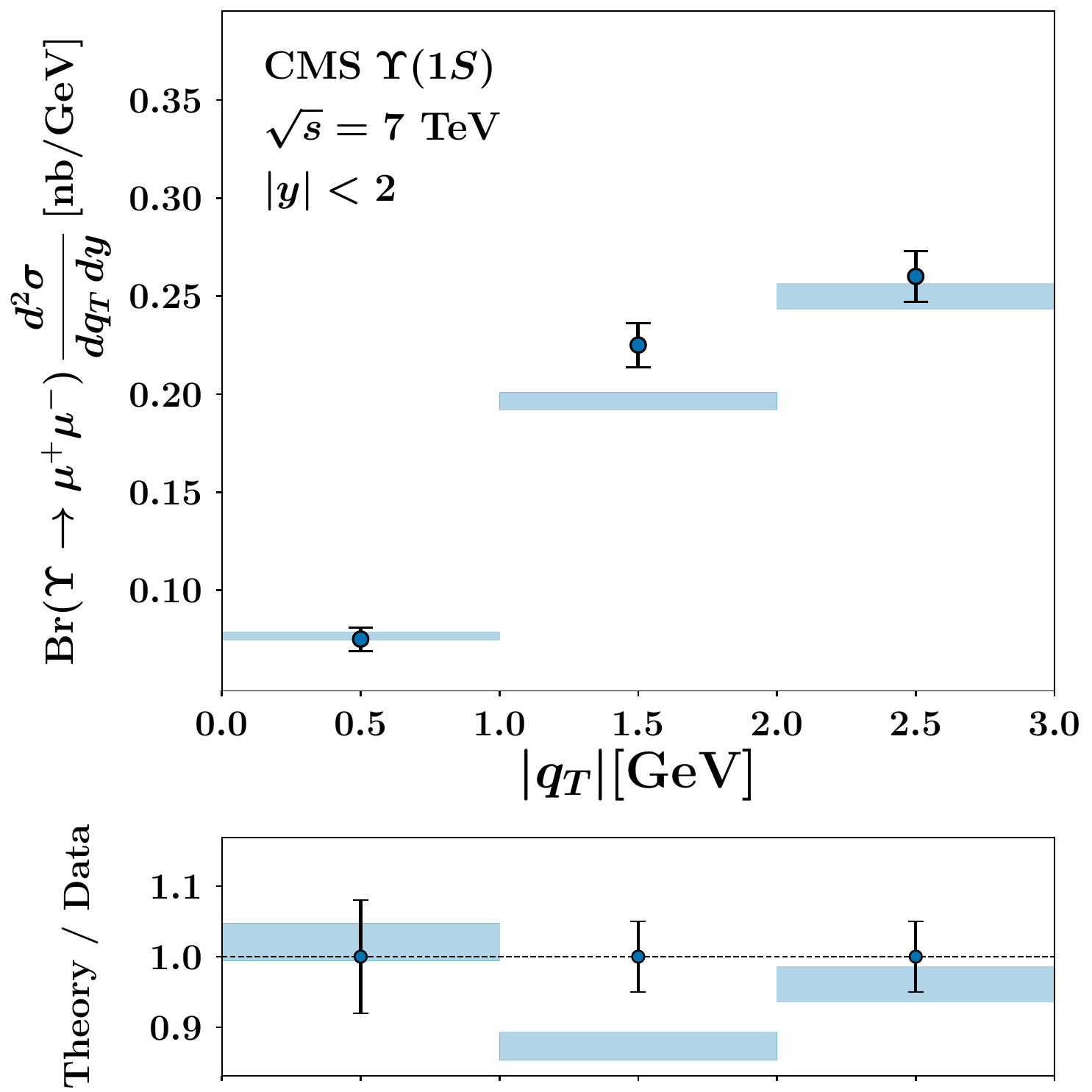}\\[2mm]
\includegraphics[width=0.375\textwidth, keepaspectratio]{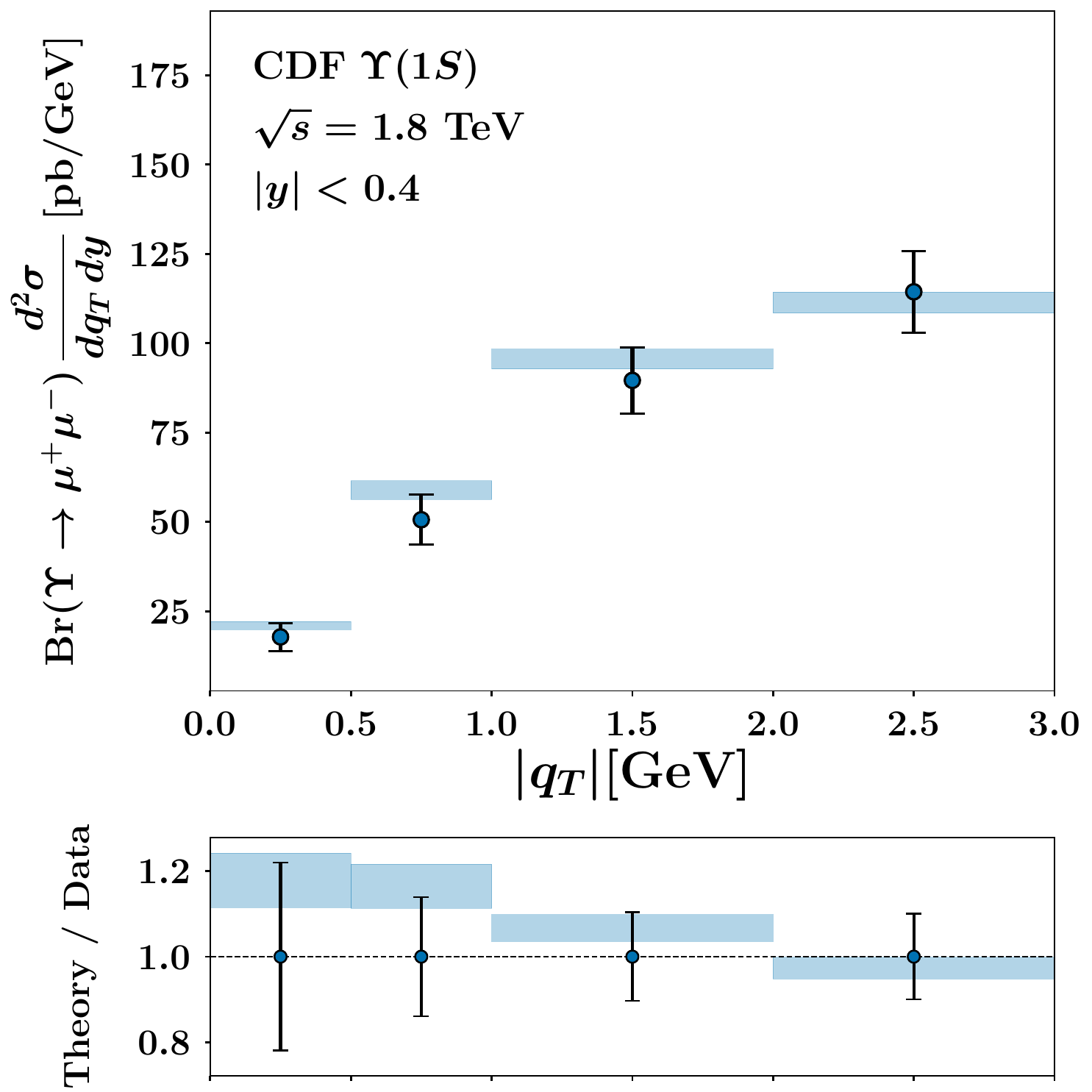}\hspace{0.04\textwidth}
\includegraphics[width=0.375\textwidth, keepaspectratio]{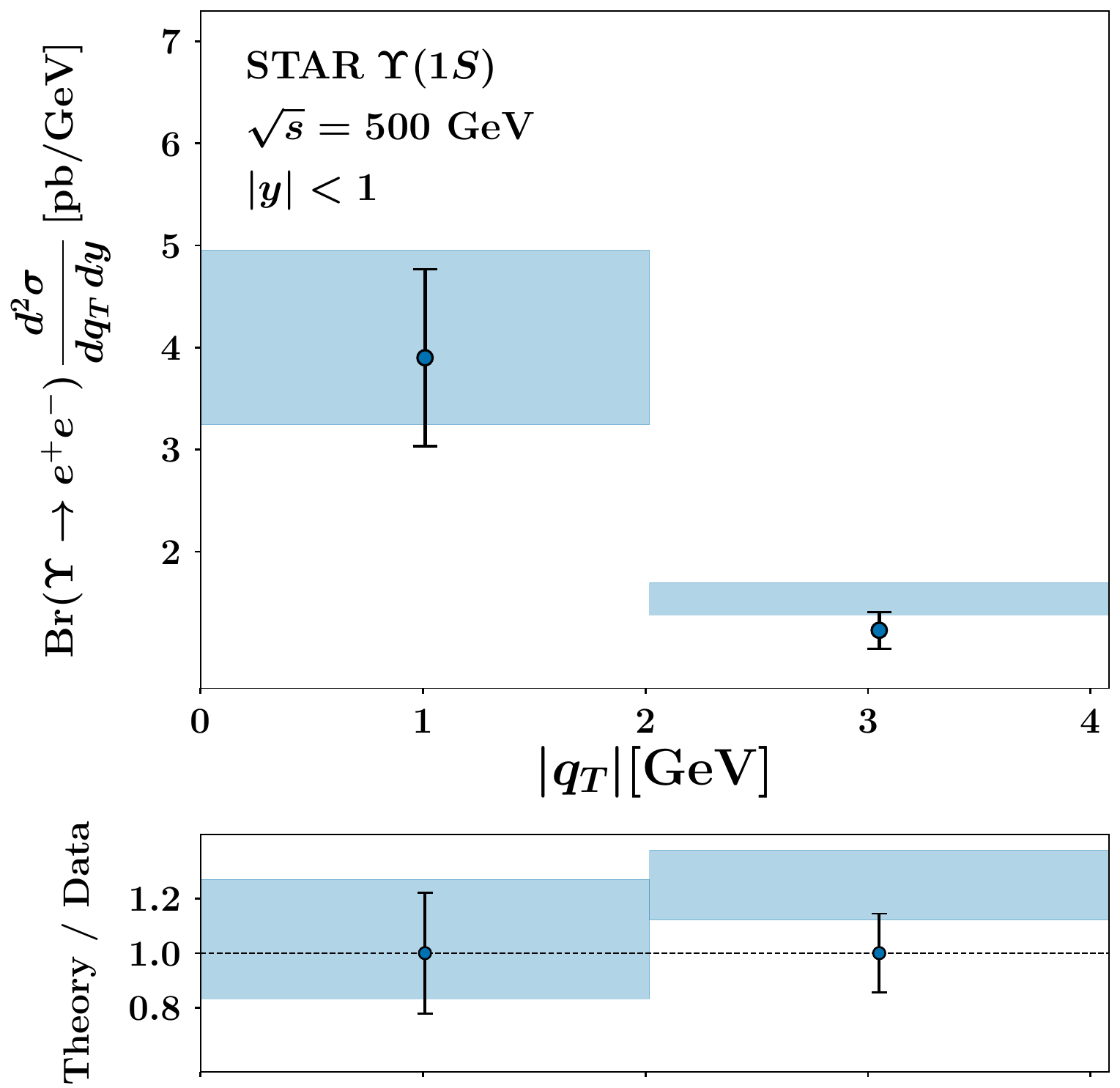}
\caption{Comparison between the power law fit and the data on $\Upsilon(1S)$ production at
central rapidity, as a function of $\qT$: ATLAS at $\sqrt{s} = 7$~TeV (top left), CMS at
$\sqrt{s} = 7$~TeV (top right), CDF at $\sqrt{s} = 1.8$~TeV (bottom left), and STAR at
$\sqrt{s} = 500$~GeV (bottom right). Panels and boxes as in Fig.~\ref{f:comp_Ups_fwd}.}
\label{f:comp_Ups_central_pl}
\end{figure*}

\begin{figure}[h!]
\centering
\includegraphics[width=0.375\textwidth]{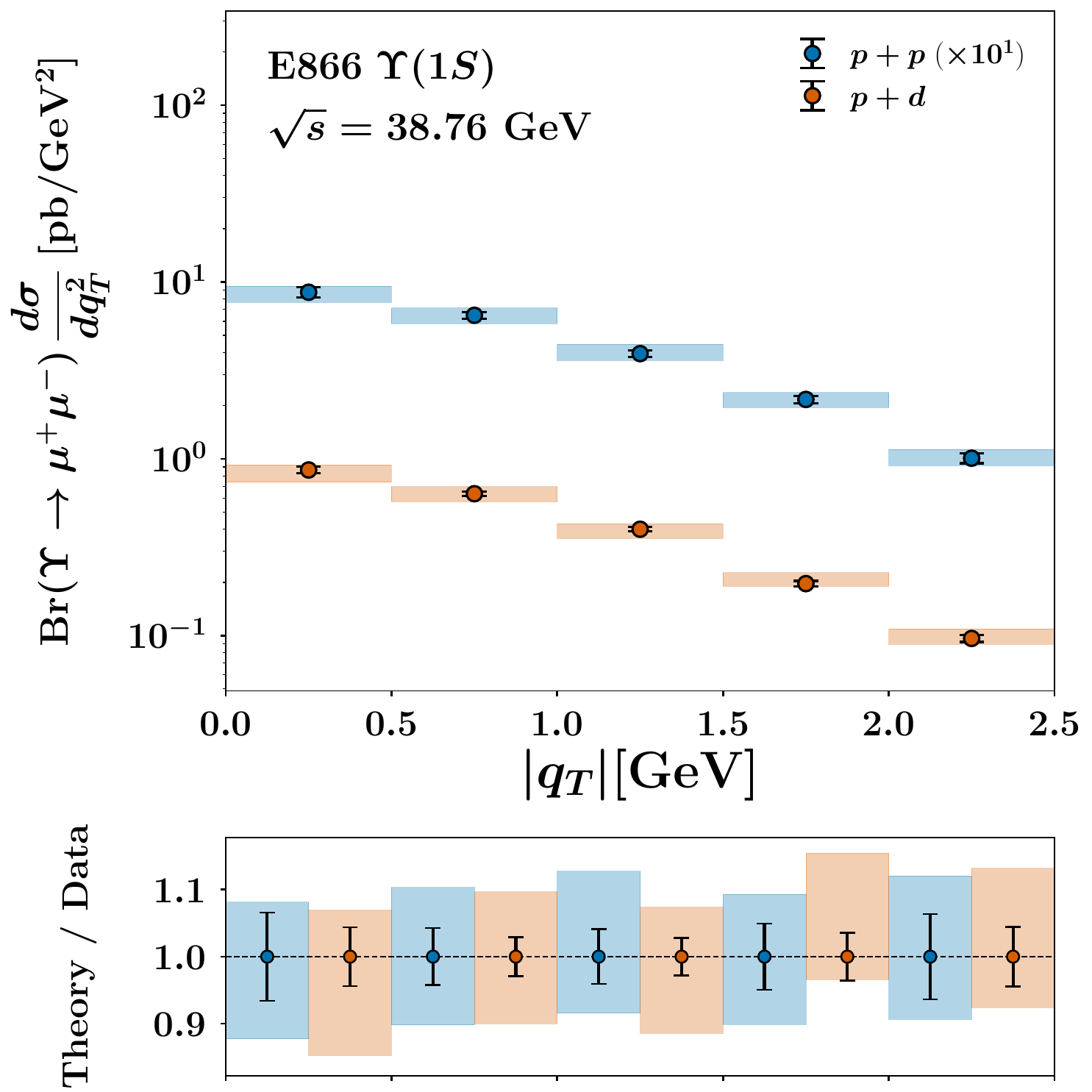}
\caption{Comparison between the power law fit and the E866 data on $\Upsilon(1S)$ production in
$p+p$ and $p+d$ collisions at $\sqrt{s} = 38.8$~GeV, as a function of $\qT$. Panels and boxes
as in Fig.~\ref{f:comp_Ups_fwd}.}
\label{f:comp_E866_pl}
\end{figure}

\begin{figure*}[h!]
\centering
\includegraphics[width=0.375\textwidth, keepaspectratio]{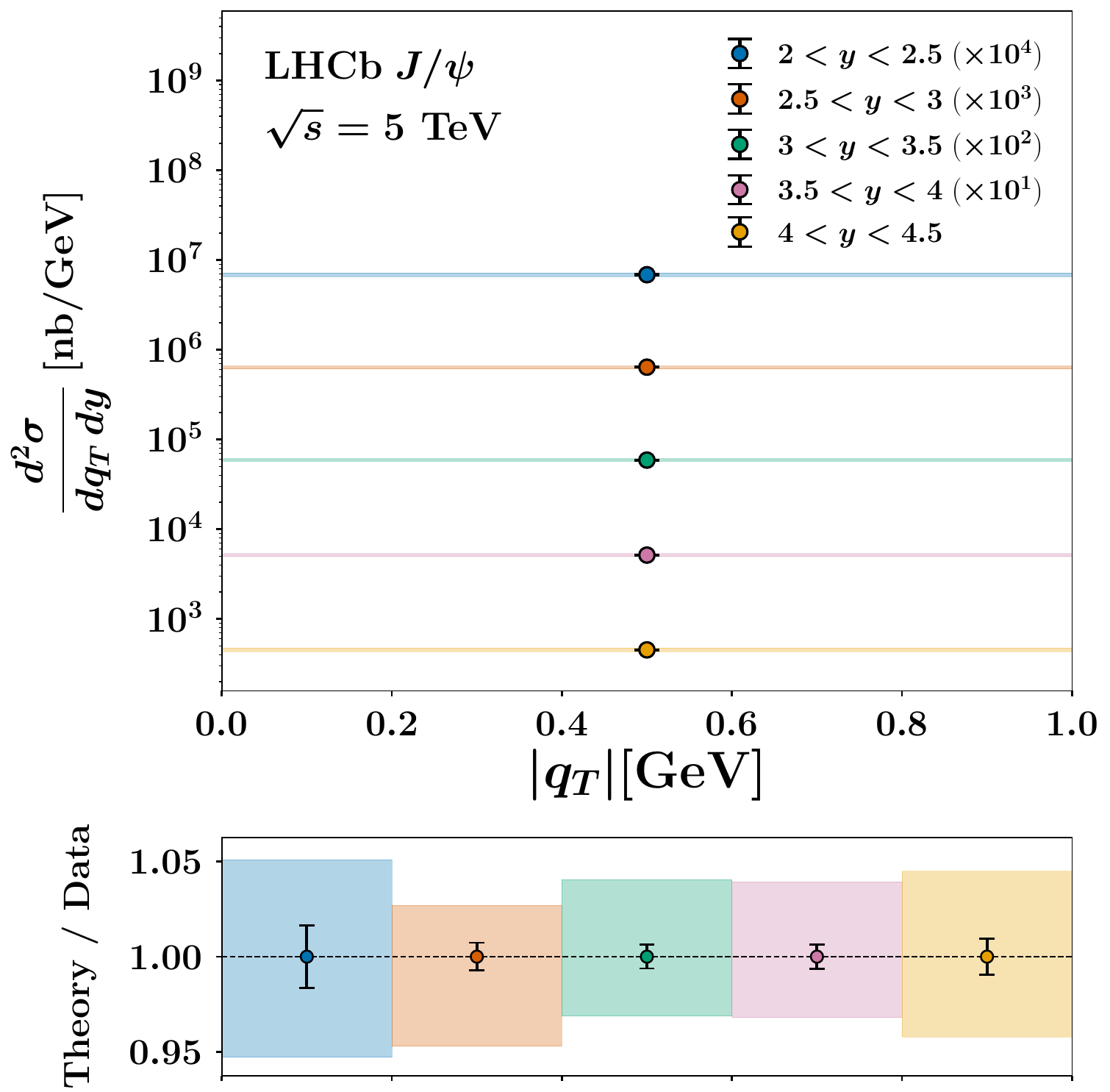}\hspace{0.04\textwidth}
\includegraphics[width=0.375\textwidth, keepaspectratio]{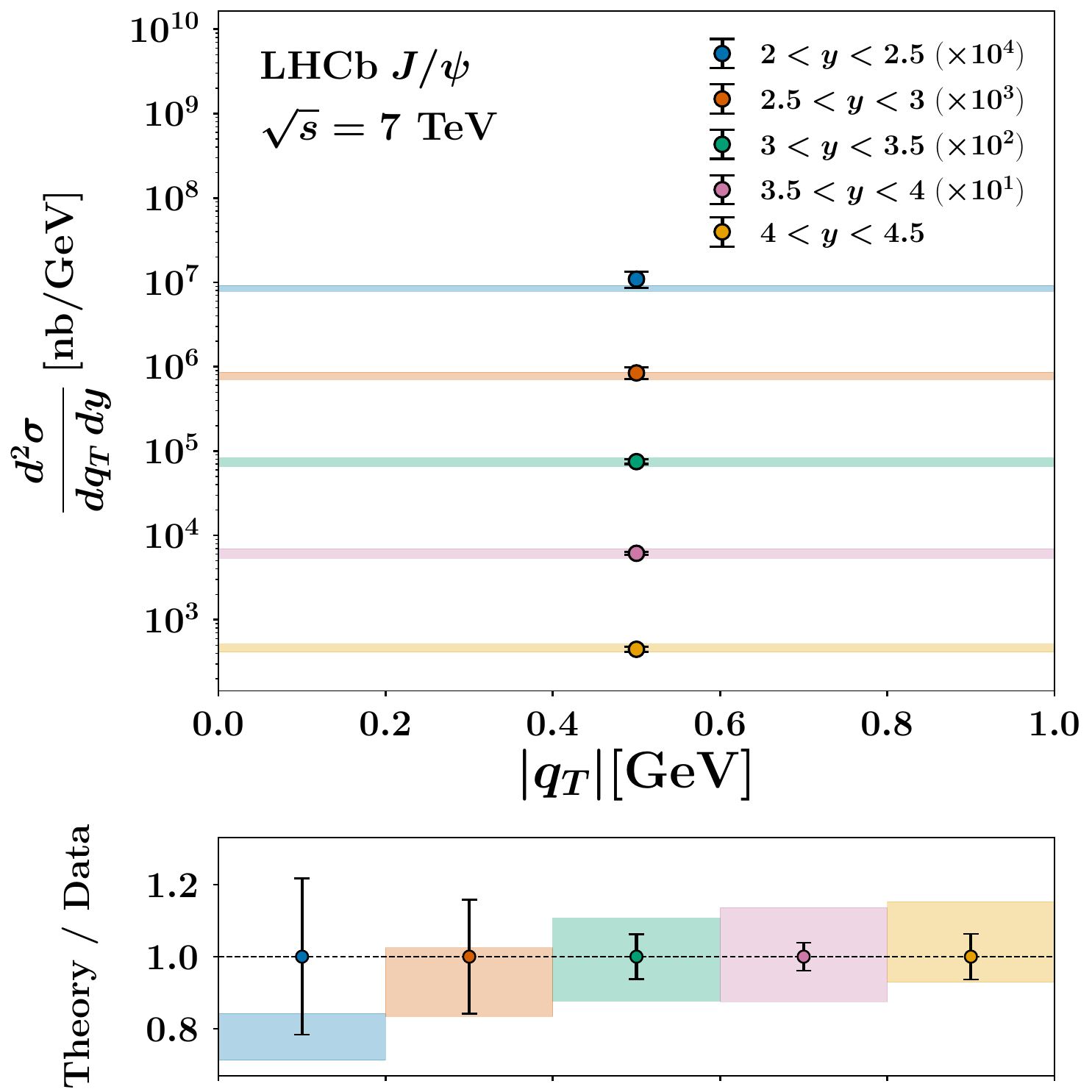}\\[2mm]
\includegraphics[width=0.375\textwidth, keepaspectratio]{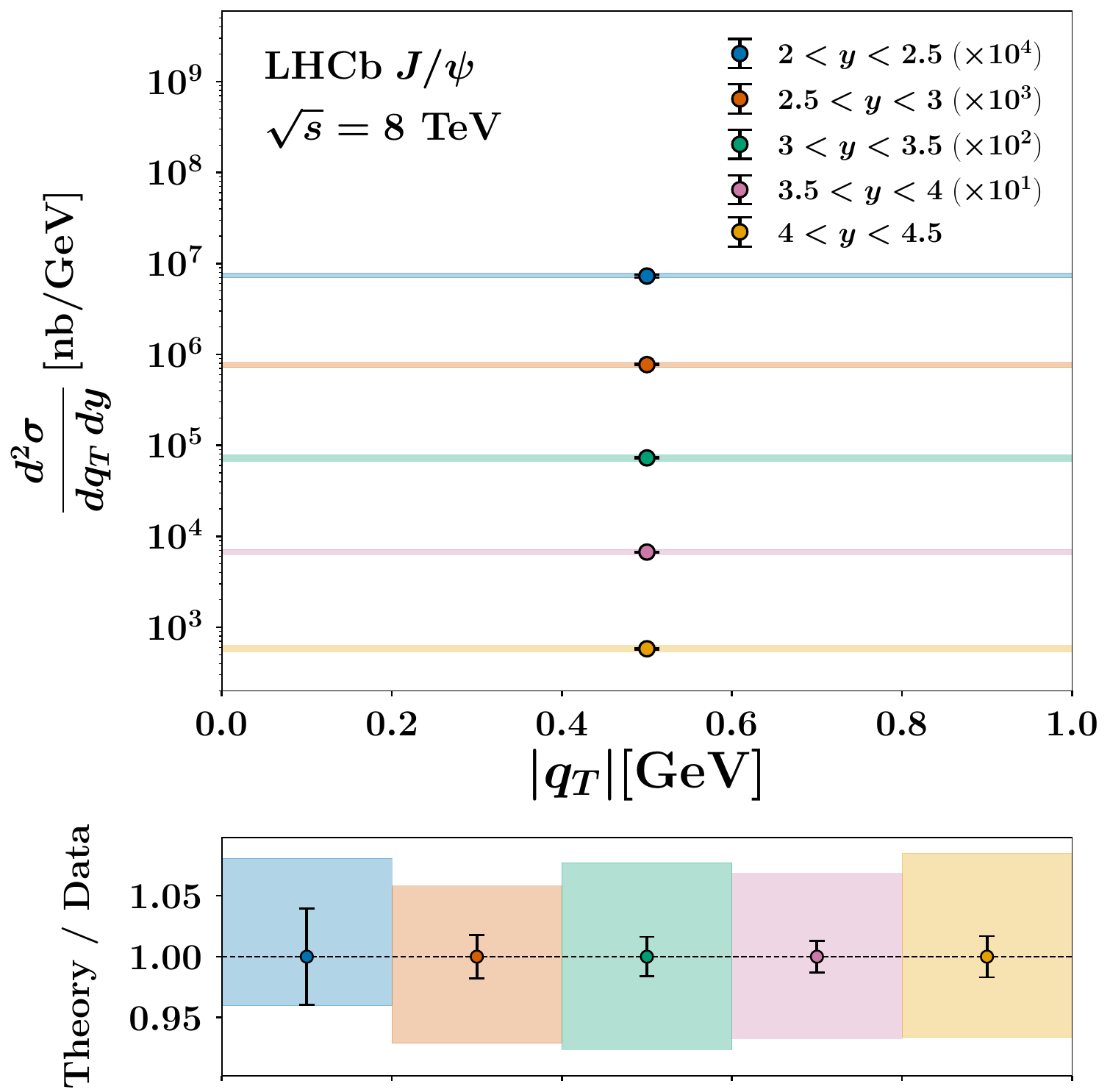}\hspace{0.04\textwidth}
\includegraphics[width=0.375\textwidth, keepaspectratio]{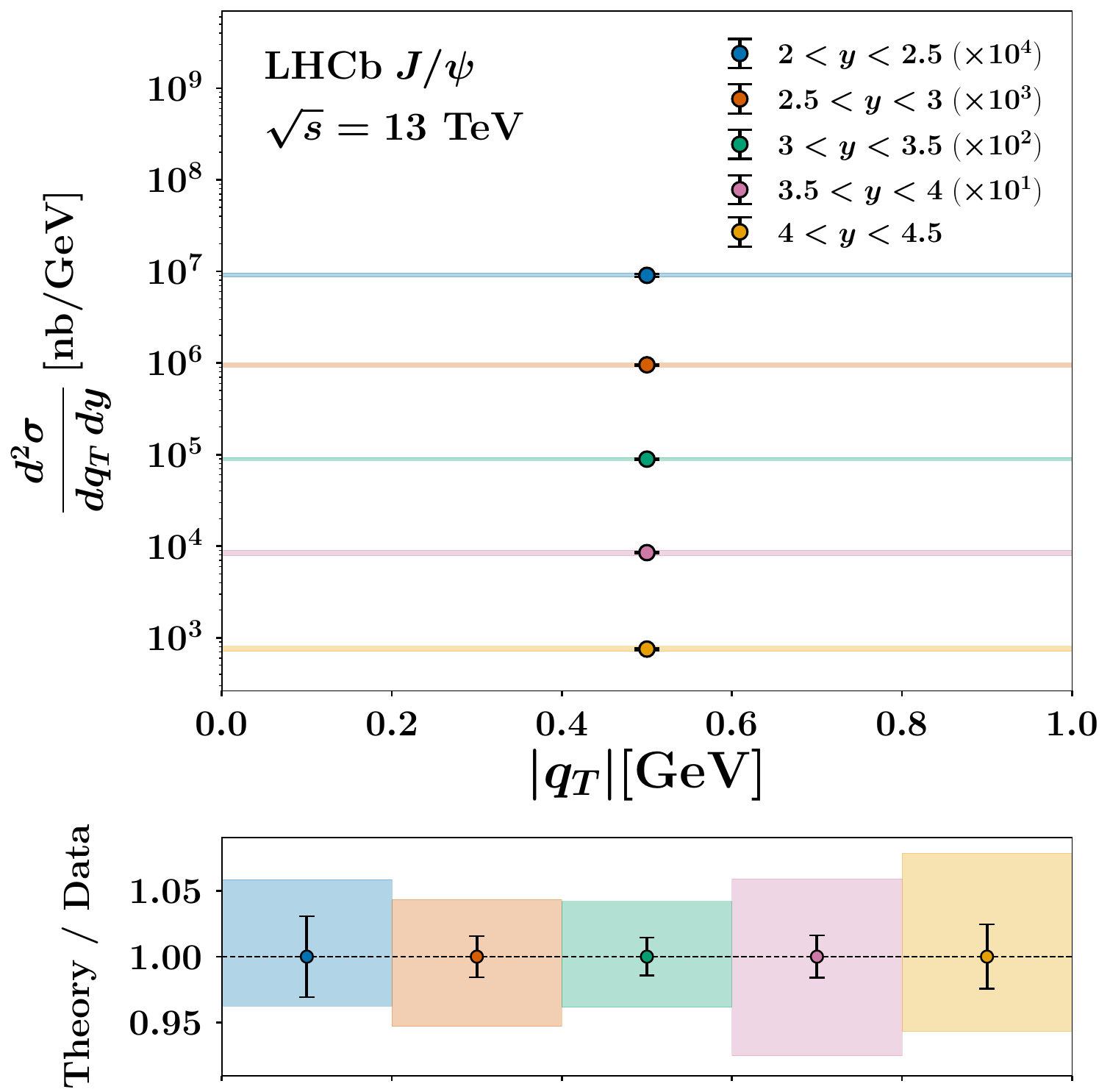}
\caption{Comparison between the power law fit and the LHCb data on $J/\psi$ production, as a
function of $\qT$, at $\sqrt{s} = 5$~TeV (top left), 7~TeV (top right), 8~TeV (bottom left),
and 13~TeV (bottom right). Panels and boxes as in Fig.~\ref{f:comp_Ups_fwd}.}
\label{f:comp_Jpsi_LHCb_pl}
\end{figure*}

\begin{figure*}[htbp]
\centering
\includegraphics[width=0.375\textwidth, keepaspectratio]{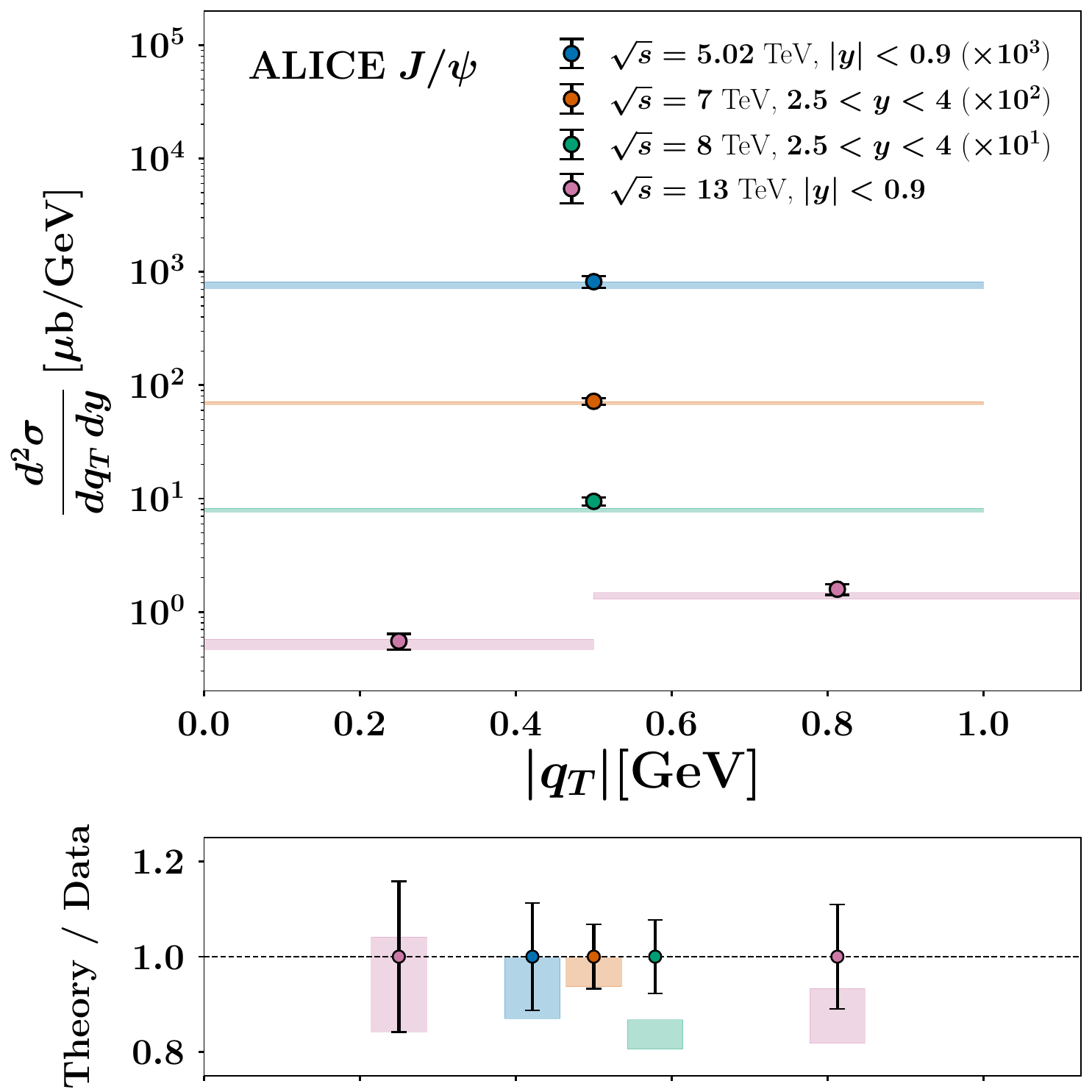}\hspace{0.04\textwidth}
\includegraphics[width=0.375\textwidth, keepaspectratio]{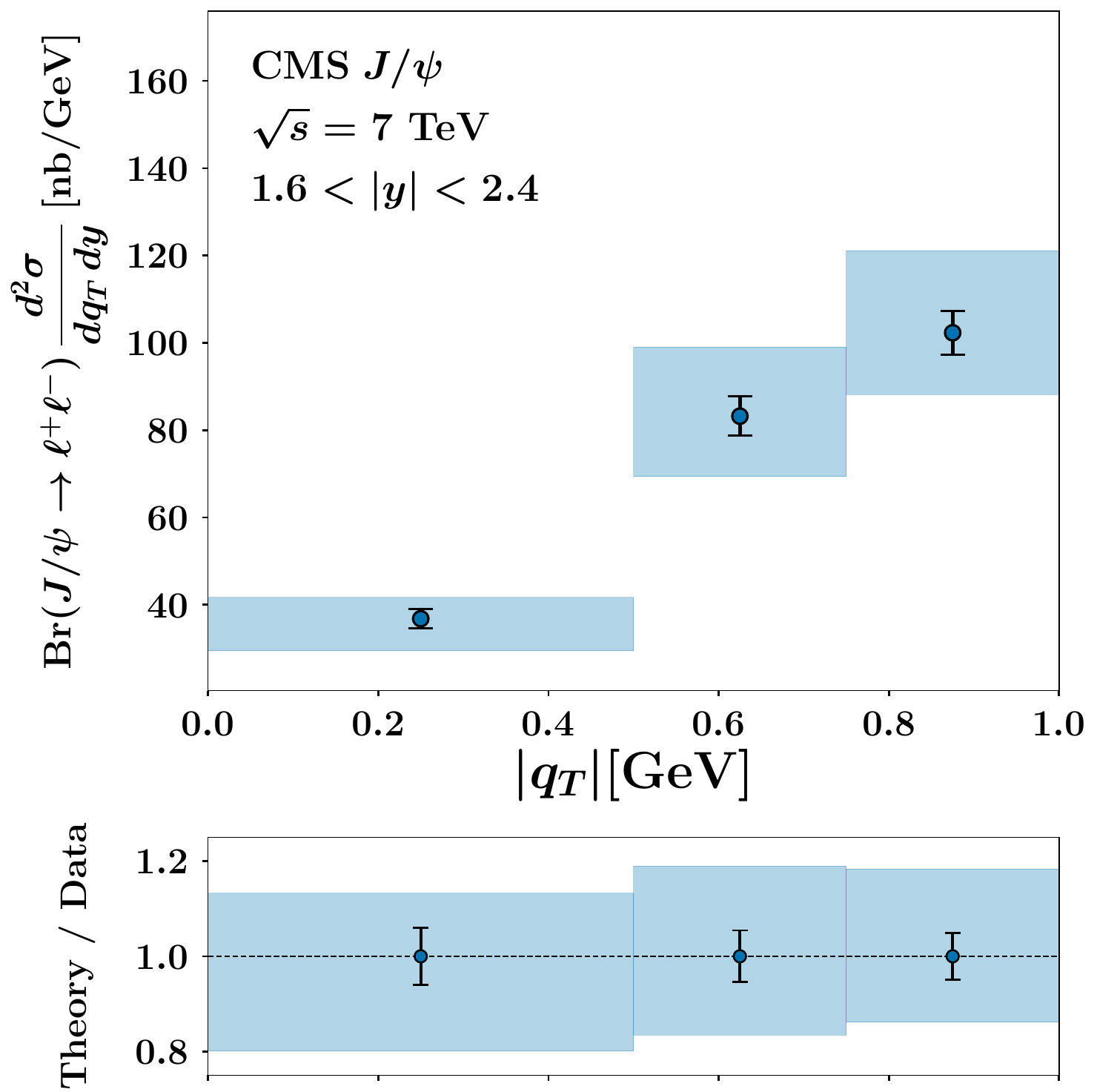}\\[2mm]
\includegraphics[width=0.375\textwidth, keepaspectratio]{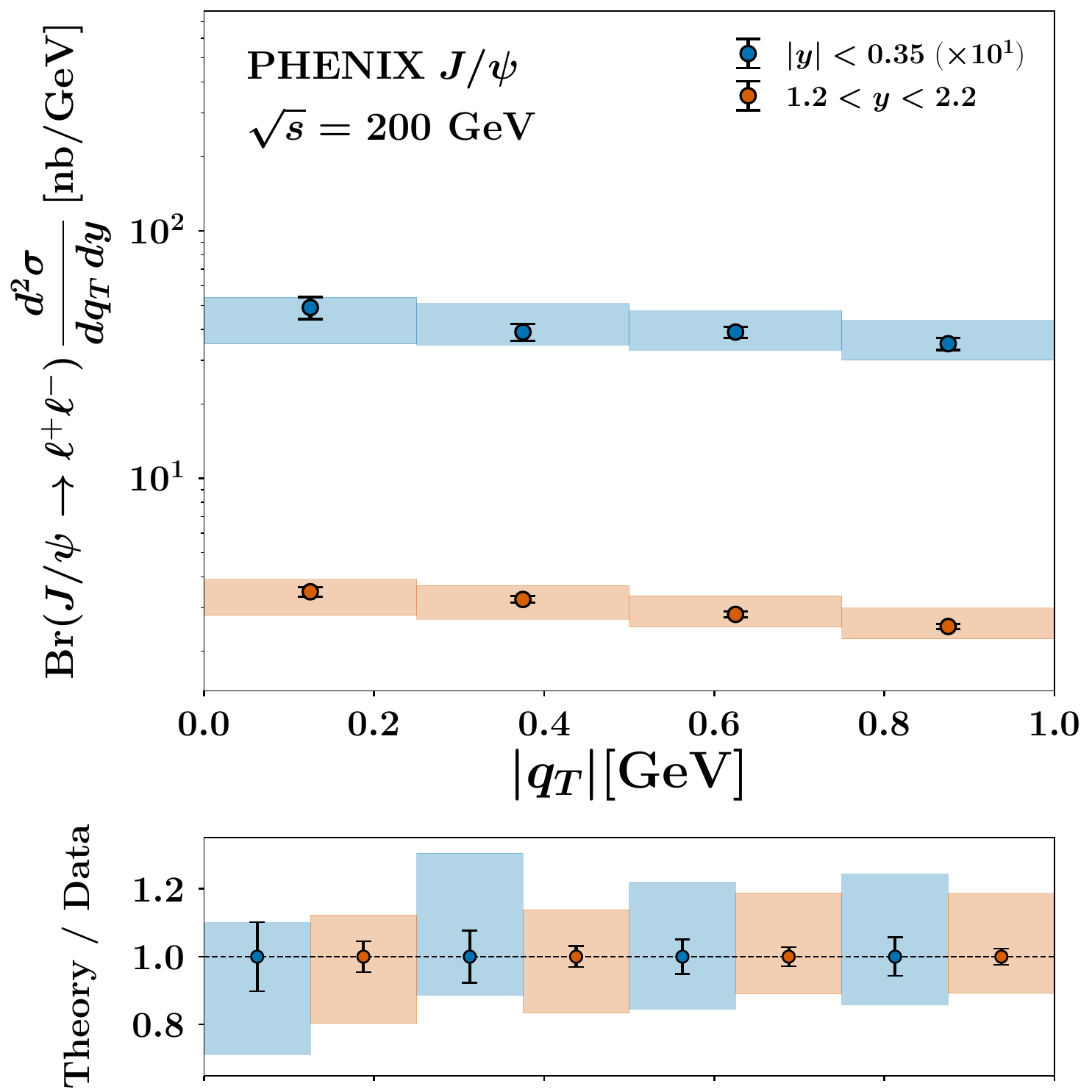}\hspace{0.04\textwidth}
\includegraphics[width=0.375\textwidth, keepaspectratio]{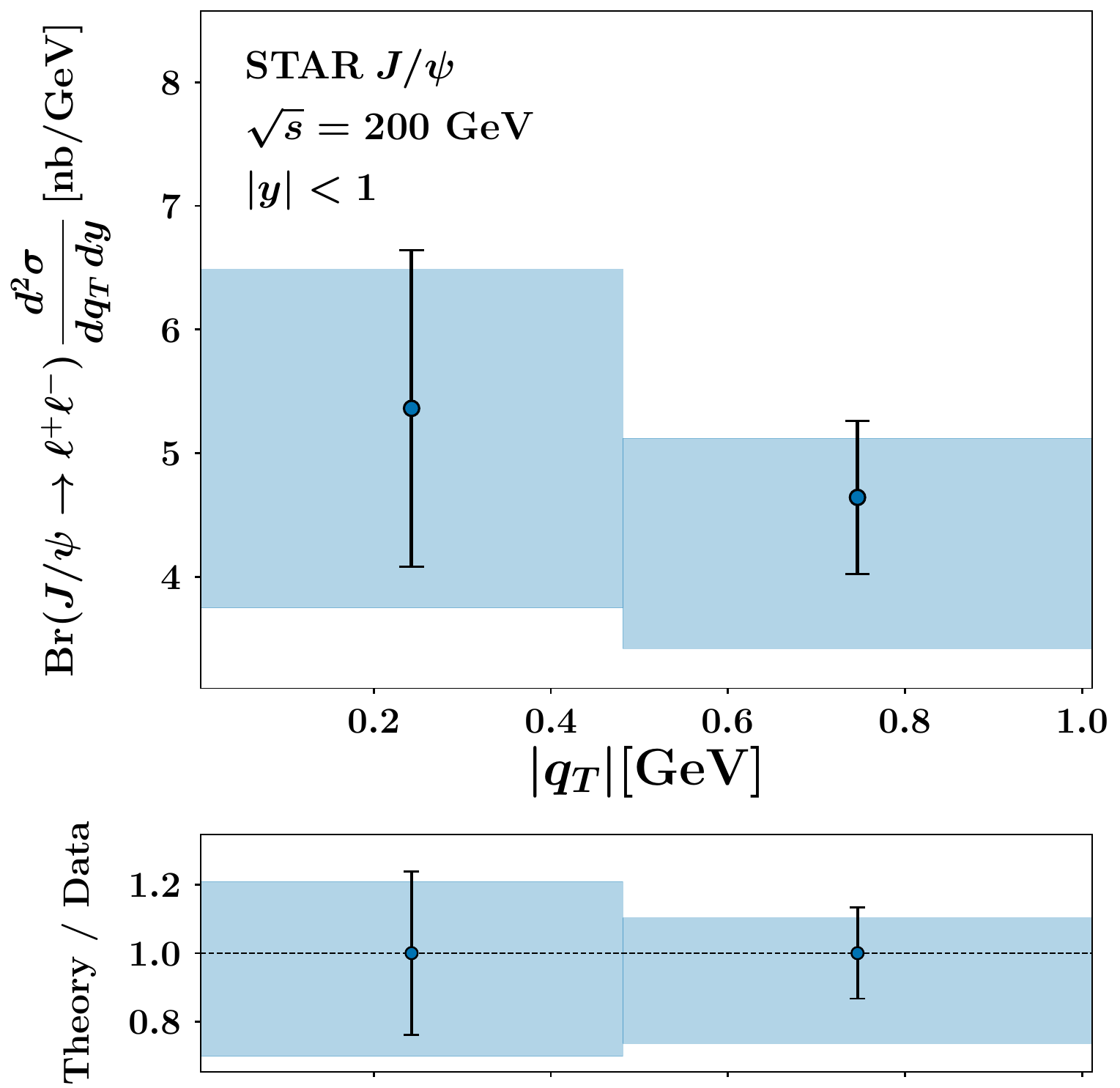}
\caption{Comparison between the power law fit and the data on $J/\psi$ production, as a function
of $\qT$: ALICE at different $\sqrt{s}$ (top left), CMS at $\sqrt{s} = 7$~TeV (top right), and
PHENIX (bottom left) and STAR (bottom right) at $\sqrt{s} = 200$~GeV. Panels and boxes as in
Fig.~\ref{f:comp_Ups_fwd}.}
\label{f:comp_Jpsi_other_pl}
\end{figure*}

We present here, see Figs.~\ref{f:comp_Ups_fwd_pl}-\ref{f:comp_Jpsi_other_pl}, the comparison with the fitted data of the power law fit of Section~\ref{sec:power-law}. Color codes and box widths have the same meaning as in Figs.~\ref{f:comp_Ups_fwd}--\ref{f:comp_Jpsi_other}.

\clearpage
\bibliographystyle{JHEP}
\bibliography{biblio}
\end{document}